\documentclass[11pt,letterpaper]{article}
\pdfoutput=1

\usepackage[margin=1.0in,top=0.95in,bottom=0.95in,headheight=15pt]{geometry}
\usepackage[T1]{fontenc}
\usepackage[utf8]{inputenc}
\usepackage{lmodern}
\usepackage{microtype}
\usepackage{amsmath,amssymb,amsthm,mathtools}
\usepackage{booktabs,multirow,array,tabularx}
\usepackage{graphicx}
\usepackage{xcolor}
\usepackage{caption}
\usepackage{fancyhdr}
\usepackage{placeins}
\usepackage{enumitem}
\usepackage{algorithm}
\usepackage{algpseudocode}
\usepackage{tikz}
\usetikzlibrary{arrows.meta,positioning,calc,shapes.geometric,fit}

\definecolor{ink}{HTML}{0A0A0A}
\definecolor{navy}{HTML}{1B365D}
\definecolor{teal}{HTML}{00736B}
\definecolor{fixblue}{HTML}{036EBA}
\definecolor{crimson}{HTML}{B83A00}
\definecolor{amber}{HTML}{B06D14}
\definecolor{slate}{HTML}{49525A}
\definecolor{linkblue}{HTML}{1A3E6E}

\tikzset{
  labwire/.style={#1, line width=0.82pt, line cap=round, line join=round},
  labwire/.default=ink,
  labbold/.style={#1, line width=1.08pt, line cap=round, line join=round},
  labbold/.default=crimson
}

\newcommand{\labDot}[3][ink]{%
  \fill[#1] ({#2},{#3}) circle (1.75pt);%
}
\newcommand{\labPort}[3][ink]{%
  \draw[#1, fill=white, line width=0.85pt] ({#2},{#3}) circle (2.05pt);%
}

\newcommand{\labVDD}[3][ink]{%
  \begin{scope}
    \draw[#1, line width=0.88pt, line cap=round] ({#2},{#3}) -- ({#2},{#3+0.18});
    \draw[#1, line width=1.28pt, line cap=round] ({#2-0.13},{#3+0.18}) -- ({#2+0.13},{#3+0.18});
  \end{scope}%
}
\newcommand{\labGND}[3][ink]{%
  \begin{scope}
    \draw[#1, line width=0.88pt, line cap=round] ({#2},{#3}) -- ({#2},{#3-0.12});
    \draw[#1, line width=1.25pt, line cap=round] ({#2-0.105},{#3-0.12}) -- ({#2+0.105},{#3-0.12});
    \draw[#1, line width=1.25pt, line cap=round] ({#2-0.062},{#3-0.17}) -- ({#2+0.062},{#3-0.17});
    \draw[#1, line width=1.25pt, line cap=round] ({#2-0.024},{#3-0.22}) -- ({#2+0.024},{#3-0.22});
  \end{scope}%
}

\newcommand{\labNMOS}[5][ink]{%
  \coordinate (#5-D) at ({#2},{#3+0.30});
  \coordinate (#5-S) at ({#2},{#3-0.30});
  \coordinate (#5-G) at ({#2-(#4)*0.30},{#3});
  \begin{scope}
    \draw[#1, line width=0.85pt, line cap=round, line join=round]
      ({#2},{#3+0.30}) -- ({#2},{#3+0.12}) -- ({#2-(#4)*0.15},{#3+0.12})
      -- ({#2-(#4)*0.15},{#3-0.12}) -- ({#2},{#3-0.12}) -- ({#2},{#3-0.30});
    \draw[#1, line width=0.85pt, line cap=round]
      ({#2-(#4)*0.30},{#3}) -- ({#2-(#4)*0.22},{#3});
    \draw[#1, line width=1.82pt, line cap=butt]
      ({#2-(#4)*0.15},{#3+0.175}) -- ({#2-(#4)*0.15},{#3-0.175});
    \draw[#1, line width=1.82pt, line cap=butt]
      ({#2-(#4)*0.22},{#3+0.14}) -- ({#2-(#4)*0.22},{#3-0.14});
    \fill[#1] ({#2},{#3-0.12}) -- ({#2-(#4)*0.105},{#3-0.07}) -- ({#2-(#4)*0.105},{#3-0.17}) -- cycle;
  \end{scope}%
}

\newcommand{\labPMOS}[5][ink]{%
  \coordinate (#5-S) at ({#2},{#3+0.30});
  \coordinate (#5-D) at ({#2},{#3-0.30});
  \coordinate (#5-G) at ({#2-(#4)*0.30},{#3});
  \begin{scope}
    \draw[#1, line width=0.85pt, line cap=round, line join=round]
      ({#2},{#3+0.30}) -- ({#2},{#3+0.12}) -- ({#2-(#4)*0.15},{#3+0.12})
      -- ({#2-(#4)*0.15},{#3-0.12}) -- ({#2},{#3-0.12}) -- ({#2},{#3-0.30});
    \draw[#1, line width=0.85pt, line cap=round]
      ({#2-(#4)*0.30},{#3}) -- ({#2-(#4)*0.22},{#3});
    \draw[#1, line width=1.82pt, line cap=butt]
      ({#2-(#4)*0.15},{#3+0.175}) -- ({#2-(#4)*0.15},{#3-0.175});
    \draw[#1, line width=1.82pt, line cap=butt]
      ({#2-(#4)*0.22},{#3+0.14}) -- ({#2-(#4)*0.22},{#3-0.14});
    \fill[#1] ({#2-(#4)*0.145},{#3+0.12}) -- ({#2-(#4)*0.04},{#3+0.17}) -- ({#2-(#4)*0.04},{#3+0.07}) -- cycle;
  \end{scope}%
}

\newcommand{\labRH}[4][ink]{%
  \begin{scope}
    \pgfmathsetmacro{\labxa}{min(#2,#3)}
    \pgfmathsetmacro{\labxb}{max(#2,#3)}
    \pgfmathsetmacro{\labxm}{0.5*(#2+#3)}
    \draw[#1, line width=0.85pt, line cap=round, line join=round]
      (\labxa,{#4}) -- ({\labxm-0.24},{#4}) -- ({\labxm-0.20},{#4+0.075})
      -- ({\labxm-0.12},{#4-0.075}) -- ({\labxm-0.04},{#4+0.075})
      -- ({\labxm+0.04},{#4-0.075}) -- ({\labxm+0.12},{#4+0.075})
      -- ({\labxm+0.20},{#4-0.075}) -- ({\labxm+0.24},{#4}) -- (\labxb,{#4});
  \end{scope}%
}
\newcommand{\labRV}[4][ink]{%
  \begin{scope}
    \pgfmathsetmacro{\labya}{min(#3,#4)}
    \pgfmathsetmacro{\labyb}{max(#3,#4)}
    \pgfmathsetmacro{\labym}{0.5*(#3+#4)}
    \draw[#1, line width=0.85pt, line cap=round, line join=round]
      ({#2},\labya) -- ({#2},{\labym-0.24}) -- ({#2-0.075},{\labym-0.20})
      -- ({#2+0.075},{\labym-0.12}) -- ({#2-0.075},{\labym-0.04})
      -- ({#2+0.075},{\labym+0.04}) -- ({#2-0.075},{\labym+0.12})
      -- ({#2+0.075},{\labym+0.20}) -- ({#2},{\labym+0.24}) -- ({#2},\labyb);
  \end{scope}%
}

\newcommand{\labCH}[4][ink]{%
  \begin{scope}
    \pgfmathsetmacro{\labxa}{min(#2,#3)}
    \pgfmathsetmacro{\labxb}{max(#2,#3)}
    \pgfmathsetmacro{\labxm}{0.5*(#2+#3)}
    \draw[#1, line width=0.85pt, line cap=round]
      (\labxa,{#4}) -- ({\labxm-0.052},{#4}) ({\labxm+0.052},{#4}) -- (\labxb,{#4});
    \draw[#1, line width=1.82pt, line cap=butt]
      ({\labxm-0.052},{#4-0.135}) -- ({\labxm-0.052},{#4+0.135})
      ({\labxm+0.052},{#4-0.135}) -- ({\labxm+0.052},{#4+0.135});
  \end{scope}%
}
\newcommand{\labCV}[4][ink]{%
  \begin{scope}
    \pgfmathsetmacro{\labya}{min(#3,#4)}
    \pgfmathsetmacro{\labyb}{max(#3,#4)}
    \pgfmathsetmacro{\labym}{0.5*(#3+#4)}
    \draw[#1, line width=0.85pt, line cap=round]
      ({#2},\labya) -- ({#2},{\labym-0.052}) ({#2},{\labym+0.052}) -- ({#2},\labyb);
    \draw[#1, line width=1.82pt, line cap=butt]
      ({#2-0.135},{\labym-0.052}) -- ({#2+0.135},{\labym-0.052})
      ({#2-0.135},{\labym+0.052}) -- ({#2+0.135},{\labym+0.052});
  \end{scope}%
}

\newcommand{\labLH}[4][ink]{%
  \begin{scope}
    \pgfmathsetmacro{\labxa}{min(#2,#3)}
    \pgfmathsetmacro{\labxb}{max(#2,#3)}
    \pgfmathsetmacro{\labxm}{0.5*(#2+#3)}
    \draw[#1, line width=0.85pt, line cap=round, line join=round]
      (\labxa,{#4}) -- ({\labxm-0.24},{#4})
      arc (180:0:0.06) arc (180:0:0.06) arc (180:0:0.06) arc (180:0:0.06)
      -- (\labxb,{#4});
  \end{scope}%
}
\newcommand{\labLV}[4][ink]{%
  \begin{scope}
    \pgfmathsetmacro{\labya}{min(#3,#4)}
    \pgfmathsetmacro{\labyb}{max(#3,#4)}
    \pgfmathsetmacro{\labym}{0.5*(#3+#4)}
    \draw[#1, line width=0.85pt, line cap=round, line join=round]
      ({#2},\labya) -- ({#2},{\labym-0.24})
      arc (-90:90:0.06) arc (-90:90:0.06) arc (-90:90:0.06) arc (-90:90:0.06)
      -- ({#2},\labyb);
  \end{scope}%
}

\newcommand{\labVV}[4][ink]{%
  \begin{scope}
    \pgfmathsetmacro{\labya}{min(#3,#4)}
    \pgfmathsetmacro{\labyb}{max(#3,#4)}
    \pgfmathsetmacro{\labym}{0.5*(#3+#4)}
    \draw[#1, line width=0.85pt, line cap=round]
      ({#2},\labya) -- ({#2},{\labym-0.18}) ({#2},{\labym+0.18}) -- ({#2},\labyb);
    \draw[#1, fill=white, line width=0.85pt] ({#2},\labym) circle (0.18);
    \draw[#1, line width=0.78pt, line cap=round]
      ({#2-0.048},{\labym+0.075}) -- ({#2+0.048},{\labym+0.075})
      ({#2},{\labym+0.027}) -- ({#2},{\labym+0.123})
      ({#2-0.048},{\labym-0.075}) -- ({#2+0.048},{\labym-0.075});
  \end{scope}%
}

\newcommand{\labIV}[4][ink]{%
  \begin{scope}
    \pgfmathsetmacro{\labya}{min(#3,#4)}
    \pgfmathsetmacro{\labyb}{max(#3,#4)}
    \pgfmathsetmacro{\labym}{0.5*(#3+#4)}
    \pgfmathsetmacro{\labsgn}{(#4 > #3) ? 1 : -1}
    \draw[#1, line width=0.85pt, line cap=round]
      ({#2},\labya) -- ({#2},{\labym-0.18}) ({#2},{\labym+0.18}) -- ({#2},\labyb);
    \draw[#1, fill=white, line width=0.85pt] ({#2},\labym) circle (0.18);
    \draw[#1, line width=0.82pt, line cap=round]
      ({#2},{\labym-\labsgn*0.11}) -- ({#2},{\labym+\labsgn*0.05});
    \fill[#1] ({#2},{\labym+\labsgn*0.125})
      -- ({#2-0.052},{\labym+\labsgn*0.015})
      -- ({#2+0.052},{\labym+\labsgn*0.015}) -- cycle;
  \end{scope}%
}

\newcommand{\labVCVSV}[4][ink]{%
  \begin{scope}
    \pgfmathsetmacro{\labya}{min(#3,#4)}
    \pgfmathsetmacro{\labyb}{max(#3,#4)}
    \pgfmathsetmacro{\labym}{0.5*(#3+#4)}
    \draw[#1, line width=0.85pt, line cap=round]
      ({#2},\labya) -- ({#2},{\labym-0.22}) ({#2},{\labym+0.22}) -- ({#2},\labyb);
    \draw[#1, fill=white, line width=0.85pt, line join=round]
      ({#2},{\labym+0.22}) -- ({#2+0.175},\labym) -- ({#2},{\labym-0.22}) -- ({#2-0.175},\labym) -- cycle;
    \draw[#1, line width=0.75pt, line cap=round]
      ({#2-0.045},{\labym+0.082}) -- ({#2+0.045},{\labym+0.082})
      ({#2},{\labym+0.037}) -- ({#2},{\labym+0.127})
      ({#2-0.045},{\labym-0.082}) -- ({#2+0.045},{\labym-0.082});
  \end{scope}%
}

\newcommand{\labVCCSV}[4][ink]{%
  \begin{scope}
    \pgfmathsetmacro{\labya}{min(#3,#4)}
    \pgfmathsetmacro{\labyb}{max(#3,#4)}
    \pgfmathsetmacro{\labym}{0.5*(#3+#4)}
    \pgfmathsetmacro{\labsgn}{(#4 > #3) ? 1 : -1}
    \draw[#1, line width=0.85pt, line cap=round]
      ({#2},\labya) -- ({#2},{\labym-0.22}) ({#2},{\labym+0.22}) -- ({#2},\labyb);
    \draw[#1, fill=white, line width=0.85pt, line join=round]
      ({#2},{\labym+0.22}) -- ({#2+0.175},\labym) -- ({#2},{\labym-0.22}) -- ({#2-0.175},\labym) -- cycle;
    \draw[#1, line width=0.82pt, line cap=round]
      ({#2},{\labym-\labsgn*0.115}) -- ({#2},{\labym+\labsgn*0.045});
    \fill[#1] ({#2},{\labym+\labsgn*0.13})
      -- ({#2-0.052},{\labym+\labsgn*0.015})
      -- ({#2+0.052},{\labym+\labsgn*0.015}) -- cycle;
  \end{scope}%
}

\usepackage[colorlinks=true,linkcolor=linkblue,citecolor=linkblue,urlcolor=linkblue]{hyperref}
\hypersetup{
  pdftitle={LoopSPICE: Modified Loop Analysis for Transistor-Level Circuit Simulation, Stability Localization, and Stabilization},
  pdfauthor={Tianshi Wang}
}

\renewcommand{\arraystretch}{1.16}
\theoremstyle{plain}
\newtheorem{theorem}{Theorem}
\newtheorem{proposition}{Proposition}
\theoremstyle{definition}

\newcommand{\tr}{^{\mathsf T}}
\newcommand{\herm}{^{\mathsf H}}
\newcommand{\re}{\operatorname{Re}}
\newcommand{\im}{\operatorname{Im}}
\newcommand{\rank}{\operatorname{rank}}

\newcommand{\gm}{g_{\mathrm{m}}}
\newcommand{\gds}{g_{\mathrm{ds}}}
\newcommand{\gmb}{g_{\mathrm{mb}}}

\newcommand{\kohm}{\,\mathrm{k}\Omega}
\newcommand{\ohm}{\,\Omega}
\newcommand{\us}{\,\mu\mathrm{s}}

\newcommand{\persec}{\,\mathrm{s}^{-1}}

\begin{document}
\thispagestyle{plain}

\begin{center}
  {\LARGE\bfseries LoopSPICE: Modified Loop Analysis\\[3pt]
  for Transistor-Level Circuit Simulation,\\[3pt]
  Stability Localization, and Stabilization\par}
  \vspace{12pt}
  {\large Tianshi Wang\par}
  \vspace{4pt}
  {\normalsize Eastern Institute of Technology, Ningbo, China\\
  \texttt{tianshi@eitech.edu.cn}\par}
\end{center}
\vspace{8pt}

\begin{abstract}
\noindent
Verifying stability in analog, mixed-signal, and RF circuits remains heavily reliant on manual judgement. Standard methods such as loop-breaking probes (\texttt{stb}) and external two-port criteria ($K$, $\mu$) are built as post-hoc checks on nodal simulators; they require designers to guess where an oscillation might form, and they can miss instabilities in common-mode loops, multi-crossing feedback paths, or symmetric multi-branch stages. In this paper, we present LoopSPICE, a circuit simulator that formulates network equations directly in modified loop coordinates, using independent fundamental loop currents together with spanning-tree branch voltages and internal device states. This choice of variables allows voltage-controlled transistor models to evaluate forward without branchwise inversion, while reusing the device physics, time integration, and convergence facilities of an existing SPICE engine.

Because closed-circuit loop currents are explicit unknowns in the simulator, generalized eigenanalysis automatically combines arbitrary spanning-tree cycles into physical unstable loops without breaking the circuit, avoiding the pole-zero cancellations that limit single-node impedance checks. A multi-forest sparse cycle pursuit algorithm then reduces dense modal eigenvectors into a few readable current loops on the schematic, and adjoint residue sensitivities guide the placement and sizing of DC-blocking series $R$--$C$ or symmetry-selective damping networks. We also show how the same formulation extends to periodic steady-state Floquet analysis, harmonic balance, Verilog-A models, and rational Touchstone (\texttt{.sNp}) macromodels. Simulation studies across CMOS device libraries, oscillators, analog feedback blocks, public benchmark designs, and multistage RF amplifiers confirm accuracy and speed comparable to nodal simulation, while catching, localizing, and stabilizing hidden oscillations across diverse topologies.
\end{abstract}
\vspace{4pt}

\section{Introduction}
\label{sec:intro}

Checking whether an analog, mixed-signal, or radio-frequency (RF) integrated circuit is free of unwanted oscillations is often much harder than checking its DC bias or small-signal gain. Errors in bias current or bandwidth usually show up right away in standard operating-point and AC simulations. Unintended oscillations, by contrast, tend to form along less obvious paths: common-mode control loops, parasitic supply and package returns, or coupled active branches in parallel stages. If one of these modes goes unnoticed before fabrication, there is rarely an easy workaround on the bench.

\subsection{Limitations of Existing Stability Checks}
Although SPICE-like simulators have matured over several decades, practical stability verification still relies mainly on three techniques, each with well-known limitations:

\begin{enumerate}[leftmargin=1.5em,itemsep=3pt]
  \item \textbf{Loop-breaking small-signal probes (\texttt{stb}, Middlebrook, Tian).}
  Bilateral loop-gain probes~\cite{middlebrook1975,tian2001} measure a return ratio at an inserted breakpoint while preserving the DC bias and small-signal loading. To use such a probe, however, the designer has to decide where to break the circuit in the first place. Put in other words, one has to suspect which loop is causing trouble before running the check. In circuits with nested Miller compensation, separate differential and common-mode feedback (CMFB), local cascode loops, or gate-drain parasitic coupling, a single cut tests only one path. In addition, automated testbenches often reduce the entire return-ratio sweep to a single phase-margin number measured at the \emph{first} unity-gain crossing. As we show later with a concrete public amplifier design, a circuit can exhibit a comfortable phase margin at its first unity crossing while higher-frequency crossings or unprobed loops push closed-loop poles into the right half-plane (RHP).

  \item \textbf{External two-port RF criteria (Rollett $K$ and Edwards--Sinsky $\mu$).}
  In RF amplifier design, it is standard practice to compute $K>1$, $|\Delta|<1$~\cite{rollett1962}, and $\mu>1$~\cite{edwards1992} from two-port $S$-parameters. A frequent point of confusion is to treat these inequalities as sufficient for overall stability. As reviewed clearly by Jackson~\cite{jackson2006}, two-port criteria guarantee passive-load stability only if the unloaded two-port is \emph{already internally stable} under its reference terminations. When two or more matched gain arms are combined in push-pull or in parallel, internal odd, even, or zero-sum oscillations can cancel out at the input splitter and output combiner. From the external ports, $K$ and $\mu$ give no warning that an internal mode is growing.

  \item \textbf{Transient perturbation tests.}
  Injecting a small current or voltage pulse during transient simulation tests the circuit without small-signal approximations. Even so, pulsing individual nodes across process, voltage, and temperature (PVT) corners is slow and easy to misapply. For example, a symmetric step on a supply or differential input will not excite an antisymmetric mode in a balanced netlist. More importantly, observing a growing ring in a transient waveform still leaves open the practical design questions: which physical loop carries the oscillation, and where should damping be added without hurting normal operation?
\end{enumerate}

These difficulties have become more pronounced in modern design flows. Scaled CMOS technologies require multi-stage compensation and tighter bias control to make up for lower intrinsic transistor gain; high-speed wireline and millimeter-wave circuits combine multiple parallel cells at gigahertz frequencies; and automated sizing tools often explore operating points that satisfy standard gain and bandwidth targets while leaving little margin in secondary loops. It is therefore desirable to analyze stability directly on the \emph{intact} circuit, trace any unstable mode back to readable loops on the schematic, and determine practical stabilization elements systematically.

\begin{figure}[tbp]
  \centering
  \resizebox{\linewidth}{!}{\begin{tikzpicture}[
  font=\small\sffamily,
  box/.style={draw=#1, fill=#1!6, rounded corners=4pt, minimum height=1.32cm,
              text width=3.15cm, align=center, line width=0.85pt, inner sep=4pt},
  arr/.style={-{Latex[length=2.3mm,width=1.7mm]}, line width=0.95pt, color=#1},
  tag/.style={font=\footnotesize\sffamily\bfseries, color=#1}
]
\draw[draw=crimson!35, fill=crimson!3, rounded corners=6pt, line width=0.7pt]
  (-0.35, 2.65) rectangle (16.35, 5.15);
\node[tag=crimson, anchor=west] at (-0.05, 4.82)
  {(a)\enspace Conventional nodal and loop-breaking checks};

\node[box=slate] (c1) at (1.60, 3.60) {\textbf{Nodal Netlist}\\MNA simulation\\{\footnotesize (analog / RF IC)}};
\node[box=crimson] (c2) at (5.75, 3.60) {\textbf{Probe or Port}\\Single \texttt{stb} break or\\{\footnotesize external 2-port $S_{ij}$}};
\node[box=crimson] (c3) at (9.95, 3.60) {\textbf{Apparent Margin}\\Good 1st-cross PM\\{\footnotesize or $K\!>\!1,\ \mu\!>\!1$}};
\node[box=crimson!85!black] (c4) at (14.25, 3.60) {\textbf{Missed Mode}\\Multi-crossing, CMFB,\\{\footnotesize odd / zero-sum loops}};

\draw[arr=slate] (c1) -- (c2);
\draw[arr=crimson] (c2) -- (c3);
\draw[arr=crimson] (c3) -- (c4);

\draw[draw=fixblue!40, fill=fixblue!3, rounded corners=6pt, line width=0.7pt]
  (-0.35, -0.35) rectangle (16.35, 2.25);
\node[tag=fixblue, anchor=west] at (-0.05, 1.92)
  {(b)\enspace Closed-circuit stability analysis and stabilization in LoopSPICE};

\node[box=navy] (l1) at (1.60, 0.65) {\textbf{Modified Loops}\\Loop $j$ + tree drops $w$\\{\footnotesize (forward device models)}};
\node[box=navy] (l2) at (5.75, 0.65) {\textbf{Closed Eigenmodes}\\$(G + pE)r = 0$\\{\footnotesize (intact circuit)}};
\node[box=teal] (l3) at (9.95, 0.65) {\textbf{Sparse Loop Fit}\\Multi-forest pursuit\\{\footnotesize (schematic loops)}};
\node[box=fixblue] (l4) at (14.25, 0.65) {\textbf{Damping Design}\\Residue \& rank rules\\{\footnotesize (series $R$--$C$ / star)}};

\draw[arr=navy] (l1) -- (l2);
\draw[arr=teal] (l2) -- (l3);
\draw[arr=fixblue] (l3) -- (l4);
\end{tikzpicture}}
  \caption{Comparison between conventional stability checks and LoopSPICE. (a)~Loop-breaking probes and external two-port parameters depend on where a probe or port is placed and can miss internal modes. (b)~LoopSPICE formulates the simulator equations in modified loop coordinates, computes closed-circuit modes directly, extracts sparse physical current loops, and sizes targeted damping networks.}
  \label{fig:hero}
\end{figure}
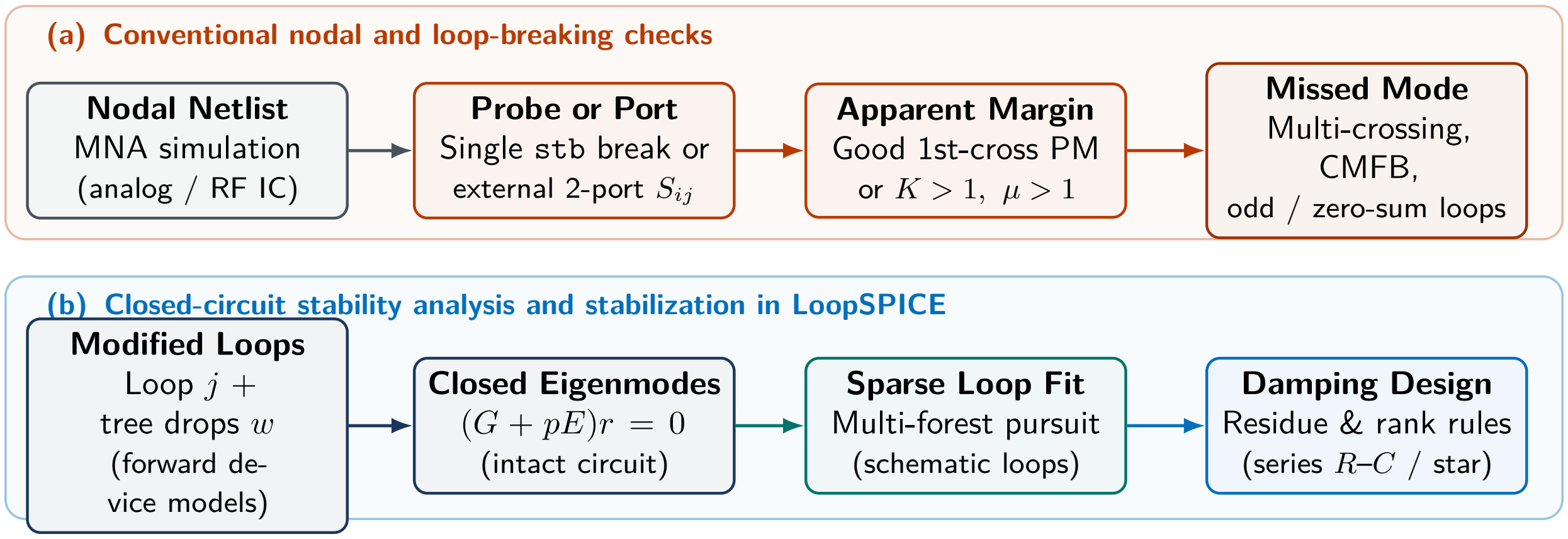

\subsection{The Modified-Loop Perspective and Organization of the Paper}
Physically, an electrical oscillation is a self-sustaining circulation of current and energy around one or more closed loops in a network. Existing tools struggle largely because mainstream simulators are built exclusively on nodal voltages, forcing loop behavior to be inferred indirectly by cutting wires or probing ports. This observation motivates a simple question: \emph{can we formulate a general-purpose, transistor-level SPICE simulator directly in terms of loop currents?}

In this paper, we develop \emph{LoopSPICE} (Fig.~\ref{fig:hero}) to show that the answer is yes, and that doing so makes closed-circuit stability diagnosis and stabilization much more direct. The key idea in equation formulation is to use \emph{modified loop coordinates}: independent fundamental loop (chord) currents are paired with spanning-tree branch voltage drops and internal device state variables. Retaining the spanning-tree voltage drops removes the classical obstacle that kept pure mesh or loop analysis out of semiconductor simulation. Standard voltage-controlled compact models (such as BSIM3 and BSIM4) can be evaluated in the forward direction without inverting device equations, while Kirchhoff's current and voltage laws are enforced directly by the coordinate maps. The source code of LoopSPICE and the circuit benchmarks studied in this paper are publicly available at \url{https://github.com/TianshiWang/LoopSPICE}.

The remainder of the paper is organized as follows, keeping the formulation, implementation, and analytical extensions separate from the experimental studies:
\begin{itemize}[leftmargin=1.5em,itemsep=2pt]
  \item In Section~\ref{sec:history}, we briefly review the history of loop and nodal circuit formulations alongside the development of feedback and RF stability tests, clarifying why loop formulations remained largely unimplemented in transistor-level simulators.
  \item In Section~\ref{sec:mla}, we derive Modified Loop Analysis (MLA) step by step, starting from a three-branch resistive example and extending to general multiport transistors, with a side-by-side comparison of MNA and MLA element stamps.
  \item In Section~\ref{sec:impl}, we describe the simulator architecture. We show how recording sparse device footprints during setup lets the modified-loop solver reuse unmodified compact models and time-integration routines from \texttt{ngspice}~\cite{ngspice}, using an in-place passive-chord reduction for routine analyses and an explicit unmerged loop solver for modal studies.
  \item In Section~\ref{sec:mechanism}, we develop the closed-circuit stability, loop localization, and stabilization methods. We explain why single-node impedance checks in MNA miss circulating loop modes, show how eigenanalysis automatically combines fundamental cycles into tree-invariant physical loops, present a multi-forest sparse cycle pursuit algorithm, unify multi-branch RF even/odd/zero-sum modes and multiport passive-termination bounds, and derive adjoint residue formulas for sizing DC-blocking series $R$--$C$ dampers.
  \item In Section~\ref{sec:future}, we show how the modified-loop formulation extends directly to periodic steady-state (PSS) Floquet stability, harmonic balance, compiled Verilog-A models, and vector-fitted Touchstone (\texttt{.sNp}) blocks.
  \item In Section~\ref{sec:results}, we present simulation results covering device and oscillator validation, loop localization and stabilization across 14 analog and RF building blocks, an audit of public analog benchmark designs, and hidden-mode and parasitic-inductance experiments on multistage RF amplifiers. Section~\ref{sec:conclusion} concludes the paper.
\end{itemize}

\section{Background and Historical Context}
\label{sec:history}

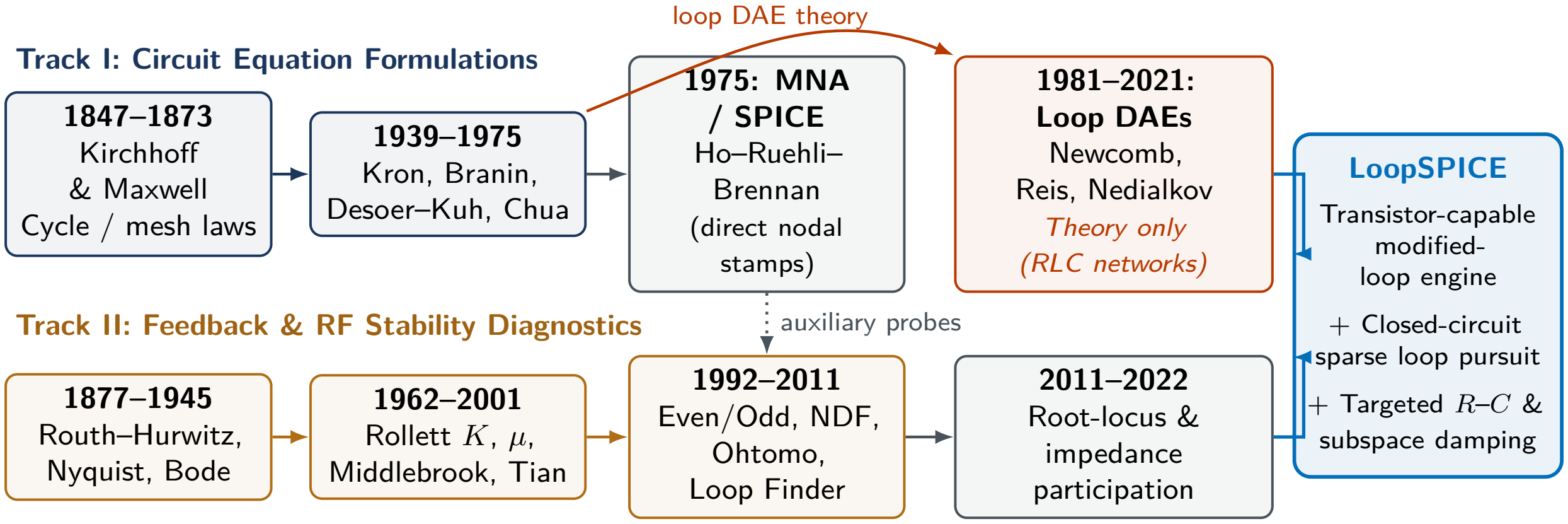
\begin{figure}[tbp]
  \centering
  \resizebox{\linewidth}{!}{\begin{tikzpicture}[
  font=\footnotesize\sffamily,
  era/.style={draw=#1, fill=#1!6, rounded corners=3.5pt, align=center,
              line width=0.75pt, inner sep=4pt, minimum height=1.15cm},
  arr/.style={-{Latex[length=2mm,width=1.5mm]}, line width=0.85pt, color=#1}
]
\node[font=\footnotesize\sffamily\bfseries, color=navy, anchor=west] at (-0.1, 4.55)
  {Track I: Circuit Equation Formulations};
\node[font=\footnotesize\sffamily\bfseries, color=amber!90!black, anchor=west] at (-0.1, 1.72)
  {Track II: Feedback \& RF Stability Diagnostics};

\node[era=navy, text width=2.55cm] (f1) at (1.35, 3.35)
  {\textbf{1847--1873}\\Kirchhoff \& Maxwell\\Cycle / mesh laws};
\node[era=navy, text width=2.65cm] (f2) at (4.65, 3.35)
  {\textbf{1939--1975}\\Kron, Branin,\\Desoer--Kuh, Chua};
\node[era=slate, text width=2.65cm] (f3) at (8.05, 3.35)
  {\textbf{1975: MNA / SPICE}\\Ho--Ruehli--Brennan\\{\scriptsize (direct nodal stamps)}};
\node[era=crimson, text width=3.1cm] (f4) at (11.75, 3.35)
  {\textbf{1981--2021: Loop DAEs}\\Newcomb, Reis, Nedialkov\\{\scriptsize \color{crimson}\textit{Theory only (RLC networks)}}};

\draw[arr=navy] (f1) -- (f2);
\draw[arr=slate] (f2) -- (f3);
\draw[arr=crimson] (f2.north east) to[out=22, in=158] node[above, font=\scriptsize\sffamily, color=crimson]{loop DAE theory} (f4.north west);

\node[era=amber, text width=2.55cm] (s1) at (1.35, 0.55)
  {\textbf{1877--1945}\\Routh--Hurwitz,\\Nyquist, Bode};
\node[era=amber, text width=2.65cm] (s2) at (4.65, 0.55)
  {\textbf{1962--2001}\\Rollett $K$, $\mu$,\\Middlebrook, Tian};
\node[era=amber, text width=2.65cm] (s3) at (8.05, 0.55)
  {\textbf{1992--2011}\\Even/Odd, NDF,\\Ohtomo, Loop Finder};
\node[era=slate, text width=3.1cm] (s4) at (11.75, 0.55)
  {\textbf{2011--2022}\\Root-locus \&\\impedance participation};

\draw[arr=amber] (s1) -- (s2);
\draw[arr=amber] (s2) -- (s3);
\draw[arr=slate] (s3) -- (s4);

\node[draw=fixblue, fill=fixblue!8, rounded corners=5pt, line width=1.1pt,
      text width=2.50cm, align=center, inner sep=5pt, minimum height=3.65cm] (ls) at (15.1, 1.95)
  {\textbf{\color{fixblue}LoopSPICE}\\[4pt]
   \scriptsize Transistor-capable\\modified-loop engine\\[5pt]
   $+$ Closed-circuit\\sparse loop pursuit\\[5pt]
   $+$ Targeted $R$--$C$ \&\\subspace damping};

\draw[arr=fixblue, line width=1.0pt] (f4.east) -- ++(0.32,0) |- ([yshift=0.55cm]ls.west);
\draw[arr=fixblue, line width=1.0pt] (s4.east) -- ++(0.32,0) |- ([yshift=-0.55cm]ls.west);
\draw[arr=slate, dotted] (f3.south) -- node[right, font=\scriptsize\sffamily, color=slate]{auxiliary probes} (s3.north);
\end{tikzpicture}}
  \caption{Parallel development of circuit equation formulations (Track~I) and feedback/RF stability methods (Track~II). Loop-based DAE theory continued to develop mathematically, while SPICE simulators standardized on nodal equations. LoopSPICE brings both lines of work together in a transistor-level simulator.}
  \label{fig:history}
\end{figure}

To see why loop-current formulations disappeared from practical IC simulators while stability analysis remained tied to external probes, it is helpful to look at how circuit simulation and stability testing evolved along two separate tracks (Fig.~\ref{fig:history}).

\subsection{Circuit Formulations: Why Nodal Analysis Won in Early SPICE}
Network analysis actually started with loops rather than nodes. Kirchhoff's 1847 paper~\cite{kirchhoff1847} formulated circuit equations around closed cycles, and Maxwell's mesh-current method~\cite{maxwell1873} made circulating currents standard in electrical engineering. Over the following century, Kron~\cite{kron1939}, Branin~\cite{branin1962}, Desoer and Kuh~\cite{desoer1969}, and Chua and Lin~\cite{chua1975} worked out the exact graph-theoretic duality between cutset (nodal) equations and cycle (loop) equations.

When computer-aided circuit simulation emerged in the 1970s, however, Nagel's SPICE2~\cite{nagel1975} and Ho, Ruehli, and Brennan's Modified Nodal Analysis (MNA)~\cite{ho1975} established nodal coordinates as the universal standard. There were two very practical reasons for this choice at the time:
\begin{itemize}[leftmargin=1.5em,itemsep=2pt]
  \item \emph{Simple element stamping.} With MNA, a simulator can read a netlist one line at a time and add each element's contributions directly into matrix rows and columns indexed by node numbers. No graph traversal is needed to construct a spanning tree or fundamental cycle basis beforehand.
  \item \emph{Compatibility with semiconductor device equations.} Compact models for diodes, bipolar transistors, and MOSFETs naturally compute terminal currents and charges from terminal voltages, i.e., $i = f(v)$ and $q = q(v)$. Classical loop analysis expects branch relations in impedance form, $v = g(i)$. Such an expression does not exist for an ideal current source or a capacitor at DC, and inverting a nonlinear four-terminal BSIM model branch by branch is neither practical nor generally well defined.
\end{itemize}

It is worth noting that theoretical work on loop and tree-chord formulations did not stop after 1975. In the differential-algebraic equations (DAE) literature, Newcomb introduced semistate formulations~\cite{newcomb1981}, Reis~\cite{reis2014} analyzed Modified Loop Analysis for RLC networks by retaining capacitor and current-source voltages alongside loop currents, and Nedialkov, Pryce, and Scholz~\cite{nedialkov2021} studied energy-based tree formulations whose DAE index is guaranteed not to exceed one. Even so, these works focused on mathematical structure and RLC examples. To our knowledge, Modified Loop Analysis has not previously been turned into a transistor-level simulator running industrial MOSFET models, nor applied to practical IC stability debugging.

\subsection{Stability Analysis Built Around Nodal Simulators}
Because simulators exposed nodal equations and port responses, stability verification methods were developed around what a nodal simulator could easily compute. Classical stability criteria due to Routh~\cite{routh1877}, Hurwitz~\cite{hurwitz1895}, Nyquist~\cite{nyquist1932}, and Bode~\cite{bode1945} were adapted to analog IC design through Middlebrook's voltage/current injection~\cite{middlebrook1975}, Hurst and Lewis's return-ratio analysis for balanced differential circuits~\cite{hurst1995}, and Tian's bilateral loop probe~\cite{tian2001}. In microwave and RF engineering, where multi-device amplifiers often oscillated internally despite satisfying $K > 1$, designers introduced even- and odd-mode half-circuit bisection~\cite{freitag1992}, Platzker's Normalized Determinant Function (NDF)~\cite{platzker1993}, Ohtomo's multi-device Nyquist test~\cite{ohtomo1993}, and Su\'arez's bifurcation and Floquet analyses~\cite{suarez2009}.

Several more recent studies have sought to avoid manual loop breaking by extracting modal information from the closed circuit. Fang, Burt, and Dong proposed Loop Finder~\cite{fang2010}, which fits second-order models to pole-residue expansions of nodal impedances; Mukherjee et al.~\cite{mukherjee2011} studied automated stability checking for linear analog circuits; Ayll\'on et al.~\cite{ayllon2011} combined pole-zero identification with root-locus placement to stabilize microwave amplifiers; and Zhu et al.~\cite{zhu2021} used impedance participation factors in power systems. Formulating the simulator itself in modified loop coordinates allows closed-circuit pole computation, physical branch-current reconstruction, sparse loop extraction, and damping design to work directly on the native circuit equations rather than reconstructing loop behavior from nodal impedances.

\section{Modified Loop Analysis Formulation}
\label{sec:mla}

Modified Nodal Analysis is usually taught by starting with KCL on a small resistor network, adding auxiliary current variables for voltage sources, and then writing down element stamps for dynamic and active devices. We follow the same step-by-step progression here for Modified Loop Analysis (MLA), moving from a simple resistive network to multi-terminal transistors.

\subsection{Loop Currents on a Simple Shared-Feed Circuit}
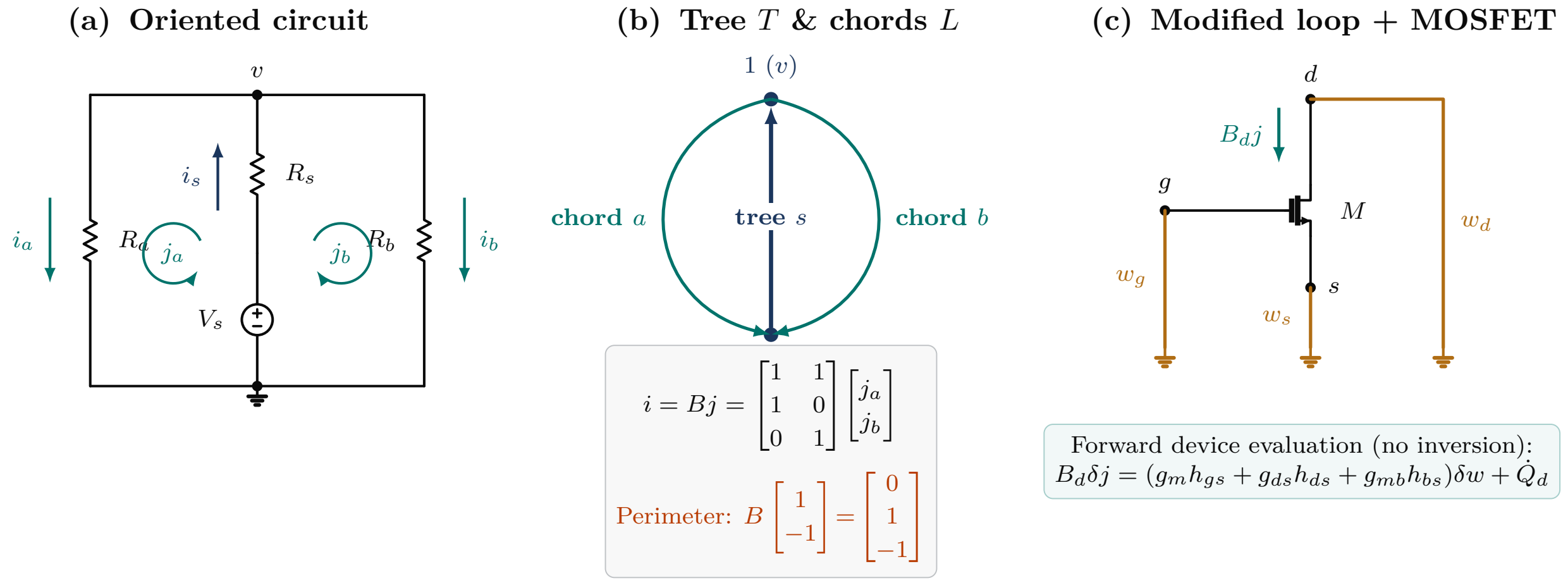
\begin{figure}[tbp]
  \centering
  \resizebox{\linewidth}{!}{\begin{tikzpicture}[font=\footnotesize]
\begin{scope}[xshift=0cm, yshift=0cm]
  \node[font=\small\bfseries, text=ink, anchor=west] at (-2.35, 4.25)
    {(a)\enspace Oriented circuit};

  \labVV[ink]{0.0}{0.0}{1.55}
  \node[left=7pt, font=\scriptsize, text=ink] at (0.0, 0.78) {$V_s$};
  \labRV[ink]{0.0}{1.55}{3.40}
  \node[right=4pt, font=\scriptsize, text=ink] at (0.05, 2.48) {$R_s$};
  \labDot[ink]{0.0}{3.40}
  \node[above=2pt, font=\scriptsize\bfseries, text=ink] at (0.0, 3.40) {$v$};

  \draw[labwire] (-1.95, 3.40) -- (1.95, 3.40) (-1.95, 0.0) -- (1.95, 0.0);
  \labRV[ink]{-1.95}{0.0}{3.40}
  \node[right=4pt, font=\scriptsize, text=ink] at (-1.90, 1.70) {$R_a$};
  \labRV[ink]{1.95}{0.0}{3.40}
  \node[left=4pt, font=\scriptsize, text=ink] at (1.90, 1.70) {$R_b$};
  \labDot[ink]{0.0}{0.0}
  \labGND[ink]{0.0}{0.0}

  \draw[-{Latex[length=1.8mm]}, navy, line width=0.9pt]
    (-0.46, 2.05) -- (-0.46, 2.85) node[left=1pt, midway, font=\scriptsize]{$i_s$};
  \draw[-{Latex[length=1.8mm]}, teal, line width=0.9pt]
    (-2.42, 2.20) -- (-2.42, 1.20) node[left=1pt, midway, font=\scriptsize]{$i_a$};
  \draw[-{Latex[length=1.8mm]}, teal, line width=0.9pt]
    (2.42, 2.20) -- (2.42, 1.20) node[right=1pt, midway, font=\scriptsize]{$i_b$};

  \draw[-{Latex[length=1.8mm]}, teal, line width=0.85pt]
    (-0.98, 1.55) ++(25:0.35) arc[start angle=25, end angle=325, radius=0.35];
  \node[text=teal, font=\scriptsize\bfseries] at (-0.98, 1.55) {$j_a$};
  \draw[-{Latex[length=1.8mm]}, teal, line width=0.85pt]
    (0.98, 1.55) ++(155:0.35) arc[start angle=155, end angle=-145, radius=0.35];
  \node[text=teal, font=\scriptsize\bfseries] at (0.98, 1.55) {$j_b$};
\end{scope}

\begin{scope}[xshift=6.0cm, yshift=0cm]
  \node[font=\small\bfseries, text=ink, anchor=west] at (-1.95, 4.25)
    {(b)\enspace Tree $T$ \& chords $L$};
  \fill[navy] (0, 0.60) circle (2.4pt);
  \node[below=2pt, font=\scriptsize, text=navy] at (0, 0.56) {$0$ (gnd)};
  \fill[navy] (0, 3.35) circle (2.4pt);
  \node[above=2pt, font=\scriptsize, text=navy] at (0, 3.38) {$1$ ($v$)};
  \draw[-{Latex[length=2.1mm]}, navy, line width=1.40pt]
    (0, 0.68) -- (0, 3.27);
  \node[fill=white, inner sep=1.8pt, font=\scriptsize\bfseries, text=navy] at (0, 1.98) {tree $s$};
  \draw[-{Latex[length=2.0mm]}, teal, line width=1.05pt]
    (0, 3.35) .. controls (-1.65, 3.0) and (-1.65, 1.0) .. (0, 0.60);
  \node[text=teal, font=\scriptsize\bfseries, anchor=east] at (-1.32, 1.98) {chord $a$};
  \draw[-{Latex[length=2.0mm]}, teal, line width=1.05pt]
    (0, 3.35) .. controls (1.65, 3.0) and (1.65, 1.0) .. (0, 0.60);
  \node[text=teal, font=\scriptsize\bfseries, anchor=west] at (1.32, 1.98) {chord $b$};

  \node[align=center, font=\scriptsize, text=ink, fill=slate!4,
        draw=slate!35, rounded corners=3pt, inner sep=3.5pt] at (0, -0.88)
    {$i = Bj = \begin{bmatrix}1 & 1\\ 1 & 0\\ 0 & 1\end{bmatrix}\!\begin{bmatrix}j_a\\ j_b\end{bmatrix}$\\[3pt]
     \color{crimson}Perimeter: $B\begin{bmatrix}1\\-1\end{bmatrix}\!=\!\begin{bmatrix}0\\1\\-1\end{bmatrix}$};
\end{scope}

\begin{scope}[xshift=11.95cm, yshift=0cm]
  \node[font=\small\bfseries, text=ink, anchor=west] at (-2.35, 4.25)
    {(c)\enspace Modified loop + MOSFET};

  \labNMOS[ink]{0.35}{2.05}{1}{m}
  \node[right=3pt, font=\scriptsize\bfseries, text=ink] at (0.45, 2.05) {$M$};

  \draw[labwire] (m-G) -- (-1.35, 2.05);
  \labDot[ink]{-1.35}{2.05}
  \node[above=2pt, font=\scriptsize, text=ink] at (-1.35, 2.05) {$g$};
  \draw[amber, line width=1.10pt, line cap=round] (-1.35, 2.05) -- (-1.35, 0.45);
  \labGND[amber]{-1.35}{0.45}
  \node[left=2pt, font=\scriptsize\bfseries, text=amber] at (-1.35, 1.25) {$w_g$};

  \draw[labwire] (m-D) -- (0.35, 3.35);
  \labDot[ink]{0.35}{3.35}
  \node[above=2pt, font=\scriptsize, text=ink] at (0.35, 3.35) {$d$};
  \draw[amber, line width=1.10pt, line cap=round, line join=round]
    (0.35, 3.35) -- (1.90, 3.35) -- (1.90, 0.45);
  \labGND[amber]{1.90}{0.45}
  \node[right=2pt, font=\scriptsize\bfseries, text=amber] at (1.90, 1.90) {$w_d$};

  \draw[labwire] (m-S) -- (0.35, 1.15);
  \labDot[ink]{0.35}{1.15}
  \node[right=2pt, font=\scriptsize, text=ink] at (0.35, 1.15) {$s$};
  \draw[amber, line width=1.10pt, line cap=round] (0.35, 1.15) -- (0.35, 0.45);
  \labGND[amber]{0.35}{0.45}
  \node[left=2pt, font=\scriptsize\bfseries, text=amber] at (0.35, 0.80) {$w_s$};

  \draw[-{Latex[length=1.9mm]}, teal, line width=1.05pt]
    (-0.02, 3.25) -- (-0.02, 2.60) node[left=1pt, midway, font=\scriptsize\bfseries]{$B_d j$};

  \node[align=center, font=\scriptsize, text=ink, fill=teal!5,
        draw=teal!35, rounded corners=3pt, inner sep=3.5pt] at (0.25, -0.88)
    {Forward device evaluation (no inversion):\\
     $B_d \delta j = (g_m h_{gs} + g_{ds} h_{ds} + g_{mb} h_{bs})\delta w + \dot{Q}_d$};
\end{scope}
\end{tikzpicture}}
  \caption{Illustration of Modified Loop Analysis. (a)~A three-branch resistive circuit with two fundamental loop currents $j_a$ and $j_b$. (b)~Partition into spanning tree $T=\{s\}$ and chords $L=\{a,b\}$, defining the cycle matrix $B$; the difference $B[1,-1]\tr=[0,1,-1]\tr$ cancels in the shared feed. (c)~For a multi-terminal MOSFET (or current source / DC-open capacitor), keeping spanning-tree voltage drops $w$ ($v_b=Hw$) allows forward device evaluation without inverting branch equations.}
  \label{fig:textbook}
\end{figure}

Consider the three-branch resistive circuit in Fig.~\ref{fig:textbook}(a). A voltage source $V_s$ and a series feed resistor $R_s$ drive two parallel load resistors $R_a$ and $R_b$. For convenience, we group $V_s$ and $R_s$ into a single oriented feed branch $s$ directed upward from ground (node $0$) to the top junction (node $1$, at voltage $v$), and orient branches $a$ and $b$ downward from node $1$ to ground.

In the circuit graph (Fig.~\ref{fig:textbook}(b)), branch $s$ connects all nodes without forming a loop, so we can choose $T = \{s\}$ as a spanning tree. The remaining two branches, $L = \{a, b\}$, are the chords (or links). Adding either chord to $T$ closes a single fundamental cycle. If we denote the current of cycle $a$ (up through $s$ and down through $a$) by $j_a$, and that of cycle $b$ (up through $s$ and down through $b$) by $j_b$, then all three branch currents $i = (i_s, i_a, i_b)\tr$ are given by
\begin{equation}
  i = \begin{bmatrix} i_s \\ i_a \\ i_b \end{bmatrix}
  = \underbrace{\begin{bmatrix} 1 & 1 \\ 1 & 0 \\ 0 & 1 \end{bmatrix}}_{B}
    \begin{bmatrix} j_a \\ j_b \end{bmatrix}.
  \label{eq:simple_B}
\end{equation}
Two basic properties are already visible in~\eqref{eq:simple_B}. First, at node $1$, we have $i_s - i_a - i_b = (j_a + j_b) - j_a - j_b \equiv 0$ regardless of the values of $j_a$ and $j_b$. In other words, KCL is satisfied automatically by the coordinate representation itself. Second, summing voltage drops around each of the two fundamental cycles enforces KVL:
\begin{equation}
  \begin{bmatrix} R_s + R_a & R_s \\ R_s & R_s + R_b \end{bmatrix}
  \begin{bmatrix} j_a \\ j_b \end{bmatrix}
  = V_s \begin{bmatrix} 1 \\ 1 \end{bmatrix}.
  \label{eq:simple_kvl}
\end{equation}
One might ask what happened to the third physical loop in Fig.~\ref{fig:textbook}(a), namely the outer perimeter going down arm $a$ and back up arm $b$. Although it is not listed as a separate column of $B$, it is already spanned by the two columns: setting $j = [1, -1]\tr$ gives $Bj = [0, 1, -1]\tr$, which circulates around the outer loop while contributing zero net current to the shared feed $s$. As we show in Section~\ref{sec:mechanism}, this simple algebraic cancellation is the basic mechanism behind many hidden differential, common-mode, and multi-branch RF instabilities.

\subsection{Modified Loop Coordinates for General Circuits}
We now extend this construction to a general connected circuit with ground node $0$, $n$ non-reference nodes, and $b$ oriented branches. Let $A \in \{-1,0,+1\}^{n\times b}$ be the reduced incidence matrix (with ground row omitted). Choosing a spanning tree $T$ of $n$ branches leaves $\ell = b - n$ chords in $L$, partitioning the columns of $A$ as
\begin{equation}
  A = \begin{bmatrix} A_T & A_L \end{bmatrix}, \qquad \det(A_T) \ne 0.
\end{equation}
From KCL ($A_T i_T + A_L i_L = 0$), the tree-branch currents $i_T$ are uniquely determined by the chord currents $j \equiv i_L \in \mathbb{R}^\ell$. Writing $i = [i_T\tr, i_L\tr]\tr$ gives the fundamental cycle matrix $B \in \{-1,0,+1\}^{b\times \ell}$:
\begin{equation}
  i = B j, \qquad
  B = \begin{bmatrix} -A_T^{-1} A_L \\ I_\ell \end{bmatrix}, \qquad
  A B = 0.
  \label{eq:B_def}
\end{equation}
Because the bottom block of $B$ is the $\ell \times \ell$ identity matrix, its columns are linearly independent and span the entire KCL subspace $\ker(A)$. Note that while a general graph can contain an exponential number of simple cycles, the number of independent chord currents $\ell = b - n$ grows only linearly with circuit size.

If every branch in a circuit had an explicit voltage-from-current relation $v_b = Z(i)$, pure loop analysis ($B\tr Z(Bj) = 0$) would suffice. In practical electronic circuits, however, pure loop analysis fails on three common elements:
\begin{enumerate}[leftmargin=1.5em,itemsep=2pt]
  \item Ideal current sources fix the branch current $i_q = I_s$, leaving the voltage across the source undetermined by the element itself.
  \item Capacitors at DC enforce $i_q = 0$ for any DC voltage, so there is no finite DC resistance to invert.
  \item Multi-terminal transistors (Fig.~\ref{fig:textbook}(c)) define terminal currents and charges as coupled nonlinear functions of all terminal voltages, such as $i_d(v_{gs}, v_{ds}, v_{bs})$ and $Q_k(v_g, v_d, v_s, v_b)$. Their local Jacobian is neither diagonal nor invertible branch by branch.
\end{enumerate}

In MNA, the dual difficulty (ideal voltage sources and inductors, whose currents are not explicit functions of terminal voltages) was solved by keeping node voltages and appending auxiliary currents. Modified Loop Analysis applies the exact dual idea: we keep all $\ell$ chord currents $j$, and supplement them with the $n$ \emph{spanning-tree branch voltage drops} $w = A_T\tr e \in \mathbb{R}^n$, where $e \in \mathbb{R}^n$ is the vector of node voltages. Because all branch voltages satisfy $v_b = A\tr e$ and $e = A_T^{-\mathsf T} w$, every branch voltage in the circuit can be written linearly in terms of $w$:
\begin{equation}
  v_b = H w, \qquad
  H = A\tr A_T^{-\mathsf T} = \begin{bmatrix} I_n \\ A_L\tr A_T^{-\mathsf T} \end{bmatrix}, \qquad
  B\tr H = 0.
  \label{eq:H_def}
\end{equation}
In implementation, neither $A_T^{-1}$ in~\eqref{eq:B_def} nor $A_T^{-\mathsf T}$ in~\eqref{eq:H_def} is formed by matrix inversion. Each column of $B$ is simply the signed path in the spanning tree connecting a chord's two terminals, and each node voltage $e_k$ is accumulated by walking the unique tree path from ground to node $k$.

\begin{proposition}[Completeness and Spanning-Tree Invariance]
\label{prop:invariance}
In any connected oriented network, a pair $(i, v_b)$ satisfies KCL and KVL ($Ai=0$ and $v_b \in \operatorname{im} A\tr$) if and only if there exist unique vectors $j \in \mathbb{R}^{b-n}$ and $w \in \mathbb{R}^n$ such that $i=Bj$ and $v_b=Hw$. If another spanning tree produces cycle matrix $B' = BT$ for an invertible matrix $T \in \mathbb{R}^{\ell\times\ell}$, then the chord currents transform as $j' = T^{-1}j$, leaving the physical branch currents $B'j' = Bj$ unchanged.
\end{proposition}
\begin{proof}
Since $\det(A_T) \ne 0$, $\operatorname{im}(B) = \ker(A)$ has dimension $b-n$ and $\operatorname{im}(H) = \operatorname{im}(A\tr)$ has dimension $n$; uniqueness follows from the identity blocks in~\eqref{eq:B_def}--\eqref{eq:H_def}. Any two bases of $\ker(A)$ are related by $B'=BT$ with nonsingular $T$, so $B'j' = BT(T^{-1}j) = Bj$.
\end{proof}

\subsection{Element Stamps and Newton--Raphson Equations}
With KCL and KVL already satisfied through $i=Bj$ and $v_b=Hw$, the system equations consist simply of the branch constitutive relations, together with any internal device equations (for example, BSIM non-quasistatic charge variables or internal gate and substrate resistance nodes) collected in an internal unknown vector $z \in \mathbb{R}^{n_z}$. Denoting the time-discretized device residuals by $F(i, v_b, z) = 0$, each Newton--Raphson (NR) iteration solves
\begin{equation}
  \begin{bmatrix} F_i B & F_v H & F_z \end{bmatrix}
  \begin{bmatrix} \delta j \\ \delta w \\ \delta z \end{bmatrix}
  = -F(Bj, Hw, z),
  \label{eq:newton_mla}
\end{equation}
where $F_i = \partial F/\partial i$, $F_v = \partial F/\partial v_b$, and $F_z = \partial F/\partial z$. Since there are $b$ branch equations and $n_z$ internal equations in $\ell + n + n_z = (b - n) + n + n_z = b + n_z$ unknowns,~\eqref{eq:newton_mla} is always a square linear system.

\begin{table}[tbp]
  \centering
  \caption{Comparison of element stamps in Modified Nodal Analysis (MNA) and Modified Loop Analysis (MLA). Here $B_q$ and $H_q$ denote row $q$ of $B$ and $H$ for branch $q$ ($p \to n$), and $h_{uv} = H_u - H_v$ represents $e_u - e_v$ along the spanning tree. Backward Euler with step $h$ is used to illustrate time discretization.}
  \label{tab:stamps}
  \footnotesize
  \renewcommand{\arraystretch}{1.28}
  \begin{tabularx}{\linewidth}{@{}l>{\raggedright\arraybackslash}p{4.6cm}>{\raggedright\arraybackslash}X@{}}
    \toprule
    \textbf{Element} & \textbf{MNA Stamp} (KCL rows $+$ aux.\ $i$) & \textbf{MLA Stamp} (Constitutive row $q$ in $j, w, z$) \\
    \midrule
    Resistor $R$ ($g=1/R$) &
    $+g(e_p - e_n)$ in rows $p, n$ &
    $B_q j - g H_q w = 0$ \\

    Capacitor $C$ (DC / AC) &
    $0$ (DC); $+sC(e_p - e_n)$ (AC) &
    $B_q j = 0$ (DC); \quad $B_q j - sC H_q w = 0$ (AC) \\

    Capacitor $C$ (Tran, BE) &
    $+\frac{C}{h}(e_p - e_n) = \frac{C}{h}v_{\rm old}$ in rows $p, n$ &
    $B_q j - \frac{C}{h} H_q w = -\frac{C}{h} v_{q,\rm old}$ \\

    Inductor $L$ (Tran, BE) &
    Add unknown $i_L$; $(e_p-e_n) - \frac{L}{h} i_L = -\frac{L}{h}i_{\rm old}$ &
    $H_q w - \frac{L}{h} B_q j = -\frac{L}{h} i_{q,\rm old}$ \quad (no extra unknown) \\

    Ideal V-Source $V_s$ &
    Add unknown $i_V$; $e_p - e_n = V_s$ &
    $H_q w = V_s$ \quad (current already in $B_q j$) \\

    Ideal I-Source $I_s$ &
    $+I_s$ on RHS of rows $p, n$ &
    $B_q j = I_s$ \quad (voltage drop retained in $w$) \\

    VCVS ($v_q = A_v v_c$) &
    Add unknown $i_E$; $(e_p-e_n) - A_v(e_{cp}-e_{cn}) = 0$ &
    $H_q w - A_v h_{cp,cn} w = 0$ \\

    VCCS ($i_q = g_m v_c$) &
    $+g_m(e_{cp}-e_{cn})$ in rows $p, n$ &
    $B_q j - g_m h_{cp,cn} w = 0$ \\

    4-Term MOSFET (BSIM) &
    Stamp $g_m, g_{ds}, g_{mb}, \frac{\partial Q}{\partial v}$ into 4 nodal KCL rows $+$ internal $z$ rows &
    Port row $d$: $B_d \delta j - (g_m h_{gs} + g_{ds} h_{ds} + g_{mb} h_{bs})\delta w - \sum_k \frac{\partial Q_d}{\partial v_k}\frac{d}{dt}(h_k\delta w) = -F_d$; \quad internal rows $z$ preserved directly \\
    \bottomrule
  \end{tabularx}
\end{table}

Table~\ref{tab:stamps} compares how basic elements and four-terminal MOSFETs enter MNA and MLA. Where MNA introduces extra current unknowns for voltage sources, inductors, and VCVSs, MLA handles them directly through $B_q j$ and $H_q w$. Conversely, for a MOSFET, MLA simply multiplies the standard forward derivatives ($\gm, \gds, \gmb$, and charge derivatives $\partial Q/\partial v$) by the tree-path rows $h_{gs}, h_{ds}, h_{bs}$. No device model equation ever has to be inverted.

\section{Transistor-Level Simulator Architecture}
\label{sec:impl}

\begin{figure}[tbp]
  \centering
  \resizebox{\linewidth}{!}{\begin{tikzpicture}[
  font=\footnotesize\sffamily,
  host/.style={draw=slate, fill=slate!8, rounded corners=4pt, align=center,
               line width=0.8pt, inner sep=4.5pt},
  hook/.style={draw=amber!90!black, fill=amber!10, rounded corners=3.5pt, align=center,
               line width=0.9pt, inner sep=4.5pt},
  core/.style={draw=#1, fill=#1!8, rounded corners=4pt, align=center,
               line width=0.95pt, inner sep=5pt},
  arr/.style={-{Latex[length=2.1mm,width=1.6mm]}, line width=0.9pt, color=#1}
]
\draw[draw=slate!60, fill=slate!3, rounded corners=7pt, line width=0.85pt]
  (-0.35, 4.55) rectangle (15.55, 6.55);
\node[font=\footnotesize\sffamily\bfseries, color=slate, anchor=west] at (-0.1, 6.26)
  {Reused Host SPICE Facilities (Unmodified Compact-Model Code)};

\node[host, text width=2.9cm] (h1) at (1.45, 5.35)
  {\textbf{Deck \& PDK}\\Subcircuit parser,\\model binning};
\node[host, text width=3.3cm] (h2) at (5.35, 5.35)
  {\textbf{Compact Models}\\BSIM3 / BSIM4v5,\\NQS, gate/body $R$};
\node[host, text width=3.1cm] (h3) at (9.45, 5.35)
  {\textbf{Time Integration}\\Gear/Trap companion,\\LTE \& rollback};
\node[host, text width=3.1cm] (h4) at (13.50, 5.35)
  {\textbf{Convergence \& I/O}\\NR limiting, tolerances,\\homotopy \& waveforms};

\draw[arr=slate] (h1) -- (h2);
\draw[arr=slate] (h2) -- (h3);
\draw[arr=slate] (h3) -- (h4);

\node[hook, text width=5.8cm] (hk1) at (3.25, 3.35)
  {\textbf{Setup Hook: Sparse Footprint Recorder}\\
   {\scriptsize Logs matrix pointers \& internal state rows per device}};
\node[hook, text width=6.0cm] (hk2) at (11.65, 3.35)
  {\textbf{Iteration Hook: Modified-Loop Solve}\\
   {\scriptsize Solves in $(j,w,z)$; writes node voltages back to host}};

\draw[arr=amber!90!black] (h2.south) -- ++(0,-0.25) -| ([xshift=0.5cm]hk1.north);
\draw[arr=amber!90!black] (h3.south) -- ++(0,-0.25) -| ([xshift=-1.2cm]hk2.north);
\draw[arr=amber!90!black] ([xshift=1.4cm]hk2.north) -- ++(0,0.28) -| (h4.south);

\draw[draw=fixblue!55, fill=fixblue!3, rounded corners=7pt, line width=0.9pt]
  (-0.35, -1.15) rectangle (15.55, 1.90);
\node[font=\footnotesize\sffamily\bfseries, color=fixblue, anchor=west] at (-0.1, -0.84)
  {LoopSPICE Modified-Loop Equation \& Stability Engine};

\node[core=navy, text width=6.6cm] (e1) at (3.35, 0.72)
  {\textbf{Passive-Chord Reduced Mode (Standard Analyses)}\\[2pt]
   {\scriptsize In-place substitution $v_p\!=\!v_n + j_g/g$ (scaled);\\
    reuses host Sparse LU without growing matrix size}};

\node[core=teal, text width=7.2cm] (e2) at (11.45, 0.72)
  {\textbf{Explicit Unmerged Loop Mode (Modal Analysis)}\\[2pt]
   {\scriptsize Spanning forest \& cycle maps $(B, H)$ with unmerged ports;\\
    exports loop currents $i\!=\!Bj$ and pencil $P(s)\!=\!G+sE$}};

\draw[arr=navy] ([xshift=-1.8cm]hk1.south) -- ([xshift=-1.9cm]e1.north);
\draw[arr=teal] ([xshift=1.8cm]hk1.south) -- ++(0,-0.42) -| ([xshift=-2.3cm]e2.north);
\draw[arr=navy] ([xshift=2.2cm]e1.north) -- ++(0,0.72) -| ([xshift=-2.2cm]hk2.south);
\draw[arr=teal] ([xshift=1.2cm]e2.north) -- ([xshift=1.0cm]hk2.south);
\end{tikzpicture}}
  \caption{Architecture of LoopSPICE built atop \texttt{ngspice}. Recording sparse matrix pointers at setup time and solving in modified loop coordinates at each iteration allows all built-in compact models, limiting functions, and time-integration controls to run without modification.}
  \label{fig:arch}
\end{figure}
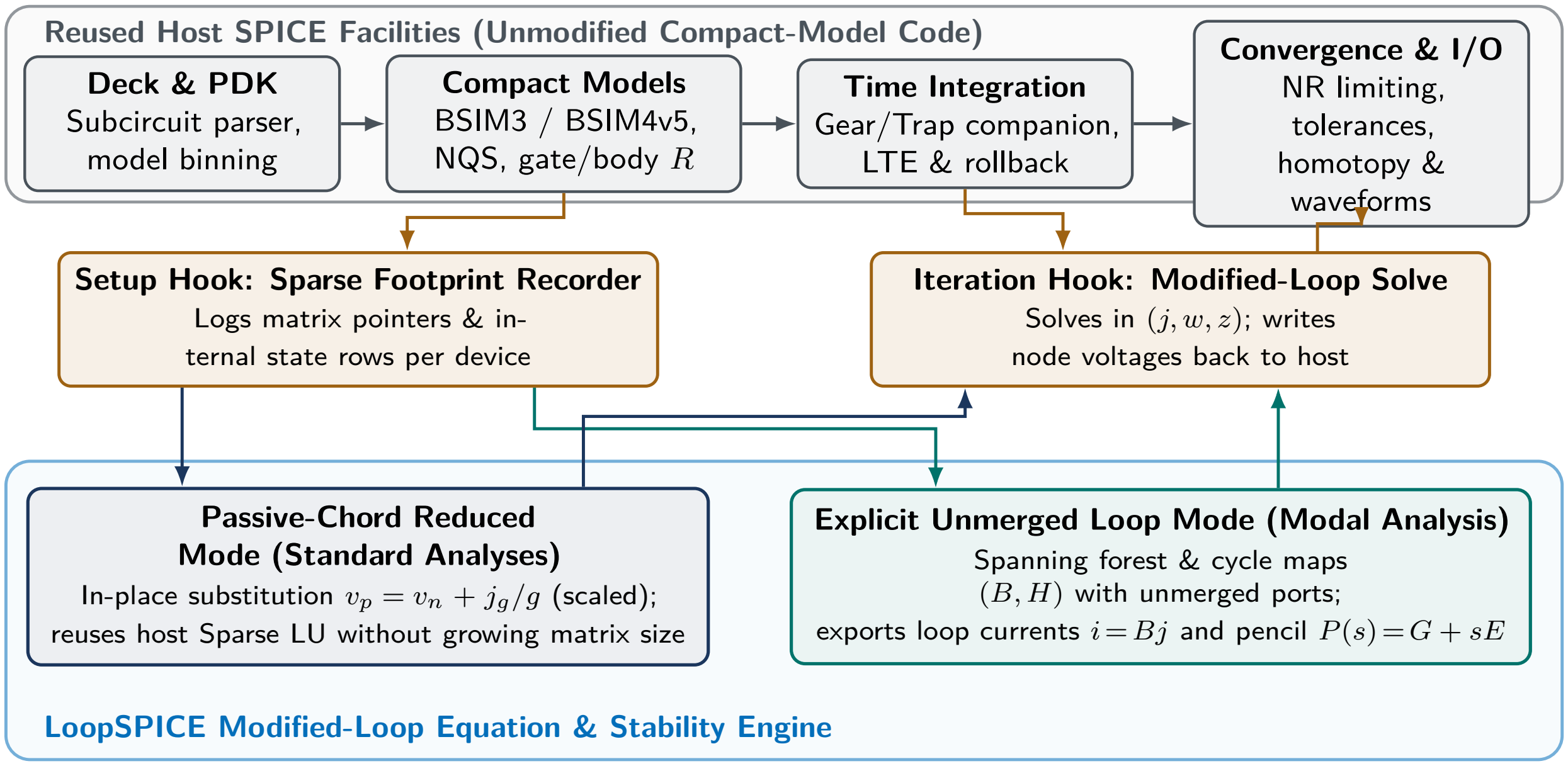

Writing a new circuit simulator from scratch to support modern foundry PDKs is a large undertaking, mainly because industrial compact models (such as binned BSIM4v5 with parasitic diodes, substrate networks, and non-quasistatic states) involve hundreds of thousands of lines of tested C code, paired with step-control and voltage-limiting heuristics (\texttt{pnjlim}, \texttt{fetlim}). Fortunately, changing how network equations are formulated does not require rewriting device models. In LoopSPICE, we separate device evaluation from network assembly and embed the modified-loop solver into \texttt{ngspice}~\cite{ngspice} through two small hooks (Fig.~\ref{fig:arch}). Note that this methodology is not specific to \texttt{ngspice}: because device evaluation is decoupled from network equation assembly, the same modified-loop formulation can be implemented equally well in other open-source simulators such as Xyce~\cite{xyce}, or as an equation engine in modular prototyping frameworks such as Berkeley MAPP~\cite{mapp_cicc2015,mapp_nemo2015}.

\subsection{Reusing Compact Models via Setup-Time Footprint Recording}
When \texttt{ngspice} sets up a circuit, each device model calls an allocation routine (\texttt{SMPmakeElt}) to request pointers for every matrix location $(r, c)$ it will stamp during DC, transient, or AC loading. By wrapping this call during device setup, LoopSPICE records the exact sparse Jacobian footprint of every device instance without touching any compact-model code.

This mechanism handles complex device models automatically. If a BSIM4 or bipolar instance allocates internal nodes for gate, source, or substrate resistance, or adds non-conservative internal state rows (such as NQS charge-deficit variables whose column entries do not sum to zero), those dependencies show up directly in the recorded footprint. Standard two-terminal and controlled elements (resistors, capacitors, inductors, independent and controlled sources) are registered as individual branches and ordered when growing the spanning tree: voltage-defined branches first, resistive branches next, capacitive and multiport terminals next, and current sources or small \texttt{gmin} shunts last. Multi-terminal semiconductor devices are connected through ground-referenced terminal ports, while internal non-conservative state rows are kept in $z$.

During each NR step or AC frequency solve, \texttt{ngspice} runs its usual device-loading routines to evaluate currents, charges, voltage limiting, and partial derivatives. LoopSPICE maps those values through $B$ and $H$ to form~\eqref{eq:newton_mla}, solves for $(\delta j, \delta w, \delta z)$, and writes the resulting node voltages back into the simulator's solution vector. Convergence testing, local truncation error (LTE) timestep control, source stepping, and waveform saving then proceed just as in standard SPICE.

\subsection{Two Solver Modes: Passive-Chord Reduction and Explicit Loops}
Simulating tens of thousands of time steps in a nonlinear oscillator and extracting exact closed-circuit poles from an amplifier place different demands on the linear solver. LoopSPICE therefore provides two consistent modes built on the same device evaluations:

\begin{enumerate}[leftmargin=1.5em,itemsep=3pt]
  \item \textbf{Passive-chord reduction for routine DC, AC, and transient simulation.}
  In standard analyses, we can select an independent set of passive chords whose companion conductance $g$ is nonzero (resistors, as well as transient or nonzero-frequency capacitors) and introduce their chord currents in place. For a chord from node $p$ to node $n$ with $j_g = g(v_p - v_n)$, substituting
  \begin{equation}
    v_p = v_n + \frac{j_g}{g}
    \label{eq:chord_sub}
  \end{equation}
  replaces column $p$ of the matrix with a chord-current unknown by adding column $p$ into column $n$ and scaling column $p$ by $1/g$. Because capacitor companion conductances $g = \alpha_0 C$ change by orders of magnitude as the transient timestep varies, we scale current columns by the nearest power of two so that matrix conditioning stays well behaved. All pointer indirections are set up once before simulation begins, so this mode reuses the host sparse LU factorization without enlarging the matrix.

  \item \textbf{Explicit unmerged loop mode for stability and branch-current analysis.}
  For closed-circuit eigenvalue analysis, dividing a capacitor column by $sC$ in~\eqref{eq:chord_sub} would make the coordinate scaling depend on frequency and destroy the linear pencil form $P(s) = G + sE$. Likewise, merging parallel branches hides how current splits between individual devices. In explicit mode, LoopSPICE keeps device ports unmerged, builds the full spanning forest and cycle maps $(B, H)$ (favoring grounded ports on larger circuits to keep tree paths short), solves~\eqref{eq:newton_mla} with sparse LU, and exports both physical branch currents $i = Bj$ and the affine descriptor matrices $(G, E)$.
\end{enumerate}

\subsection{Branch Identifiability vs.\ Aggregated Nodal Matrices}
\label{sec:identifiability}
Keeping branches unmerged in explicit loop mode also preserves circuit information that is lost once device stamps are summed into nodal KCL rows. Consider a two-node circuit with grounded unit capacitors $E = C_0 I_2$ and nodal conductance matrix
\begin{equation}
  G = g \begin{bmatrix} 1 & -1 \\ -2 & 1 \end{bmatrix},
\end{equation}
which has an unstable pole at $p = (\sqrt{2}-1)g/C_0 > 0$. Suppose Circuit~A implements the $(1,2)$ coupling with a single transconductor of gain $-g$, while Circuit~B connects two parallel transconductors of gains $-3g$ and $+2g$ across the same nodes. Their assembled MNA matrices $(G, E)$ are identical entry for entry. Looking only at the nodal matrices, there is no way to tell that Circuit~B contains two opposing paths carrying three times the net current, or to predict what happens if one of those devices is resized. Keeping unmerged branch ports in LoopSPICE (along with per-transistor channel transconductance exports) retains this device-level distinction directly in the simulator.

\section{Closed-Circuit Loop Stability, Localization, and Stabilization}
\label{sec:mechanism}

A common question about loop-based simulation is how an arbitrary spanning tree relates to the physical feedback loops of a circuit. One might assume that each column of $B$ is tested one by one for stability. That is not how the method works. The columns of $B$ are chosen purely from graph connectivity; they know nothing about transistor transconductances, bias currents, or phase shifts. Instead, closed-circuit stability diagnosis in LoopSPICE proceeds in three steps:
(i)~generalized eigenanalysis of the intact circuit automatically combines the fundamental cycles into the physical unstable loop;
(ii)~multi-forest sparse cycle pursuit expresses that eigenvector as a few readable current loops on the schematic; and
(iii)~subspace rank rules and adjoint residue sensitivities guide the placement and sizing of passive damping elements.

\subsection{Closed-Circuit Descriptor Eigenanalysis and Tree Invariance}
Linearizing the explicit modified-loop equations~\eqref{eq:newton_mla} around a DC operating point $x_* = (j_*, w_*, z_*)$ produces a homogeneous linear DAE
\begin{equation}
  E\,\delta\dot{x} + G\,\delta x = 0, \qquad
  P(s) = G + sE,
  \label{eq:pencil}
\end{equation}
where $G$ contains the static partial derivatives and $E$ contains all capacitive, inductive, and device-charge derivatives. Looking for exponential solutions $\delta x(t) = r e^{pt}$ leads to the right and left generalized eigenvalue problems
\begin{equation}
  (G + p E) r = 0, \qquad l\herm (G + p E) = 0.
  \label{eq:geig}
\end{equation}
For a regular descriptor pencil, infinite generalized eigenvalues correspond to algebraic constraints, while finite eigenvalues $p$ are the natural poles of the closed circuit. Any finite pole with $\re(p) > 0$ indicates a growing mode around the operating point, oscillating at frequency $f = |\im p|/(2\pi)$ when $\im p \ne 0$.

In implementation, we obtain $G = \re P(\mathrm{j}\omega)$ and $E = \im P(\mathrm{j}\omega)/\omega$ directly from the unfactored explicit AC matrix. Evaluating at three distinct frequencies allows us to check that $P(\mathrm{j}\omega)$ is indeed affine in frequency before solving~\eqref{eq:geig} (catching any frequency-tabulated elements that would require rational fitting). After balancing row and column norms of $(G, \omega_0 E)$, we solve~\eqref{eq:geig} using the QZ algorithm~\cite{qz1973}. When $G$ is nonsingular and $J$ indexes the nonzero columns of $E$, we can also compute all finite poles from the smaller standard matrix $(G^{-1} E_{:,J})_{J,:}$ via negative reciprocation, reducing the eigenproblem dimension to the number of active dynamic variables without dropping any finite eigenvalue.

\begin{theorem}[Spectral Equivalence and Physical Current Invariance]
\label{thm:equiv}
Let $(G_{\rm MNA}, E_{\rm MNA})$ and $(G_{\rm MLA}, E_{\rm MLA})$ be the linearized descriptor pencils of the same circuit at the same operating point, keeping identical compact-model internal states and constraints. Then:
\begin{enumerate}[leftmargin=1.5em,itemsep=1pt]
  \item Both pencils have the exact same finite poles $\{p_k\}$, with the same algebraic and geometric multiplicities.
  \item For any right eigenvector $r = [r_j\tr, r_w\tr, r_z\tr]\tr$ of $(G_{\rm MLA}, E_{\rm MLA})$, the physical branch-current vector $i_{\rm mode} = B r_j$ is independent of the choice of spanning tree and satisfies KCL ($A i_{\rm mode} = 0$).
\end{enumerate}
\end{theorem}
\begin{proof}
By Proposition~\ref{prop:invariance}, $(i, v_b) = (Bj, Hw)$ maps the $(j, w)$ coordinates one-to-one onto the Kirchhoff-admissible MNA subspace while leaving internal states $z$ unchanged. Hence the finite regular blocks of $G_{\rm MNA} + sE_{\rm MNA}$ and $G_{\rm MLA} + sE_{\rm MLA}$ are related by strict system equivalence, preserving all finite eigenvalues and mapping eigenvectors bijectively. Changing the spanning tree replaces $B$ by $B' = BT$ and $r_j$ by $r'_j = T^{-1} r_j$, so $B' r'_j = B r_j$.
\end{proof}

\subsection{Why Nodal Impedance Analysis Misses Loop Instabilities}
\label{sec:nodal_vs_loop}
Theorem~\ref{thm:equiv} naturally raises a practical question. If the linearized MNA matrices contain the same finite poles, why do conventional nodal impedance checks still miss loop instabilities?

\begin{figure}[tbp]
  \centering
  \resizebox{\linewidth}{!}{\begin{tikzpicture}[font=\footnotesize]

\begin{scope}[xshift=0cm, yshift=0cm]
  \node[font=\small\bfseries, text=ink, anchor=west] at (-0.50, 4.75)
    {(a)\enspace Nodal instability: seen by $Y_{11}(s)$};

  \labCV[ink]{0.55}{0.55}{2.95}
  \node[left=5pt, font=\scriptsize, text=ink] at (0.45, 1.75) {$C$};
  \labRV[ink]{2.35}{0.55}{2.95}
  \node[left=4pt, font=\scriptsize, text=ink] at (2.28, 1.75) {$G_L$};
  \labVCCSV[crimson]{4.25}{2.95}{0.55}
  \node[right=7pt, text=crimson, font=\scriptsize\bfseries] at (4.35, 1.75) {$-g_{\rm neg} v_1$};

  \draw[labwire] (0.55, 2.95) -- (4.25, 2.95) (0.55, 0.55) -- (4.25, 0.55);
  \labDot[ink]{2.35}{0.55}
  \labGND[ink]{2.35}{0.55}
  \labDot[ink]{2.35}{2.95}
  \node[above right=2pt, font=\scriptsize\bfseries, text=ink] at (2.40, 2.95) {node $v_1$};

  \draw[-{Latex[length=1.9mm]}, fixblue, line width=0.95pt] (2.35, 3.80) -- (2.35, 3.15);
  \node[above=1pt, font=\scriptsize, text=fixblue] at (2.35, 3.78) {nodal probe $i_{\rm test}$};

  \node[draw=slate!45, fill=slate!3, rounded corners=3pt, align=left, font=\scriptsize,
        text=ink, inner sep=4.5pt, text width=6.80cm, anchor=north west] at (-0.45, -0.22)
    {$Y_{11}(s) = (G_L - g_{\rm neg}) + sC$,\enspace $p = (g_{\rm neg}-G_L)/C > 0$.\\
     DC Jacobian diagonal $G_{11} = G_L - g_{\rm neg} < 0$: immediately\\
     flagged by single-node driving-point impedance at $v_1$.};
\end{scope}

\begin{scope}[xshift=8.85cm, yshift=0cm]
  \node[font=\small\bfseries, text=ink, anchor=west] at (-1.05, 4.75)
    {(b)\enspace Loop instability: hidden from $Y_{\rm in}(s)$};

  \labVV[ink]{2.55}{0.55}{1.80}
  \node[left=7pt, font=\scriptsize, text=ink] at (2.55, 1.18) {$V_s$};
  \labRV[ink]{2.55}{1.80}{3.35}
  \node[left=4pt, font=\scriptsize, text=ink] at (2.48, 2.58) {$R_s$};
  \labDot[ink]{2.55}{0.55}
  \labGND[ink]{2.55}{0.55}
  \labDot[ink]{2.55}{3.35}
  \node[below right=2pt, font=\scriptsize\bfseries, text=ink] at (2.62, 3.30) {$v\ (\delta v\!=\!0)$};

  \draw[labwire] (0.0, 3.35) -- (5.1, 3.35) (0.0, 0.55) -- (5.1, 0.55);
  \foreach \x in {0.0, 5.1}{
    \labVCVSV[ink]{\x}{2.32}{3.35}
    \labLV[ink]{\x}{1.40}{2.32}
    \labRV[ink]{\x}{0.55}{1.40}
  }
  \node[right=7pt, font=\scriptsize, text=ink] at (0.05, 2.84) {$k u_b$};
  \node[left=7pt, font=\scriptsize, text=ink] at (5.05, 2.84) {$k u_a$};
  \node[right=5pt, font=\scriptsize, text=ink] at (0.05, 1.86) {$L$};
  \node[left=4pt, font=\scriptsize, text=ink] at (5.05, 1.86) {$L$};
  \node[right=4pt, font=\scriptsize, text=ink] at (0.05, 0.98) {$R$};
  \node[left=4pt, font=\scriptsize, text=ink] at (5.05, 0.98) {$R$};

  \draw[-{Latex[length=2.1mm]}, crimson, line width=1.25pt] (-0.52, 2.85) -- (-0.52, 1.05)
    node[left=1pt, midway, font=\scriptsize\bfseries]{$+d$};
  \draw[-{Latex[length=2.1mm]}, crimson, line width=1.25pt] (5.62, 1.05) -- (5.62, 2.85)
    node[right=1pt, midway, font=\scriptsize\bfseries]{$-d$};
  \draw[-{Latex[length=1.9mm]}, crimson, line width=0.95pt, dashed] (4.4, 3.88) -- (0.7, 3.88)
    node[above=2pt, midway, font=\scriptsize\bfseries]{circulating loop $i_{\rm mode}=B[1,-1]\tr$};

  \node[draw=crimson!45, fill=crimson!3, rounded corners=3pt, align=left, font=\scriptsize,
        text=ink, inner sep=4.5pt, text width=7.05cm, anchor=north west] at (-1.05, -0.22)
    {Diagonal $-M_{ii}/L < 0$ (each loop looks stable alone); $\delta v\!=\!0$, $\delta i_s\!=\!0$.\\
     Driving-point $Y_{\rm in}(s) = 2/[sL+2R_s+(1+k)R]$ misses $p_d > 0$.\\
     Closed-circuit loop eigenproblem captures $B[1,-1]\tr$ directly.};
\end{scope}
\end{tikzpicture}}
  \caption{Difference between a nodal instability and a loop instability. (a)~In a nodal instability (negative conductance $-g_{\rm neg}$ shunting node $v_1$), the driving-point admittance $Y_{11}(s)$ and DC Jacobian diagonal $G_{11} < 0$ reveal the unstable pole directly at node $v_1$. (b)~In a loop instability (cross-coupled arms sharing feed $R_s$), each individual loop is damped on its diagonal and the modal voltage at the shared node is zero ($\delta v = 0$), causing pole-zero cancellation in $Y_{\rm in}(s)$. Modified loop coordinates capture the circulating current $i_{\rm mode} = B[1,-1]\tr$ directly.}
  \label{fig:nodal_vs_loop}
\end{figure}
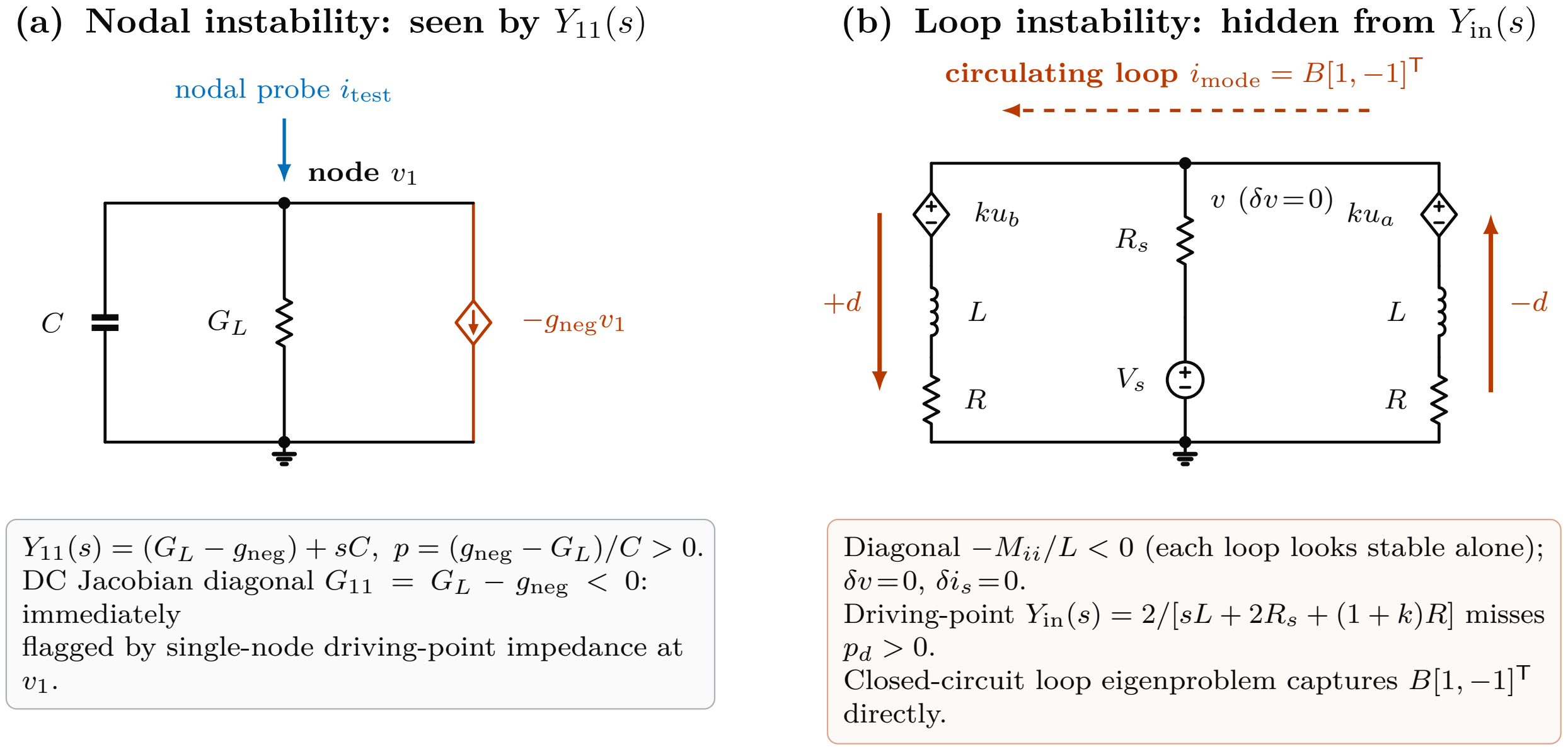

The reason lies in the difference between probing impedances at nodes and solving the closed-circuit loop equations, as illustrated in Fig.~\ref{fig:nodal_vs_loop}. In an MNA workflow, it is common to inspect the driving-point admittance $Y_{kk}(s)$ at selected nodes, or to look for negative diagonal entries or negative real eigenvalues of the DC Jacobian $G_{\rm MNA}$. When an instability is genuinely \emph{nodal}---for instance, an active negative conductance $-g_{\rm neg}$ in parallel with $G_L$ and $C$ from node $v_1$ to ground (Fig.~\ref{fig:nodal_vs_loop}(a))---this works well: $Y_{11}(s) = (G_L - g_{\rm neg}) + sC$ and $G_{11} = G_L - g_{\rm neg} < 0$ immediately flag the unstable pole $p = (g_{\rm neg} - G_L)/C > 0$.

A circulating \emph{loop} instability behaves quite differently (Fig.~\ref{fig:nodal_vs_loop}(b)):
\begin{enumerate}[leftmargin=1.5em,itemsep=2pt]
  \item \emph{Zero voltage swing at shared junctions.} When an oscillating current circulates around a closed loop across matched or opposing branches ($i_{\rm mode} = [0, +d, -d]\tr$), the net incremental current entering the shared node is zero ($\delta i_s = 0$) and the modal voltage at that node vanishes ($\delta v = 0$). Any driving-point impedance measured at that node suffers an exact pole-zero cancellation and misses the mode completely.
  \item \emph{Stable individual diagonals and reactive phase lag.} Checking the static DC Jacobian $G_{\rm MNA}$ alone ignores the reactive matrix $E$ that produces phase shift around multi-stage feedback rings. Moreover, every diagonal block can remain positively damped on its own while off-diagonal coupling drives a combined cycle unstable.
  \item \emph{No direct branch currents in nodal eigenvectors.} Even if one runs a full generalized eigensolver on the MNA pencil, the resulting eigenvectors describe node voltages rather than oriented branch currents. Seeing how current circulates through parallel compensation networks, supply bondwires, and active devices still requires back-calculating branch currents from constitutive stamps.
\end{enumerate}
In modified loop coordinates, by contrast, circulating currents appear directly as $i_{\rm mode} = B r_j$.

\subsection{How Fundamental Cycles Combine Automatically, and Sparse Cycle Pursuit}
\label{sec:sparse}
\begin{figure}[tbp]
  \centering
  \resizebox{\linewidth}{!}{\begin{tikzpicture}[font=\footnotesize]

\begin{scope}[xshift=0cm]
  \node[font=\small\bfseries, text=ink, anchor=west] at (-3.75, 5.75)
    {(a)\enspace Cross-coupled arms \& emergent perimeter loop};

  \labVV[ink]{0.0}{0.0}{2.05}
  \node[left=7pt, font=\scriptsize, text=ink] at (0.0, 1.02) {$V_s$};
  \labRV[ink]{0.0}{2.05}{4.50}
  \node[left=4pt, font=\scriptsize, text=ink] at (-0.05, 3.28) {$R_s$};
  \labDot[ink]{0.0}{4.50}
  \node[below right=2pt, font=\scriptsize\bfseries, text=ink] at (0.05, 4.45) {$v\ (\delta i_s\!=\!0)$};

  \draw[labwire] (-3.15, 4.50) -- (3.15, 4.50) (3.15, 0.0) -- (-3.15, 0.0);
  \labDot[ink]{0.0}{0.0}
  \labGND[ink]{0.0}{0.0}

  \labVCVSV[ink]{-3.15}{3.05}{4.50}
  \node[right=7pt, font=\scriptsize, text=ink] at (-3.15, 3.78) {$k c_a$};
  \labDot[ink]{-3.15}{3.05}
  \labLV[ink]{-3.15}{1.55}{3.05}
  \node[right=5pt, font=\scriptsize, text=ink] at (-3.10, 2.30) {$L$};
  \labDot[ink]{-3.15}{1.55}
  \node[right=3pt, font=\scriptsize, text=ink] at (-3.12, 1.55) {$u_a$};
  \labRV[ink]{-3.15}{0.0}{1.55}
  \node[right=4pt, font=\scriptsize, text=ink] at (-3.10, 0.78) {$R$};

  \labVCVSV[ink]{3.15}{3.05}{4.50}
  \node[left=7pt, font=\scriptsize, text=ink] at (3.15, 3.78) {$k c_b$};
  \labDot[ink]{3.15}{3.05}
  \labLV[ink]{3.15}{1.55}{3.05}
  \node[left=4pt, font=\scriptsize, text=ink] at (3.12, 2.30) {$L$};
  \labDot[ink]{3.15}{1.55}
  \node[left=3pt, font=\scriptsize, text=ink] at (3.12, 1.55) {$u_b$};
  \labRV[ink]{3.15}{0.0}{1.55}
  \node[left=4pt, font=\scriptsize, text=ink] at (3.10, 0.78) {$R$};

  \draw[-{Latex[length=2.2mm]}, crimson, line width=1.25pt]
    (-3.70, 3.55) -- (-3.70, 1.05) node[left=1pt, midway, font=\scriptsize\bfseries]{$+d$};
  \draw[-{Latex[length=2.2mm]}, crimson, line width=1.25pt]
    (3.75, 1.05) -- (3.75, 3.55) node[right=1pt, midway, font=\scriptsize\bfseries]{$-d$};
  \draw[-{Latex[length=1.9mm]}, crimson, line width=1.0pt, dashed]
    (2.55, 4.90) -- (-2.55, 4.90) node[above=2pt, midway, font=\scriptsize\bfseries]{unstable eigenvector $B[1,-1]\tr$};
\end{scope}

\begin{scope}[xshift=7.85cm, yshift=0.95cm]
  \node[font=\small\bfseries, text=ink, anchor=west] at (-0.65, 4.80)
    {(b)\enspace Selective differential bridge ($R_{\rm br}$)};

  \foreach \h/\sense/\out/\ctrl/\arm in {3.05/b/a/a/a, 0.85/a/b/b/b}{
    \draw[labwire] (0.0, \h) node[left, font=\scriptsize]{$u_\sense$} -- (0.85, \h);
    \draw[labwire, fill=slate!5] (0.85, \h-0.38) -- (0.85, \h+0.38) -- (1.68, \h) -- cycle;
    \node[text=ink, font=\scriptsize\bfseries] at (1.12, \h) {$1$};
    \draw[labwire] (1.68, \h) -- (2.15, \h);
    \labRH[ink]{2.15}{4.35}{\h}
    \node[above=4pt, font=\scriptsize, text=ink] at (3.25, \h) {$R_g$};
    \labDot[fixblue]{4.35}{\h}
    \node[above right=1pt, font=\scriptsize, text=ink] at (4.38, \h) {$c_\ctrl$};
    \draw[labwire] (4.35, \h) -- (5.40, \h);
    \node[right, text=ink, font=\scriptsize] at (5.40, \h) {arm $\arm$: $k c_\ctrl$};
  }
  \labRV[fixblue]{4.35}{0.85}{3.05}
  \node[left=4pt, font=\scriptsize\bfseries, text=fixblue] at (4.28, 1.95) {$R_{\rm br}$};

  \node[align=left, font=\scriptsize, text=ink, fill=fixblue!4,
        draw=fixblue!40, rounded corners=3.5pt, inner sep=4.5pt, anchor=north west]
        at (-0.2, -0.25)
    {\textbf{\color{fixblue}Zero impact on common mode \& DC:}\\
     $u_a\!=\!u_b \Rightarrow i_{\rm br}\!=\!0$, $p_c$ and $Y_{\rm in}(s)$ unchanged.\\
     \textbf{\color{crimson}Attenuates perimeter mode ($u_a\!\ne\!u_b$):}\\
     $k_d = k\dfrac{R_{\rm br}}{R_{\rm br}+2R_g} < 1 \iff R_{\rm br} < \dfrac{2R_g}{k-1}$.};
\end{scope}
\end{tikzpicture}}
  \caption{Analytical example showing how fundamental cycles combine into an unstable loop. (a)~Each fundamental loop ($j_a$ or $j_b$) is damped when viewed alone, yet the unstable eigenvector forms $B[1,-1]\tr$, producing a growing outer-perimeter current ($\pm d$) with $\delta i_s = 0$ in the feed. (b)~Adding a bridge resistor $R_{\rm br}$ (solid blue) across the control nodes damps the perimeter mode without disturbing the DC bias or common-mode response.}
  \label{fig:twoloop_schem}
\end{figure}
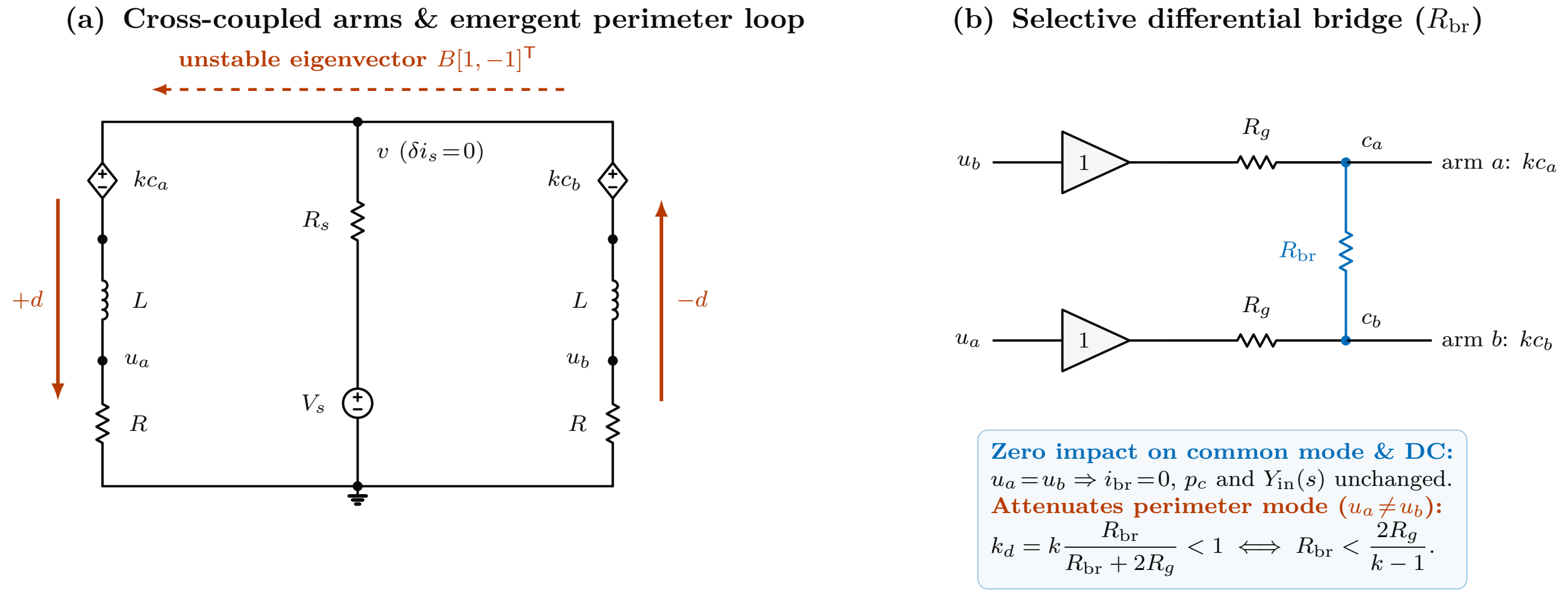

To see in detail how eigenanalysis combines arbitrary fundamental cycles into a physical unstable loop, let us examine a simple analytical example. Figure~\ref{fig:twoloop_schem}(a) extends the shared-feed resistor circuit of Fig.~\ref{fig:textbook}(a) by adding arm inductances $L$ and cross-coupled controlled voltage sources $k c_a$ and $k c_b$. With the bridge in Fig.~\ref{fig:twoloop_schem}(b) left open, $c_a = u_b = R j_b$ and $c_b = u_a = R j_a$, so each arm's source is driven by the current in the opposite arm.

\begin{figure}[tbp]
  \centering
  \includegraphics[width=\linewidth]{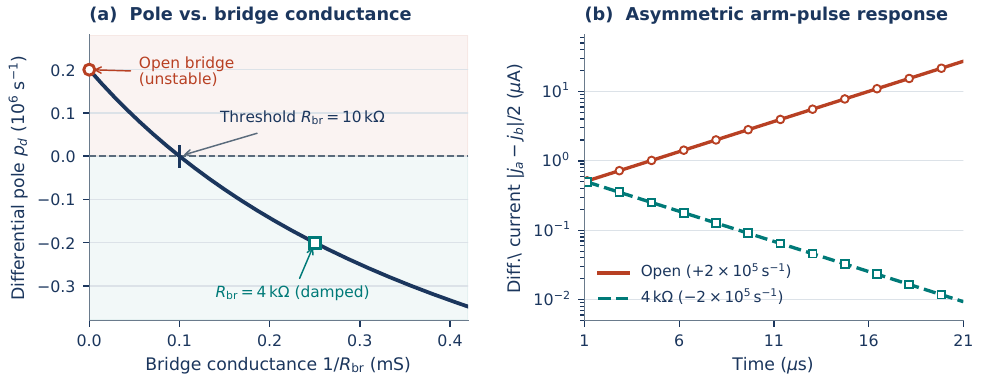}
  \caption{Analytical and transient behavior of the two-loop example ($R_s=R=R_g=1\kohm$, $L=1\text{ mH}$, $k=1.2$). (a)~Differential pole $p_d$ versus bridge conductance $1/R_{\rm br}$, crossing zero at $R_{\rm br}=10\kohm$. (b)~Response to a small asymmetric pulse in arm~$a$, showing exponential growth with the bridge open and matching decay with $R_{\rm br}=4\kohm$.}
  \label{fig:bridge}
\end{figure}

Writing KVL around the two fundamental loops $j_a$ and $j_b$ gives
\begin{equation}
  L \begin{bmatrix} \dot{j}_a \\ \dot{j}_b \end{bmatrix}
  = V_s \begin{bmatrix} 1 \\ 1 \end{bmatrix}
  - \underbrace{\begin{bmatrix} R_s + R & R_s + kR \\ R_s + kR & R_s + R \end{bmatrix}}_{M}
    \begin{bmatrix} j_a \\ j_b \end{bmatrix}.
  \label{eq:twoloop_ode}
\end{equation}
Notice that both diagonal entries of $-M/L$ are equal to $-(R_s+R)/L < 0$. If we checked each fundamental cycle separately while holding the other fixed, both loops would look well damped. Transforming to common and differential combinations $c = (\delta j_a + \delta j_b)/2$ and $d = (\delta j_a - \delta j_b)/2$, however, diagonalizes~\eqref{eq:twoloop_ode} into
\begin{align}
  p_c &= -\frac{2R_s + (1+k)R}{L} < 0, & r_c &= \begin{bmatrix} 1 \\ 1 \end{bmatrix}, \\
  p_d &= \frac{(k-1)R}{L}, & r_d &= \begin{bmatrix} 1 \\ -1 \end{bmatrix}.
  \label{eq:twoloop_poles}
\end{align}
Whenever $k > 1$, we have $p_d > 0$. Without any hint about circuit symmetry, the eigenvector $r_d = [1, -1]\tr$ automatically takes the difference of the two fundamental cycles to form the outer perimeter loop $B r_d = [0, 1, -1]\tr$. Because the feed entry is zero, the driving-point admittance seen by the supply source,
\begin{equation}
  Y_{\rm in}(s) = \frac{\delta i_s(s)}{\delta V_s(s)} = \frac{2}{sL + 2R_s + (1+k)R},
  \label{eq:twoloop_yin}
\end{equation}
contains only $p_c$ and gives no indication that $p_d$ is in the RHP. At the same time, looking at the perimeter eigenvector immediately suggests a clean fix: place a bridge resistor $R_{\rm br}$ between the opposite-moving control nodes $c_a$ and $c_b$ (drawn in solid blue in Fig.~\ref{fig:twoloop_schem}(b)). Because $c_a = c_b$ at DC and under any common-mode input, $R_{\rm br}$ carries zero current in normal operation---leaving the DC operating point, $p_c$, and $Y_{\rm in}(s)$ completely unchanged---while attenuating the differential gain to $k_d = k R_{\rm br}/(R_{\rm br} + 2R_g)$. This stabilizes the circuit whenever $R_{\rm br} < 2R_g/(k-1)$, as verified numerically in Fig.~\ref{fig:bridge} for $R_s=R=R_g=1\kohm$, $L=1\text{ mH}$, and $k=1.2$.

In a real transistor circuit with dozens of devices, the unstable eigenvector $r_j$ typically has nonzero components across many arbitrary spanning-tree chords. Although $q = B r_j / \|B r_j\|_2$ gives the exact tree-invariant branch currents, simply sorting individual branches by current magnitude does not group them into closed loops that a designer can trace on a schematic.

To turn $q$ into a few human-readable physical loops, we use Orthogonal Matching Pursuit (OMP) over a multi-forest cycle dictionary, summarized in Algorithm~\ref{alg:sparse}. The idea is straightforward. Enumerating all simple cycles in a circuit graph can blow up exponentially, whereas constructing a spanning forest takes linear time and yields $\ell$ fundamental cycles. By growing several spanning forests under different edge orderings---specifically, netlist order, descending modal current $|q_e|$ (which favors putting high-current branches into the tree so short local loops close around them), and a handful of randomized orderings---we collect a candidate dictionary $\mathcal{H}$ of short physical loops. At each step of pursuit, we pick the cycle $h^* \in \mathcal{H}$ most aligned with the unexplained current residual $e$, refit all selected complex loop amplitudes $z_k$ by least squares so shared branches cancel properly in phase, and record the cumulative explained current energy $F_k = 1 - \|e\|_2^2$. When needed, one can also eliminate non-chord variables by Schur complement at $s = \mathrm{j}\omega$ to inspect the multi-loop return relation $(I + T(\mathrm{j}\omega))j = f$ without cutting the circuit.

\begin{algorithm}[tbp]
\caption{Multi-Forest Greedy Sparse Cycle Pursuit}
\label{alg:sparse}
\begin{algorithmic}[1]
\Require Unstable right eigenvector $r_j$, cycle matrix $B$, physical branch graph $\mathcal{G}=(\mathcal{V},\mathcal{E})$
\Ensure Sparse list of oriented physical cycles $\{(h_m, z_m)\}_{m=1}^K$ and explained energy $F_k$
\State $q \gets B r_j / \|B r_j\|_2$ \Comment{Unit-norm, tree-invariant complex branch currents ($A q = 0$)}
\State Build edge orderings $\Pi = \{\pi_{\rm netlist},\, \pi_{\rm desc(|q|)},\, \pi_{\rm rand,1}, \dots, \pi_{\rm rand,M}\}$
\State $\mathcal{H} \gets \emptyset$ \Comment{Candidate dictionary of unique oriented simple cycles}
\For{each ordering $\pi \in \Pi$}
  \State Grow spanning forest of $\mathcal{G}$ in order $\pi$; add each chord's fundamental cycle $h \in \{-1,0,+1\}^{|\mathcal{E}|}$ to $\mathcal{H}$
\EndFor
\State $e \gets q$, \quad $\mathcal{S} \gets \emptyset$
\For{$k = 1$ to $K_{\max}$}
  \State $h^* \gets \arg\max_{h \in \mathcal{H}} \dfrac{|h\tr e|}{\|h\|_2}$ \Comment{Select cycle matching strongest remaining circulation}
  \State $\mathcal{S} \gets \mathcal{S} \cup \{h^*\}$; \quad form $D_k = [h_1, \dots, h_k]$
  \State $z_k \gets \arg\min_z \|q - D_k z\|_2$ \Comment{Complex least-squares refit}
  \State $e \gets q - D_k z_k$; \quad $F_k \gets 1 - \|e\|_2^2$
  \If{$F_k > 1 - \varepsilon$} \textbf{break} \EndIf
\EndFor
\end{algorithmic}
\end{algorithm}

\subsection{Multi-Branch RF Modes, Rank Conditions, and Termination Bounds}
\label{sec:rf_theory}
The same cancellation seen in the two-loop example explains why multi-branch RF power and low-noise amplifiers often develop internal oscillations that do not show up in external $S$-parameters. Suppose an amplifier combines $m$ identical parallel gain arms driven along a normalized signal vector $u \in \mathbb{R}^m$ ($\|u\|_2=1$) by an input splitter and summed along $u$ at an output combiner. For an $m$-way in-phase combiner, $u = \mathbf{1}/\sqrt{m}$; for a balanced differential pair, $u = [1,-1]\tr/\sqrt{2}$. Let $P_\perp = I_m - u u\tr$ project onto the $(m-1)$-dimensional subspace orthogonal to $u$. Under exact symmetry, changing basis to $u$ and its orthogonal complement block-diagonalizes the linearized network:
\begin{equation}
  A(s) = \begin{bmatrix} A_s(s) & 0 \\ 0 & A_h(s) \end{bmatrix}, \qquad
  B_{\rm in} = \begin{bmatrix} B_s \\ 0 \end{bmatrix}, \qquad
  C_{\rm out} = \begin{bmatrix} C_s & 0 \end{bmatrix}.
  \label{eq:rf_block}
\end{equation}
From~\eqref{eq:rf_block}, the external two-port transfer function is simply $C_{\rm out} A(s)^{-1} B_{\rm in} = C_s A_s(s)^{-1} B_s$. Every eigenvalue of $A_h(s)$ cancels out identically from the input and output ports.

RF designers usually handle this by bisecting a symmetric schematic by hand along virtual open and short symmetry planes to run separate even-mode and odd-mode checks~\cite{freitag1992,suarez2009}. Manual bisection becomes awkward when $m > 2$ or when bias feeds couple arms unevenly, and it ceases to be exact as soon as layout mismatch breaks mirror symmetry. In LoopSPICE, no symmetry plane needs to be specified. Because the closed-circuit pencil $(G, E)$ retains the entire network, its eigenvectors naturally separate into the odd loop ($r \propto [1,-1]\tr$ when $u \propto [1,1]\tr$), the even loop ($r \propto [1,1]\tr$ when $u \propto [1,-1]\tr$), or the full $(m-1)$-dimensional zero-sum subspace ($\sum_{k=1}^m x_k = 0$), and continue to track those modes smoothly when mismatch is present.

When $m > 2$, an unstable mode in $A_h(s)$ has geometric multiplicity $r = m - 1$. This places a simple rank requirement on any passive network added to damp it:

\begin{theorem}[Rank Condition for Subspace Stabilization]
\label{thm:rank}
Suppose a closed-circuit pencil $P(s)$ has an unstable eigenvalue $p$ of geometric multiplicity $r$, whose right eigenspace is spanned by the columns of $X \in \mathbb{C}^{N \times r}$. Let a passive stabilization network modify the pencil to $P_{\rm new}(s) = P(s) + U_d Y_d(s) V_d$ with $Y_d(p)$ finite. If $\rank(V_d X) < r$, then $p$ remains an unstable eigenvalue of $P_{\rm new}(s)$ with geometric multiplicity at least $r - \rank(V_d X) \ge 1$.
\end{theorem}
\begin{proof}
If $\rank(V_d X) < r$, there is a nonzero vector $c \in \mathbb{C}^r$ with $V_d X c = 0$. Since $X$ has full column rank, $v = X c \ne 0$, and $P_{\rm new}(p) v = P(p) X c + U_d Y_d(p)(V_d X c) = 0$.
\end{proof}

Theorem~\ref{thm:rank} shows immediately why a single resistor bridging just two arms cannot stabilize a 4-way combiner: $r = 3$, so at least two orthogonal zero-sum directions are left untouched. By contrast, connecting all $m$ splitter-side arm inputs through equal resistors $R_{\rm iso} = 1/g$ to a floating star node $v_\star$ sets $v_\star = \frac{1}{m}\sum_{k=1}^m v_k$ and stamps the conductance matrix
\begin{equation}
  Y_{\rm star} = g \left(I_m - \tfrac{1}{m}\mathbf{1}\mathbf{1}\tr\right) = g P_\perp.
  \label{eq:star}
\end{equation}
This star network has full rank $m-1$ on the zero-sum subspace, while drawing zero current from the desired in-phase signal ($Y_{\rm star}\mathbf{1} = 0$).

\paragraph{Multiport passive-termination bounds.}
Stabilizing an RF amplifier under ideal $50\ohm$ ports and ideal lumped isolation resistors does not guarantee that it will remain stable once layout inductance or board-level coupling is present. By exposing both external ports and candidate isolation ports through normalized port matrices $(B_p, C_p)$, we can compute the multiport scattering matrix directly from the modified-loop pencil:
\begin{equation}
  S(s) = 2 C_p (G + sE)^{-1} B_p - I.
  \label{eq:S_pencil}
\end{equation}
When these ports are terminated by a passive reflection block $\Gamma \in \mathcal{D}$ with $\|\Gamma\|_2 \le 1$ (diagonal for independent one-port loads, or full for coupled passive networks), an oscillation at frequency $\omega$ requires $I - S(\mathrm{j}\omega)\Gamma$ to become singular. Doyle's structured singular value $\mu_{\mathcal{D}}(S)$~\cite{doyle1982} satisfies
\begin{equation}
  \max_i |S_{ii}(\mathrm{j}\omega)| \;\le\; \mu_{\mathcal{D}}\big(S(\mathrm{j}\omega)\big) \;\le\; \sigma_{\max}\big(D S(\mathrm{j}\omega) D^{-1}\big)
  \label{eq:mu_bounds}
\end{equation}
for any positive diagonal scaling $D$ that commutes with $\mathcal{D}$. To make sure a sharp resonance cannot slip between discrete AC frequency points, we check whether $F(s) = D S(s) D^{-1}$ ever reaches singular-value level $\gamma$ on the imaginary axis by testing for purely imaginary eigenvalues of the Hamiltonian-like descriptor pencil~\cite{boyd1989}:
\begin{equation}
  \begin{bmatrix}
    G + sE & 0 & -B_p D^{-1} & 0 \\
    0 & G\tr - sE\tr & 0 & -2 C_p\tr D \\
    2 D C_p & 0 & -I & -\gamma I \\
    0 & D^{-1} B_p\tr & -\gamma I & -I
  \end{bmatrix}
  \begin{bmatrix} x \\ y \\ u \\ v \end{bmatrix} = 0.
  \label{eq:level_pencil}
\end{equation}

\subsection{Adjoint Residue Sensitivity and Series \texorpdfstring{$R$--$C$}{R-C} Damping Design}
\label{sec:damping}
In general analog and RF circuits without matched parallel arms, knowing which loop carries an unstable current narrows down where the problem is, but we still need to choose where a damping element will be most effective without upsetting the DC operating point. For example, a branch carrying a large modal current might sit across a low-impedance node pair where a practical shunt resistor has very little effect.

To answer where to place damping and what values to use, consider attaching a DC-blocking series $R_d$--$C_d$ branch across a candidate node pair $(u, v)$:
\begin{equation}
  Y_d(s) = g_d f(s), \qquad
  f(s) = \frac{s}{s + \omega_d}, \qquad
  R_d = \frac{1}{g_d}, \qquad C_d = \frac{g_d}{\omega_d}.
  \label{eq:rc_shunt}
\end{equation}
We choose the high-pass corner $\omega_d = |\im p|/10$, one-tenth of the oscillation frequency, so that $C_d$ blocks DC completely while acting nearly as a short at the oscillation frequency. Letting row vector $a$ measure the port voltage $v_u - v_v$ and column vector $b$ inject the port current gives the perturbed pencil $P_{\rm new}(s) = P(s) + b Y_d(s) a$. Differentiating $(P(p) + b g_d f(p) a) r = 0$ with respect to $g_d$ at $g_d = 0$ and left-multiplying by $l\herm$ cancels the $\partial r/\partial g_d$ term, leaving
\begin{equation}
  \left.\frac{dp}{dg_d}\right|_{0}
  = -\underbrace{\frac{(l\herm b)(a r)}{l\herm E r}}_{\rho_{ab}(p)} \, \frac{p}{p + \omega_d}.
  \label{eq:slope}
\end{equation}
Each factor in~\eqref{eq:slope} has a clear circuit meaning: $a r$ is the modal voltage swing across $(u,v)$, $l\herm b$ measures how strongly current injected at $(u,v)$ couples back into the unstable mode, and $\rho_{ab}(p)$ is the driving-point residue at pole $p$. If $m_{uv} = \re(dp/dg_d|_0) < 0$, adding conductance moves the pole toward the left half-plane, with a first-order zero-crossing estimate
\begin{equation}
  g_0 = -\frac{\re(p)}{m_{uv}}.
  \label{eq:g0}
\end{equation}
Algorithm~\ref{alg:damp} ranks candidate node pairs by $m_{uv}$, steps $g_d$ through a short geometric sequence above $g_0$, and recomputes \emph{all} finite poles of the modified pencil at each step to ensure that pushing one mode left does not drive another mode into the RHP.

\begin{algorithm}[tbp]
\caption{Adjoint Residue Port Ranking and Verified Series-$RC$ Shunt Design}
\label{alg:damp}
\begin{algorithmic}[1]
\Require Descriptor pencil $(G, E)$, unstable pole $p$ ($\re p > 0$), left/right eigenvectors $(l, r)$, candidate port set $\mathcal{P}$
\Ensure Stabilizing series $R_d$--$C_d$ network $(u^*, v^*, R_d, C_d)$ with verified LHP spectrum
\State Set corner $\omega_d \gets |\im p| / 10$ and factor $f(p) \gets p / (p + \omega_d)$
\For{each candidate port $(u, v) \in \mathcal{P}$}
  \State Evaluate modal port voltage $a r = v_u - v_v$ and adjoint weight $l\herm b$
  \State Compute real pole slope $m_{uv} \gets \re\!\big[-(l\herm b)(a r) f(p) / (l\herm E r)\big]$
\EndFor
\State Pick $(u^*, v^*) \gets \arg\min_{(u,v)\in\mathcal{P}} m_{uv}$ with $m_{u^*v^*} < 0$; \quad set $g_0 \gets -\re(p)/m_{u^*v^*}$
\For{multiplier $\alpha \in \{1.25, 2, 4, 8, 16\}$}
  \State Attach $R_d = 1/(\alpha g_0)$, $C_d = \alpha g_0 / \omega_d$ across $(u^*, v^*)$
  \State Re-extract $(G', E')$ and compute all finite poles $\{p'_k\}$ to confirm $\max_k \re(p'_k) < 0$
\EndFor
\end{algorithmic}
\end{algorithm}

Finally, to see which active transistors drive an oscillation and which ones damp it, we can split the MOSFET channel transconductance contributions $U V$ out of the pencil as $P(s) = A_0(s) + U V$, where $U$ injects drain-source channel currents and $V$ reads gate-source control voltages (keeping $\gds$, $\gmb$, and capacitances inside $A_0$). When $A_0(p)$ is nonsingular, defining $H_p = -V A_0(p)^{-1} U$, $f = V r$, and $w = l\herm U$ gives the pairwise channel-interaction matrix
\begin{equation}
  D_{ij} = \re\!\left[-\frac{w_i (H_p)_{ij} f_j}{l\herm E r}\right].
  \label{eq:channel_map}
\end{equation}
Summing row $i$ or column $i$ of $D$ yields the fractional $\gm$ pole sensitivity of transistor $i$, while individual off-diagonal entries $D_{ij}$ trace directed gain paths from one transistor to the next.

\section{Extensions to Periodic Regimes, Verilog-A, and Multiport S-Parameters}
\label{sec:future}

In our current prototype, stability analysis is carried out around DC operating points using built-in C compact models and lumped elements. In practice, many RF and mixed-signal circuits---such as driven power amplifiers, mixers, switched-capacitor stages, and oscillators---operate around time-periodic steady states, and industrial design kits rely heavily on Verilog-A models and measured or EM-simulated Touchstone (\texttt{.sNp}) blocks. Because Modified Loop Analysis retains standard DAE structure and terminal port interfaces, extending the formulation to these four areas involves straightforward simulator engineering rather than new mathematical obstacles.

\subsection{Periodic Steady State (PSS) and Floquet Stability}
Suppose a circuit operates along a $T$-periodic steady-state trajectory $x_*(t) = (j_*(t), w_*(t), z_*(t))$ with $x_*(t+T) = x_*(t)$, computed for example by shooting-Newton on~\eqref{eq:newton_mla}. Linearizing~\eqref{eq:newton_mla} along $x_*(t)$ gives a $T$-periodic linear time-varying (LTV) DAE:
\begin{equation}
  E(t)\,\delta\dot{x}(t) + G(t)\,\delta x(t) = 0, \qquad
  E(t+T) = E(t), \quad G(t+T) = G(t).
  \label{eq:ltv_dae}
\end{equation}
Propagating a basis of consistent perturbations $\mathcal{M}_0$ from $t=0$ to $t=T$---reusing the transient Jacobian factorizations already formed during the final shooting step---yields the monodromy matrix $\Phi(T, 0): \mathcal{M}_0 \to \mathcal{M}_0$. Its eigenvalues $\{\lambda_k\}$ are the Floquet multipliers; orbital stability requires $|\lambda_k| < 1$ (apart from the single phase multiplier $\lambda_1 = 1$ in an autonomous oscillator).

\begin{proposition}[Invariance of Floquet Multipliers in Loop Coordinates]
\label{prop:floquet}
Under any invertible $T$-periodic state transformation $x_{\rm MNA}(t) = S(t) x_{\rm MLA}(t)$ on consistent perturbations (with $S(t)\equiv S$ constant whenever circuit connectivity is fixed), the monodromy matrices satisfy $\Phi_{\rm MNA}(T,0) = S(0)\,\Phi_{\rm MLA}(T,0)\,S(0)^{-1}$ and therefore have the exact same Floquet multipliers $\{\lambda_k\}$.
\end{proposition}

Just as external AC sweeps miss internal modes at DC, periodic AC (PAC) transfer functions can miss parametric or subharmonic instabilities (such as $f_0/2$ oscillations in multi-finger power amplifiers) when they cancel at external ports. In modified loop coordinates, each unstable Floquet mode defines a periodic branch-current waveform $i_k(t) = B r_{j,k}(t)$, allowing Algorithm~\ref{alg:sparse} to identify which physical loops pump energy into the oscillation over the RF cycle.

\subsection{Harmonic Balance (HB) Perturbation Analysis}
For weakly nonlinear or high-$Q$ microwave circuits solved by Harmonic Balance, expanding $x_*(t) = \sum_{k=-H}^{H} X_k e^{\mathrm{j}k\omega_0 t}$ turns~\eqref{eq:newton_mla} into a frequency-domain algebraic system $\mathcal{F}(X) = 0$, where nonlinear devices are evaluated in the time domain and mapped via FFT against the topological matrices $(B, H)$. Perturbing the converged harmonic solution at shifted sidebands $\mathrm{j}(\Omega + k\omega_0)$~\cite{suarez2009} leads to the generalized eigenproblem
\begin{equation}
  \big(\mathcal{J}_{\rm HB} + \mathrm{j}\Omega\,\mathcal{E}_{\rm HB}\big)\,\delta X = 0,
  \label{eq:hb_floquet}
\end{equation}
where $\mathcal{J}_{\rm HB}$ is the HB conversion Jacobian and $\mathcal{E}_{\rm HB}$ is the harmonic storage matrix in loop coordinates. Solving~\eqref{eq:hb_floquet} yields the local Floquet exponents $\mathrm{j}\Omega$, while the harmonic current components $\delta I_k = B\,\delta J_k$ indicate both the sideband frequency and the schematic loop of any growing mode.

\subsection{Verilog-A / OSDI Compact Models}
Recent PDKs increasingly ship advanced compact models (such as BSIM-CMG, PSP, HICUM, and GaN HEMT models) in Verilog-A, compiled via OpenVAF into Open Simulator Device Interface (OSDI) modules. Recall from Section~\ref{sec:impl} that LoopSPICE does not inspect device-specific C structs; it discovers device connectivity and internal equations solely from the sparse matrix pointers requested during setup. Any compiled Verilog-A/OSDI model that exposes standard setup, transient load, and AC load callbacks can therefore be handled by the same wrapper, with internal nodes and implicit state equations (properly formulated as potentials or flows rather than hidden solver states) preserved automatically in $z$.

\subsection{Touchstone \texorpdfstring{\texttt{.sNp}}{.sNp} Multiport Interconnects}
RF layouts commonly include EM-simulated baluns, inductors, transmission lines, and package transitions given as tabulated Touchstone (\texttt{.sNp}) frequency data. While raw frequency tables work for AC sweeps, closed-circuit eigenvalue analysis requires a dynamic state-space model. Applying Vector Fitting~\cite{gustavsen1999} with passivity enforcement converts an $m$-port \texttt{.sNp} table into a causal real state-space system,
\begin{equation}
  \dot{z}_m = A_m z_m + B_m u_m, \qquad y_m = C_m z_m + D_m u_m,
  \label{eq:snp}
\end{equation}
whose port variables $(u_m, y_m)$ connect to $(B, H)$ while its internal states $z_m$ append linearly to $z$ in $(G, E)$. Distributed EM structures and package parasitics can then be included directly in closed-circuit pole extraction, sparse loop pursuit, and passive-termination checks.

\section{Experimental Results}
\label{sec:results}

In this section, we test LoopSPICE across five sets of experiments: (1)~device accuracy, nonlinear oscillator runtime, and eigensolver cost compared against native nodal simulation; (2)~sparse physical loop extraction and series $R$--$C$ stabilization across 14 analog and RF circuits; (3)~a stability audit and corner-verified repair study on public analog benchmark circuits; (4)~detection and selective damping of even, odd, and four-way modes in multistage RF amplifiers; and (5)~multiport passive-termination bounds and parasitic failure witnesses. All transistor circuits use the open-source SkyWater Sky130A PDK~\cite{sky130}. To keep the comparisons fair, LoopSPICE and native nodal MNA are run inside the exact same \texttt{ngspice} binary so that compact-model evaluations, tolerances, and timestep control are identical.

\subsection{Simulator Accuracy, Runtime, and Eigensolver Cost}
\label{sec:validation}
Our first check is whether reformulating the simulator in modified loop coordinates introduces any accuracy discrepancies or speed penalties in ordinary circuit analyses. Table~\ref{tab:validation} summarizes validation runs across 268 Sky130A device testbenches (covering binned MOSFET subcircuits, resistors, capacitors, diodes, inductors, high-voltage FETs, and SONOS cells across DC sweeps, AC sweeps, and pulse transients), 15 compact-model and topology stress cases (including BSIM3, BSIM4 with NQS charge and gate/body resistance networks, BJT, JFET, switches, and a 512-stage RC ladder), and 31 nonlinear oscillator transient decks across PVT corners (ring oscillators, a low-power oscillator, and differential $2\text{ GHz}$ LC VCOs taking roughly 85,000 NR iterations per run).

\begin{table}[tbp]
  \centering
  \caption{Validation of LoopSPICE against native \texttt{ngspice} MNA across Sky130A device libraries, compact-model stress cases, and nonlinear PVT oscillator decks. Errors report maximum differences across DC, complex AC, and transient waveforms.}
  \label{tab:validation}
  \footnotesize
  \setlength{\tabcolsep}{5pt}
  \begin{tabular}{@{}lrrr@{}}
    \toprule
    \textbf{Validation Suite} & \textbf{Cases} & \textbf{Reduced Mode} & \textbf{Explicit Loop Mode} \\
    \midrule
    Sky130A typical library (MOS subckts, R, C, diodes) & 262 & 262 / 262 passed & 262 / 262 passed \\
    Sky130A inductor \& HV/SONOS libraries              & 6   & 6 / 6 passed     & 6 / 6 passed \\
    Worst device voltage / current difference           & 268 & $84.9\text{ pV}$ / $84.9\text{ fA}$ & $200\text{ pV}$ / $200\text{ fA}$ \\
    \addlinespace[4pt]
    Compact-model \& scalability stress suite$^\dagger$ & 15  & 15 / 15 passed   & 15 / 15 passed \\
    \addlinespace[4pt]
    Sky130A PVT oscillator transient decks              & 31  & 31 / 31 passed   & --- \\
    Paired scalar measurements matching at print precision & 1,452 & 1,452 / 1,452 & --- \\
    Max common-time voltage / relative frequency difference & 31 & $15.6\text{ nV}$ / $4.1\times 10^{-12}$ & --- \\
    Median wall-time / analysis-CPU ratio vs.\ native MNA & 31 & 0.986$\times$ / 0.975$\times$ & --- \\
    \bottomrule
  \end{tabular}
  \vspace{2pt}
  {\footnotesize\raggedright $^\dagger$Includes BSIM3, three BSIM4 revisions, BSIM4 NQS charge, distributed gate/body $R$, BJT, JFET, switches, CMOS op-amp, floating RC, and a 512-section RC ladder.\par}
\end{table}

\begin{figure}[tbp]
  \centering
  \includegraphics[width=\linewidth]{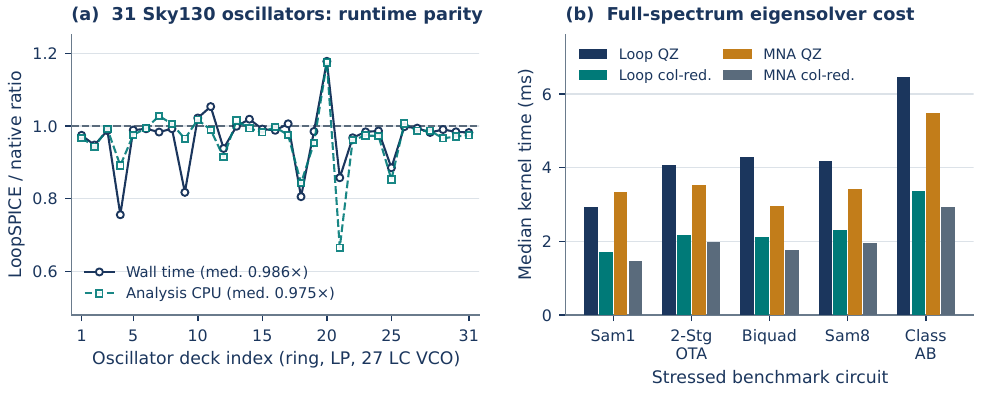}
  \caption{Transient runtime comparison and eigensolver cost. (a)~Wall-time and analysis-CPU ratios (LoopSPICE passive-chord reduction divided by native MNA) across the 31 Sky130A oscillator decks. (b)~Median full-spectrum eigensolver kernel time across five analog circuits, comparing full QZ against dynamic column reduction on explicit LoopSPICE and native MNA pencils.}
  \label{fig:validation}
\end{figure}

As shown in Table~\ref{tab:validation}, both solver modes pass every device and compact-model test within fractions of a nanovolt and picoampere. On the 31 oscillator transient decks, the default passive-chord reduced mode matches all scalar frequency and amplitude measurements at printed precision while running at essentially the same speed as native MNA (Fig.~\ref{fig:validation}(a), with run order alternated per deck).

We also checked Theorem~\ref{thm:equiv} numerically by exporting pre-factorization MNA AC pencils alongside LoopSPICE's explicit loop pencils across 15 configurations of five transistor-level analog circuits. All RHP pole counts, complex pole frequencies and growth rates, and grounded-port residue rankings matched to numerical precision. Table~\ref{tab:eigcost} and Fig.~\ref{fig:validation}(b) compare the eigensolver times. Because explicit loop mode retains both chord currents and tree voltage drops, its raw matrix size is roughly twice that of MNA. However, both pencils have the exact same number of active dynamic columns, so dynamic column reduction cuts the full-spectrum solve time to about $2$--$3\text{ ms}$ in both formulations. One practical observation from this test is worth highlighting: when we tried an iterative shift-invert solver configured to compute only the 10 poles closest to the origin, it missed the growing $13.8\text{ MHz}$ oscillation in the class-AB follower in both LoopSPICE and MNA because low-frequency bias and Miller poles sat closer to DC. At block scale, computing the full finite spectrum takes only a few milliseconds and avoids missing mid- or high-frequency oscillations.

\begin{table}[tbp]
  \centering
  \caption{Eigensolver kernel time across five analog circuits (median of 12 runs, excluding matrix assembly). Dynamic column reduction halves solve time while keeping all finite poles; a 10-pole origin search misses the Class-AB instability.}
  \label{tab:eigcost}
  \small
  \begin{tabular}{@{}lrrrrrrr@{}}
    \toprule
    & \multicolumn{2}{c}{\textbf{Matrix Dim.\ $n$}} & \textbf{Dyn.} & \multicolumn{2}{c}{\textbf{LoopSPICE (ms)}} & \multicolumn{2}{c}{\textbf{Native MNA (ms)}} \\
    \cmidrule(lr){2-3}\cmidrule(lr){5-6}\cmidrule(lr){7-8}
    \textbf{Circuit} & Loop & MNA & \textbf{Cols} & QZ & Col-Red. & QZ & Col-Red. \\
    \midrule
    Sampling OTA ($\times 1$) & 261 & 128 & 123 & 2.94 & 1.72 & 3.34 & 1.47 \\
    Two-stage Miller OTA      & 289 & 142 & 137 & 4.06 & 2.18 & 3.53 & 1.98 \\
    OTA-C Biquad filter       & 293 & 138 & 133 & 4.29 & 2.11 & 2.97 & 1.78 \\
    Sampling OTA ($\times 8$) & 291 & 143 & 138 & 4.17 & 2.32 & 3.42 & 1.95 \\
    Class-AB follower$^\dagger$ & 359 & 176 & 170 & 6.47 & 3.36 & 5.49 & 2.94 \\
    \midrule
    Median (15 configurations) & 291 & 142 & 137 & 4.13 & 2.18 & 3.42 & 1.92 \\
    \bottomrule
  \end{tabular}
  \vspace{2pt}
  {\footnotesize\raggedright $^\dagger$A 10-pole origin search returned 0 RHP poles in both LoopSPICE and MNA; expanding to 20 poles recovered the unstable pair.\par}
\end{table}

\subsection{Loop Localization and Stabilization on 14 Analog and RF Building Blocks}
\label{sec:apps_results}
Next, we applied multi-forest sparse cycle pursuit (Algorithm~\ref{alg:sparse}) and series $R$--$C$ stabilization (Algorithm~\ref{alg:damp}) to 14 Sky130A circuits covering oscillation frequencies from $3\text{ MHz}$ up to $18.5\text{ GHz}$. The suite includes PMOS and NMOS LDOs, three-stage nested-Miller and folded-cascode OTAs, a line driver, precision and high-speed op-amps, an OTA-C biquad, a switched-capacitor sampling OTA, a fully differential two-stage Miller OTA, a $2.4\text{ GHz}$ cascode LNA, an inverter-based transimpedance amplifier (TIA), and a $28\text{ Gb/s}$ current-mode logic (CML) driver.

\begin{figure}[tbp]
  \centering
  \resizebox{\linewidth}{!}{\begin{tikzpicture}[font=\footnotesize]

\begin{scope}[xshift=0cm, yshift=0cm]
  \node[font=\small\bfseries, text=ink, anchor=west] at (-0.60, 6.95)
    {(a)\enspace 28 Gb/s CML TX Driver (\texttt{cml-b}, $18.5\,$GHz)};

  \labVV[ink]{0.0}{0.45}{2.75}
  \node[left=7pt, font=\scriptsize, text=ink] at (0.0, 1.60) {$V_s$};
  \labGND[ink]{0.0}{0.45}
  \draw[labwire] (0.0, 2.75) -- (0.0, 5.15);
  \labDot[ink]{0.0}{5.15}
  \node[above=2pt, font=\scriptsize] at (0.0, 5.15) {\texttt{raw}};

  \labLH[ink]{0.0}{1.70}{5.15}
  \node[above=4pt, font=\scriptsize] at (0.85, 5.20) {$L_{\rm bond}$};
  \node[font=\scriptsize, text=slate] at (0.85, 4.72) {$35\,$pH};
  \labDot[ink]{1.70}{5.15}
  \node[above=2pt, font=\scriptsize] at (1.70, 5.15) {\texttt{rail}};

  \labRH[ink]{1.70}{3.40}{5.15}
  \node[above=4pt, font=\scriptsize] at (2.55, 5.20) {$R_{\rm loss}$};
  \node[font=\scriptsize, text=slate] at (2.55, 4.72) {$0.03\,\Omega$};
  \labDot[ink]{3.40}{5.15}
  \node[above=2pt, font=\scriptsize] at (3.40, 5.15) {\texttt{vdd}};

  \labCV[ink]{3.40}{0.45}{5.15}
  \labGND[ink]{3.40}{0.45}
  \node[right=5pt, font=\scriptsize] at (3.48, 2.95) {$C_{\rm byp}$};
  \node[right=5pt, font=\scriptsize, text=slate] at (3.48, 2.60) {$2\,$pF};

  \draw[labwire] (3.40, 5.15) -- (7.45, 5.15);
  \labRV[ink]{5.45}{3.80}{5.15}
  \node[left=4pt, font=\scriptsize] at (5.38, 4.48) {$R_{\rm out}$};
  \labDot[ink]{5.45}{3.80}
  \node[left=2pt, font=\scriptsize] at (5.42, 3.80) {\texttt{out}};
  \labLV[ink]{5.45}{2.45}{3.80}
  \node[left=4pt, font=\scriptsize] at (5.40, 3.12) {$L_{\rm op}$};
  \labDot[fixblue]{5.45}{2.45}
  \node[right=3pt, font=\scriptsize] at (5.48, 2.45) {\texttt{dp}};

  \labRV[ink]{7.45}{3.80}{5.15}
  \node[right=4pt, font=\scriptsize] at (7.52, 4.48) {$R_{\rm out2}$};
  \labDot[ink]{7.45}{3.80}
  \labLV[ink]{7.45}{2.45}{3.80}
  \node[right=5pt, font=\scriptsize] at (7.52, 3.12) {$L_{\rm on}$};
  \labDot[ink]{7.45}{2.45}

  \labNMOS[ink]{5.45}{1.75}{1}{xsn}
  \labNMOS[ink]{7.45}{1.75}{-1}{xsp}
  \draw[labwire] (5.45, 2.45) -- (xsn-D) (7.45, 2.45) -- (xsp-D);
  \draw[labwire] (xsn-G) -- (4.95, 1.75) (xsp-G) -- (7.95, 1.75);
  \draw[labwire] (xsn-S) -- (5.45, 1.15) -- (7.45, 1.15) -- (xsp-S);
  \labDot[ink]{6.45}{1.15}
  \labNMOS[ink]{6.45}{0.55}{-1}{xtail}
  \draw[labwire] (6.45, 1.15) -- (xtail-D) (xtail-G) -- (6.95, 0.55);
  \draw[labwire] (xtail-S) -- (6.45, 0.10);
  \labGND[ink]{6.45}{0.10}
  \node[right=4pt, font=\scriptsize, text=ink] at (5.56, 1.75) {\texttt{XSN}};
  \node[left=4pt, font=\scriptsize, text=ink] at (7.34, 1.75) {\texttt{XSP}};
  \node[right=3pt, font=\scriptsize, text=ink] at (6.98, 0.55) {\texttt{XTAIL}};

  \draw[-{Latex[length=2.1mm]}, crimson, line width=1.2pt, dashed]
    (0.38, 0.95) -- (0.38, 4.32) -- (2.92, 4.32) -- (2.92, 0.95) -- (0.50, 0.95);
  \node[draw=crimson, fill=white, text=crimson, rounded corners=2pt, font=\scriptsize\bfseries,
        inner sep=2.2pt, align=center] at (1.65, 2.65)
    {Loop \#1\\(99.7\%)};

  \draw[labbold=fixblue] (5.45, 2.45) -- (4.35, 2.45);
  \labRV[fixblue]{4.35}{1.45}{2.45}
  \labCV[fixblue]{4.35}{0.45}{1.45}
  \labGND[fixblue]{4.35}{0.45}
  \node[text=fixblue, font=\scriptsize\bfseries, anchor=west] at (1.65, -0.75)
    {Added at \texttt{dp}: $575\,\Omega,\ 0.15\,$pF};
\end{scope}

\begin{scope}[xshift=9.55cm, yshift=0cm]
  \node[font=\small\bfseries, text=ink, anchor=west] at (-0.45, 6.95)
    {(b)\enspace 5.61 GHz Inverter TIA (\texttt{tia-b})};

  \labPMOS[ink]{3.15}{2.75}{1}{xp}
  \labNMOS[ink]{3.15}{1.25}{1}{xn}
  \draw[labwire] (xp-D) -- (xn-D);
  \draw[labwire] (xn-S) -- (3.15, 0.45);
  \labGND[ink]{3.15}{0.45}
  \node[right=3pt, font=\scriptsize, text=ink] at (3.22, 2.75) {\texttt{XP}};
  \node[right=3pt, font=\scriptsize, text=ink] at (3.22, 1.25) {\texttt{XN}};

  \draw[labwire] (xp-S) -- (3.15, 3.32);
  \labDot[ink]{3.15}{3.32}
  \node[left=3pt, font=\scriptsize] at (3.10, 3.32) {\texttt{vdd}};
  \labLV[ink]{3.15}{3.32}{4.12}
  \node[left=3pt, font=\scriptsize] at (3.10, 3.75) {$L_{\rm bond}$};
  \labVDD[ink]{3.15}{4.12}
  \node[right=5pt, font=\scriptsize] at (3.25, 4.22) {\texttt{raw} ($1.8\,$V)};

  \draw[labwire] (xp-G) -- (1.75, 2.75) -- (1.75, 1.25) -- (xn-G);
  \labDot[ink]{1.75}{2.00}
  \draw[labwire] (1.75, 2.00) -- (0.25, 2.00);
  \labDot[ink]{0.25}{2.00}
  \node[left=2pt, font=\scriptsize\bfseries] at (0.22, 2.00) {\texttt{inp}};
  \labCV[ink]{0.25}{0.45}{2.00}
  \labGND[ink]{0.25}{0.45}
  \node[left=5pt, font=\scriptsize] at (0.15, 1.22) {$C_{\rm pd}$};

  \labDot[ink]{3.15}{2.00}
  \draw[labwire] (3.15, 2.00) -- (6.15, 2.00);
  \labDot[ink]{6.15}{2.00}
  \node[right=2pt, font=\scriptsize\bfseries] at (6.18, 2.00) {\texttt{out}};
  \labCV[ink]{6.15}{0.45}{2.00}
  \labGND[ink]{6.15}{0.45}
  \node[right=5pt, font=\scriptsize] at (6.25, 1.22) {$C_L$};

  \draw[labwire] (1.75, 2.00) -- (1.75, 4.68);
  \labRH[ink]{1.75}{5.15}{4.68}
  \node[above=4pt, font=\scriptsize] at (3.45, 4.72) {$R_{\rm FB}$};
  \draw[labwire] (5.15, 4.68) -- (5.15, 2.00);
  \labDot[ink]{5.15}{2.00}

  \draw[labwire] (0.25, 2.00) -- (0.25, 5.65);
  \labDot[fixblue]{0.25}{5.65}
  \labLH[ink]{0.25}{2.15}{5.65}
  \node[below=2pt, font=\scriptsize] at (1.20, 5.60) {$L_{\rm pk}$};
  \labDot[fixblue]{2.15}{5.65}
  \node[below=2pt, font=\scriptsize] at (2.15, 5.62) {\texttt{lead}};

  \labRH[ink]{2.15}{4.15}{5.65}
  \node[above=4pt, font=\scriptsize] at (3.15, 5.70) {$R_{\rm pk}$};
  \labDot[ink]{4.15}{5.65}
  \node[above=2pt, font=\scriptsize] at (4.15, 5.68) {\texttt{pad}};

  \labCH[ink]{4.15}{6.15}{5.65}
  \node[above=5pt, font=\scriptsize] at (5.15, 5.72) {$C_{\rm pk}$};
  \draw[labwire] (6.15, 5.65) -- (6.15, 2.00);

  \draw[-{Latex[length=2.1mm]}, crimson, line width=1.2pt, dashed]
    (0.55, 2.30) -- (0.55, 5.26) -- (5.82, 5.26) -- (5.82, 0.65) -- (3.50, 0.65);
  \node[draw=crimson, fill=white, text=crimson, rounded corners=2pt, font=\scriptsize\bfseries,
        inner sep=1.8pt, align=center] at (1.02, 3.65) {Loop \#1\\(76.9\%)};

  \draw[-{Latex[length=1.9mm]}, amber, line width=1.05pt, dotted]
    (5.55, 1.75) -- (5.55, 0.90) -- (4.10, 0.90) -- (4.10, 1.75) -- (5.45, 1.75);
  \node[text=amber, font=\scriptsize\bfseries] at (4.82, 1.32) {Loop \#2};

  \draw[labbold=fixblue] (0.25, 5.65) -- (0.25, 6.32) (2.15, 6.32) -- (2.15, 5.65);
  \labRH[fixblue]{0.25}{1.28}{6.32}
  \labCH[fixblue]{1.28}{2.15}{6.32}
  \node[text=fixblue, font=\scriptsize\bfseries] at (1.20, 6.62)
    {Added $R_d, C_d$};
  \node[text=fixblue, font=\scriptsize\bfseries, anchor=west] at (0.25, -0.75)
    {Added across (\texttt{inp}, \texttt{lead}): $2.76\kohm,\ 0.10\,$pF};
\end{scope}
\end{tikzpicture}}
  \caption{Schematics showing extracted unstable loops (crimson, Algorithm~\ref{alg:sparse}) and newly added series $R$--$C$ damping branches (solid blue, Algorithm~\ref{alg:damp}). (a)~28 Gb/s CML driver (\texttt{cml-b}): modal current concentrates almost entirely in the supply-decoupling and bondwire loop. (b)~Inverter TIA (\texttt{tia-b}): Loop~\#1 follows the output-to-input peaking parasitic ring while Loop~\#2 (amber) follows the load return.}
  \label{fig:sch_cml_tia}
\end{figure}
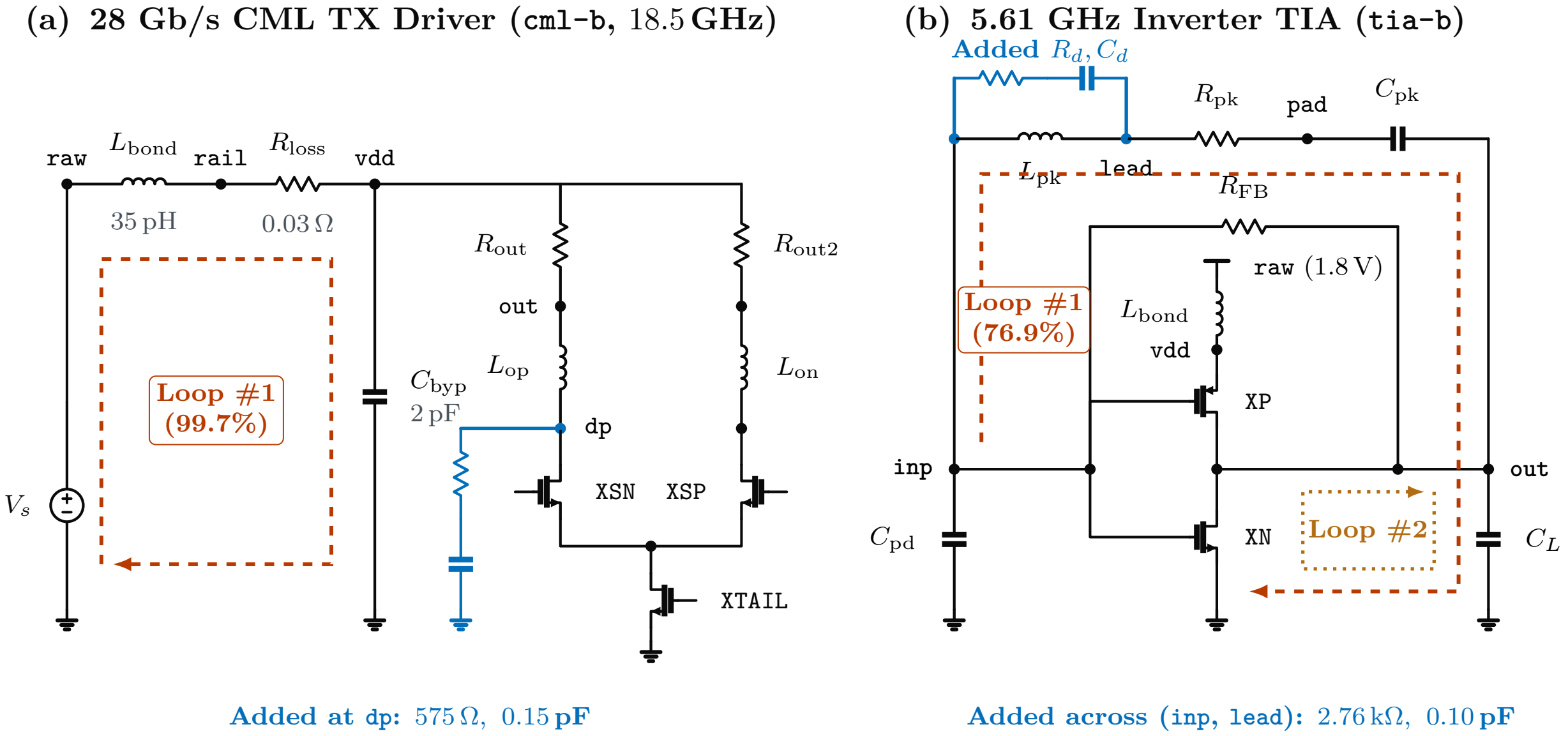

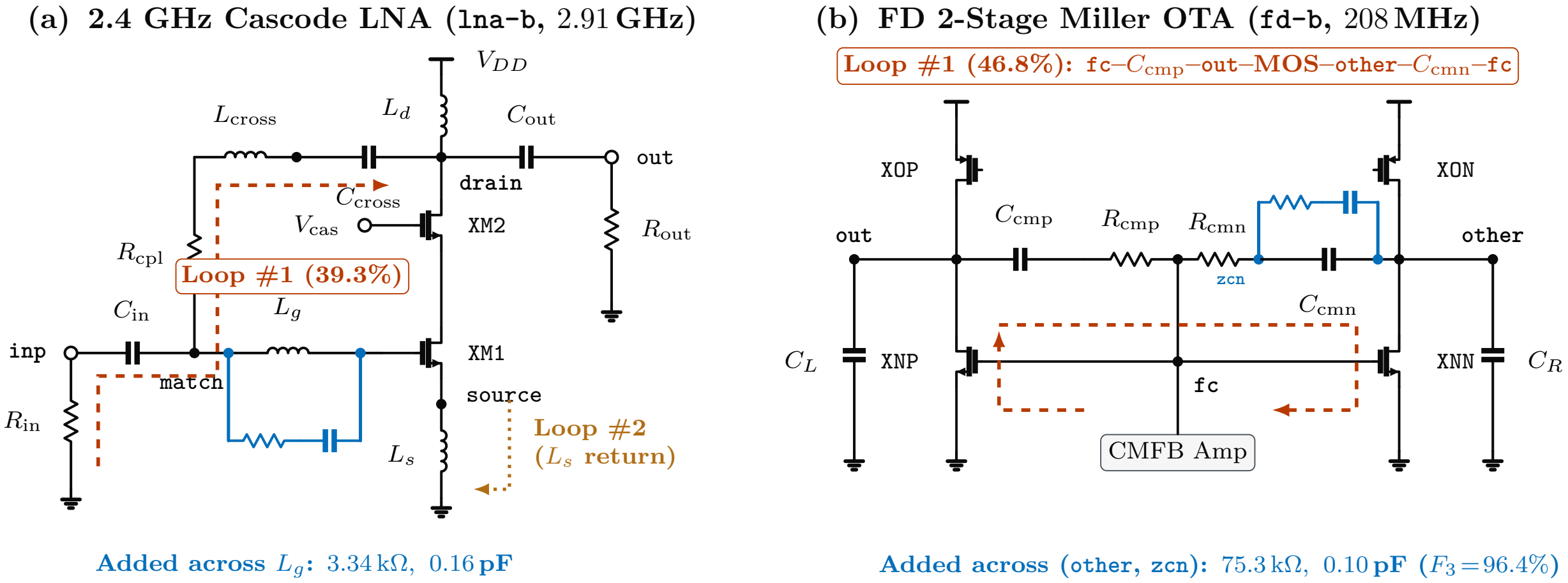
\begin{figure}[tbp]
  \centering
  \resizebox{\linewidth}{!}{\begin{tikzpicture}[font=\footnotesize]

\begin{scope}[xshift=0cm, yshift=0cm]
  \node[font=\small\bfseries, text=ink, anchor=west] at (-0.65, 5.95)
    {(a)\enspace 2.4 GHz Cascode LNA (\texttt{lna-b}, $2.91\,$GHz)};

  \labCH[ink]{0.0}{1.45}{2.05}
  \node[above=5pt, font=\scriptsize] at (0.72, 2.12) {$C_{\rm in}$};
  \labRV[ink]{0.0}{0.45}{2.05}
  \node[left=4pt, font=\scriptsize] at (-0.06, 1.25) {$R_{\rm in}$};
  \labGND[ink]{0.0}{0.45}
  \labPort[ink]{0.0}{2.05}
  \node[left=3pt, font=\scriptsize\bfseries] at (-0.05, 2.05) {\texttt{inp}};

  \labDot[ink]{1.45}{2.05}
  \node[below=2pt, font=\scriptsize] at (1.42, 2.00) {\texttt{match}};
  \labLH[ink]{1.45}{3.65}{2.05}
  \node[above=5pt, font=\scriptsize] at (2.55, 2.12) {$L_g$};

  \labNMOS[ink]{4.35}{2.05}{1}{xm1}
  \labNMOS[ink]{4.35}{3.55}{1}{xm2}
  \draw[labwire] (3.65, 2.05) -- (xm1-G);
  \draw[labwire] (xm1-D) -- (xm2-S);
  \draw[labwire] (xm1-S) -- (4.35, 1.45);
  \labDot[ink]{4.35}{1.45}
  \node[right=3pt, font=\scriptsize] at (4.40, 1.54) {\texttt{source}};
  \labLV[ink]{4.35}{0.35}{1.45}
  \node[left=3pt, font=\scriptsize] at (4.30, 0.85) {$L_s$};
  \labGND[ink]{4.35}{0.35}

  \draw[labwire] (xm2-G) -- (3.45, 3.55);
  \labPort[ink]{3.45}{3.55}
  \node[left=3pt, font=\scriptsize] at (3.40, 3.55) {$V_{\rm cas}$};
  \node[right=3pt, font=\scriptsize, text=ink] at (4.42, 2.05) {\texttt{XM1}};
  \node[right=3pt, font=\scriptsize, text=ink] at (4.42, 3.55) {\texttt{XM2}};

  \draw[labwire] (xm2-D) -- (4.35, 4.35);
  \labDot[ink]{4.35}{4.35}
  \node[below right=2pt, font=\scriptsize\bfseries] at (4.38, 4.32) {\texttt{drain}};
  \labLV[ink]{4.35}{4.35}{5.32}
  \node[left=4pt, font=\scriptsize] at (4.28, 4.92) {$L_d$};
  \labVDD[ink]{4.35}{5.32}
  \node[right=5pt, font=\scriptsize] at (4.45, 5.48) {$V_{DD}$};

  \labCH[ink]{4.35}{6.35}{4.35}
  \node[above=5pt, font=\scriptsize] at (5.42, 4.42) {$C_{\rm out}$};
  \labRV[ink]{6.35}{2.65}{4.35}
  \node[right=4pt, font=\scriptsize] at (6.42, 3.50) {$R_{\rm out}$};
  \labGND[ink]{6.35}{2.65}
  \labPort[ink]{6.35}{4.35}
  \node[right=3pt, font=\scriptsize] at (6.40, 4.35) {\texttt{out}};

  \labCH[ink]{2.65}{4.35}{4.35}
  \node[below=5pt, font=\scriptsize] at (3.50, 4.30) {$C_{\rm cross}$};
  \labDot[ink]{2.65}{4.35}
  \labLH[ink]{1.45}{2.65}{4.35}
  \node[above=5pt, font=\scriptsize] at (2.05, 4.42) {$L_{\rm cross}$};
  \labRV[ink]{1.45}{2.05}{4.35}
  \node[left=4pt, font=\scriptsize] at (1.38, 3.20) {$R_{\rm cpl}$};

  \draw[-{Latex[length=2.0mm]}, crimson, line width=1.2pt, dashed]
    (0.32, 0.72) -- (0.32, 1.78) -- (1.72, 1.78) -- (1.72, 4.02) -- (3.75, 4.02);
  \node[draw=crimson, fill=white, text=crimson, rounded corners=2pt, font=\scriptsize\bfseries, inner sep=1.8pt]
    at (2.60, 2.95) {Loop \#1 (39.3\%)};

  \draw[-{Latex[length=1.9mm]}, amber, line width=1.1pt, dotted]
    (5.15, 1.50) -- (5.15, 0.45) -- (4.72, 0.45);
  \node[text=amber, font=\scriptsize\bfseries, align=left, anchor=west] at (5.30, 0.98) {Loop \#2\\($L_s$ return)};

  \labDot[fixblue]{1.85}{2.05}
  \labDot[fixblue]{3.40}{2.05}
  \draw[labbold=fixblue] (1.85, 2.05) -- (1.85, 1.02) (3.40, 1.02) -- (3.40, 2.05);
  \labRH[fixblue]{1.85}{2.68}{1.02}
  \labCH[fixblue]{2.68}{3.40}{1.02}
  \node[text=fixblue, font=\scriptsize\bfseries, anchor=west] at (0.15, -0.45)
    {Added across $L_g$: $3.34\kohm,\ 0.16\,$pF};
\end{scope}

\begin{scope}[xshift=9.05cm, yshift=0cm]
  \node[font=\small\bfseries, text=ink, anchor=west] at (-0.45, 5.95)
    {(b)\enspace FD 2-Stage Miller OTA (\texttt{fd-b}, $208\,$MHz)};

  \labPMOS[ink]{1.35}{4.20}{-1}{xop}
  \labNMOS[ink]{1.35}{1.95}{-1}{xnp}
  \draw[labwire] (xop-S) -- (1.35, 4.82);
  \labVDD[ink]{1.35}{4.82}
  \draw[labwire] (xop-D) -- (xnp-D);
  \draw[labwire] (xnp-S) -- (1.35, 0.90);
  \labGND[ink]{1.35}{0.90}
  \node[left=3pt, font=\scriptsize, text=ink] at (1.15, 4.20) {\texttt{XOP}};
  \node[left=3pt, font=\scriptsize, text=ink] at (1.15, 1.95) {\texttt{XNP}};
  \labDot[ink]{1.35}{3.15}
  \draw[labwire] (1.35, 3.15) -- (0.15, 3.15);
  \labDot[ink]{0.15}{3.15}
  \node[above=2pt, font=\scriptsize\bfseries] at (0.15, 3.15) {\texttt{out}};
  \labCV[ink]{0.15}{0.90}{3.15}
  \labGND[ink]{0.15}{0.90}
  \node[left=5pt, font=\scriptsize] at (0.05, 1.95) {$C_L$};

  \labPMOS[ink]{6.55}{4.20}{1}{xon}
  \labNMOS[ink]{6.55}{1.95}{1}{xnn}
  \draw[labwire] (xon-S) -- (6.55, 4.82);
  \labVDD[ink]{6.55}{4.82}
  \draw[labwire] (xon-D) -- (xnn-D);
  \draw[labwire] (xnn-S) -- (6.55, 0.90);
  \labGND[ink]{6.55}{0.90}
  \node[right=3pt, font=\scriptsize, text=ink] at (6.75, 4.20) {\texttt{XON}};
  \node[right=3pt, font=\scriptsize, text=ink] at (6.75, 1.95) {\texttt{XNN}};
  \labDot[ink]{6.55}{3.15}
  \draw[labwire] (6.55, 3.15) -- (7.65, 3.15);
  \labDot[ink]{7.65}{3.15}
  \node[above=2pt, font=\scriptsize\bfseries] at (7.65, 3.15) {\texttt{other}};
  \labCV[ink]{7.65}{0.90}{3.15}
  \labGND[ink]{7.65}{0.90}
  \node[right=5pt, font=\scriptsize] at (7.75, 1.95) {$C_R$};

  \draw[labwire] (xnp-G) -- (xnn-G);
  \labDot[ink]{3.95}{1.95}
  \node[below right=1pt, font=\scriptsize\bfseries] at (3.98, 1.92) {\texttt{fc}};
  \node[draw=slate, fill=slate!5, rounded corners=2pt, font=\scriptsize, inner sep=2.5pt] (cmfb) at (3.95, 0.88) {CMFB Amp};
  \draw[labwire] (cmfb.north) -- (3.95, 1.95);

  \labCH[ink]{1.35}{2.85}{3.15}
  \node[above=5pt, font=\scriptsize] at (2.15, 3.21) {$C_{\rm cmp}$};
  \labRH[ink]{2.85}{3.95}{3.15}
  \node[above=4pt, font=\scriptsize] at (3.40, 3.19) {$R_{\rm cmp}$};
  \labDot[ink]{3.95}{3.15}
  \draw[labwire] (3.95, 3.15) -- (3.95, 1.95);

  \labRH[ink]{3.95}{4.90}{3.15}
  \node[above=4pt, font=\scriptsize] at (4.42, 3.19) {$R_{\rm cmn}$};
  \labDot[fixblue]{4.90}{3.15}
  \node[below left=1pt, font=\tiny\bfseries, text=fixblue] at (4.90, 3.11) {\texttt{zcn}};
  \labCH[ink]{4.90}{6.55}{3.15}
  \node[below=5pt, font=\scriptsize] at (5.72, 3.04) {$C_{\rm cmn}$};

  \labDot[fixblue]{6.30}{3.15}
  \draw[labbold=fixblue] (4.90, 3.15) -- (4.90, 3.82) (6.30, 3.82) -- (6.30, 3.15);
  \labRH[fixblue]{4.90}{5.65}{3.82}
  \labCH[fixblue]{5.65}{6.30}{3.82}

  \draw[-{Latex[length=2.1mm]}, crimson, line width=1.2pt, dashed]
    (1.85, 2.38) -- (6.05, 2.38) -- (6.05, 1.38) -- (5.05, 1.38);
  \draw[-{Latex[length=2.0mm]}, crimson, line width=1.2pt, dashed]
    (2.85, 1.38) -- (1.85, 1.38) -- (1.85, 2.32);
  \node[draw=crimson, fill=white, text=crimson, rounded corners=2pt, font=\scriptsize\bfseries, inner sep=2pt]
    at (3.95, 5.42) {Loop \#1 (46.8\%): \texttt{fc}--$C_{\rm cmp}$--\texttt{out}--MOS--\texttt{other}--$C_{\rm cmn}$--\texttt{fc}};

  \node[text=fixblue, font=\scriptsize\bfseries, anchor=west] at (0.30, -0.45)
    {Added across (\texttt{other}, \texttt{zcn}): $75.3\kohm,\ 0.10\,$pF ($F_3\!=\!96.4\%$)};
\end{scope}
\end{tikzpicture}}
  \caption{Multi-loop localization and stabilization on RF and differential circuits. (a)~2.4 GHz cascode LNA (\texttt{lna-b}): Loop~\#1 traces drain-to-gate parasitic coupling through the input match, Loop~\#2 (amber) traces the source-degeneration spiral return $L_s$, and the solid-blue damper shunts gate inductor $L_g$. (b)~Fully differential Miller OTA (\texttt{fd-b}): Loop~\#1 traces the CMFB Miller cross-path linking both outputs through \texttt{fc}, damped by the solid-blue branch across (\texttt{other}, \texttt{zcn}).}
  \label{fig:sch_lna_fd}
\end{figure}

Figures~\ref{fig:sch_cml_tia} and~\ref{fig:sch_lna_fd} draw four of these circuits, marking the localized current loops in crimson/amber and the added series $R$--$C$ dampers in solid blue; Table~\ref{tab:found_loops} lists the corresponding oriented node--branch--node paths:
\begin{itemize}[leftmargin=1.5em,itemsep=2pt]
  \item In the $28\text{ Gb/s}$ CML driver (Fig.~\ref{fig:sch_cml_tia}(a)), 99.7\% of the $18.5\text{ GHz}$ modal current energy falls into a single loop formed by the supply source, bypass capacitor $C_{\rm byp}$, rail resistance $R_{\rm loss}$, and package bondwire $L_{\rm bond}$.
  \item In the inverter TIA (Fig.~\ref{fig:sch_cml_tia}(b)), the first loop captures 76.9\% of the current along the output-to-input peaking parasitic path ($C_L \to C_{\rm pk} \to R_{\rm pk} \to L_{\rm pk}$), and adding the load and supply-bond returns brings the captured energy to 95.0\%.
  \item In the $2.4\text{ GHz}$ cascode LNA (Fig.~\ref{fig:sch_lna_fd}(a)), the top two loops isolate the drain-to-gate parasitic coupling ring through the input match together with the source-degeneration spiral return $L_s$. Notably, when Algorithm~\ref{alg:damp} ranks candidate damping ports by residue sensitivity, the best port is across the gate inductor $L_g$ (which appears in the fifth sparse current loop). This illustrates why loop localization and adjoint port ranking complement each other: current pursuit shows where energy circulates, while residue sensitivity finds the high-impedance reactive element where a small loss shifts the pole most effectively.
  \item In the fully differential Miller OTA (Fig.~\ref{fig:sch_lna_fd}(b)), the dominant extracted loop traces the common-mode feedback cross-path linking both outputs through $C_{\rm cmp}/R_{\rm cmp}$ and $C_{\rm cmn}/R_{\rm cmn}$ via the shared CMFB node \texttt{fc}.
\end{itemize}

\begin{table}[tbp]
  \centering
  \caption{Oriented physical loops extracted by Algorithm~\ref{alg:sparse} from closed-circuit unstable eigenvectors on five representative Sky130A circuits, showing loop amplitude $|z_k|\angle\phi_k$ and cumulative explained current energy $F_k$.}
  \label{tab:found_loops}
  \scriptsize
  \setlength{\tabcolsep}{4pt}
  \renewcommand{\arraystretch}{1.26}
  \begin{tabularx}{\linewidth}{@{}lcr>{\raggedright\arraybackslash}X>{\raggedright\arraybackslash}p{3.0cm}@{}}
    \toprule
    \textbf{Circuit} & \textbf{Loop} & $\mathbf{F_k}$ & \textbf{Extracted Oriented Physical Loop} & \textbf{Physical Diagnosis} \\
    \textbf{(Mode)} & $|z_k|\angle\phi_k$ & \textbf{(\%)} & \texttt{node --[branch]--> node ... --> start} & \\
    \midrule
    \texttt{cml-b} & \#1 & 99.7 &
    \texttt{raw} $\xrightarrow{V_s}$ \texttt{0} $\xrightarrow{C_{\rm byp}}$ \texttt{vdd} $\xrightarrow{R_{\rm loss}}$ \texttt{rail} $\xrightarrow{L_{\rm bond}}$ \texttt{raw} &
    Supply-decoupling \& bondwire $LC$ resonance \\
    (18.5 GHz) & $0.51\angle 179^\circ$ & & & (single dominant loop) \\
    \addlinespace[3pt]
    \texttt{tia-b} & \#1 & 76.9 &
    \texttt{inp} $\xrightarrow{\text{MOS}}$ \texttt{0} $\xrightarrow{C_L}$ \texttt{out} $\xrightarrow{C_{\rm pk}}$ \texttt{pad} $\xrightarrow{R_{\rm pk}}$ \texttt{lead} $\xrightarrow{L_{\rm pk}}$ \texttt{inp} &
    Output-to-input peaking parasitic ring \\
    (5.61 GHz) & $0.45\angle 118^\circ$ & (95.0$^*$) &
    \emph{\#2:} \texttt{out} $\xrightarrow{C_L}$ \texttt{0} $\xrightarrow{\text{MOS}}$ \texttt{out}; \quad
    \emph{\#3:} \texttt{raw} $\xrightarrow{V_s}$ \texttt{0} $\xrightarrow{\text{MOS}}$ \texttt{vdd} $\xrightarrow{L_{\rm bond}}$ \texttt{raw} &
    $+$ load \& supply-bond return \\
    \addlinespace[3pt]
    \texttt{lna-b} & \#1 & 39.3 &
    \texttt{inp} $\xrightarrow{R_{\rm in}}$ \texttt{0} $\xrightarrow{\text{MOS}}$ \texttt{drain} $\xrightarrow{C_{\rm cross}}$ \texttt{pad} $\xrightarrow{L_{\rm cross}}$ \texttt{lead} $\xrightarrow{R_{\rm cpl}}$ \texttt{match} $\xrightarrow{C_{\rm in}}$ \texttt{inp} &
    Drain-to-gate coupling through input match \\
    (2.91 GHz) & \#2 & 77.6 &
    \texttt{source} $\xrightarrow{R_{26},R_9,L_s}$ \texttt{0} $\xrightarrow{\text{MOS}}$ \texttt{source} &
    Source-degen.\ spiral return \\
    \addlinespace[3pt]
    \texttt{fd-b} & \#1 & 46.8 &
    \texttt{fc} $\xrightarrow{R_{\rm cmp}}$ \texttt{fcp} $\xrightarrow{C_{\rm cmp}}$ \texttt{out} $\xrightarrow{\text{MOS}}$ \texttt{0} $\xrightarrow{\text{MOS}}$ \texttt{other} $\xrightarrow{C_{\rm cmn}}$ \texttt{fcn} $\xrightarrow{R_{\rm cmn}}$ \texttt{fc} &
    Differential Miller cross-path across outputs \\
    (208 MHz) & $0.16\angle{-140^\circ}$ & (96.4$^*$) &
    \emph{\#2:} \texttt{other} $\xrightarrow{C_R}$ \texttt{0} $\xrightarrow{\text{MOS}}$ \texttt{other}; \quad
    \emph{\#3:} \texttt{out} $\xrightarrow{C_L}$ \texttt{0} $\xrightarrow{\text{MOS}}$ \texttt{out} &
    $+$ differential load returns \\
    \addlinespace[3pt]
    \texttt{ab-c} & \#1--\#2 & 97.2 &
    \emph{\#1:} \texttt{out} $\xrightarrow{C_L}$ \texttt{0} $\xrightarrow{\text{MOS}}$ \texttt{out}; \quad
    \emph{\#2:} \texttt{vdd} $\xrightarrow{V_s}$ \texttt{0} $\xrightarrow{\text{MOS}}$ \texttt{vdd} &
    Output-stage load \& supply currents $+$ \\
    (4.45 MHz) & \#3 & 99.4 &
    \texttt{second} $\xrightarrow{R_z}$ \texttt{miller} $\xrightarrow{C_m}$ \texttt{out} $\xrightarrow{\text{MOS}}$ \texttt{0} $\xrightarrow{\text{MOS}}$ \texttt{second} &
    2nd-stage Miller return \\
    \bottomrule
  \end{tabularx}
  \vspace{2pt}
  {\footnotesize\raggedright $^*$Cumulative $F_3$ after including Loops \#2 and \#3; \texttt{MOS} denotes the BSIM4v5 multiport terminal branch.\par}
\end{table}

\begin{figure}[tbp]
  \centering
  \includegraphics[width=\linewidth]{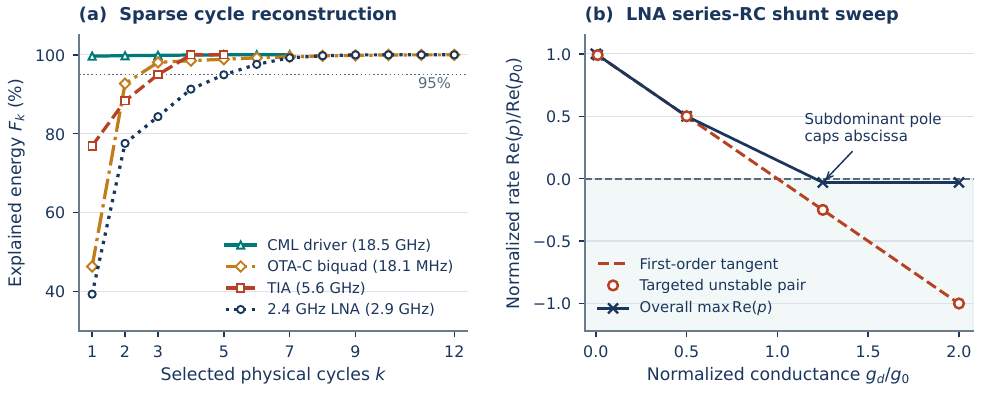}
  \caption{Sparse loop reconstruction and LNA damping sweep. (a)~Cumulative explained modal current energy $F_k$ versus number of extracted physical cycles. (b)~LNA pole real part as a function of normalized series $R$--$C$ conductance $g_d/g_0$, comparing the first-order sensitivity line against full-spectrum pole tracking.}
  \label{fig:sparse_lna}
\end{figure}

Figure~\ref{fig:sparse_lna} and Table~\ref{tab:apps14} summarize the results across all 14 circuits. In 13 out of 14 designs, just three physical loops explain 95\% or more of the squared modal current norm. The finite-difference pole shift at $0.01g_0$ agrees with the analytical formula~\eqref{eq:slope} to within 0.5\% on every circuit, and the resulting series $R$--$C$ shunts stabilize all 14 designs, as confirmed by independent transient and impedance checks in standalone \texttt{ngspice}.

\begin{table}[tbp]
  \centering
  \caption{Sparse localization, sensitivity accuracy, and series $R$--$C$ stabilization across 14 Sky130A circuits. $F_3$ is the modal current energy captured by 3 loops; \emph{Step Ratio} compares actual vs.\ first-order predicted pole shift at $0.01g_0$.}
  \label{tab:apps14}
  \footnotesize
  \setlength{\tabcolsep}{4.2pt}
  \begin{tabular}{@{}llrrrrrrrr@{}}
    \toprule
    \textbf{Circuit} & \textbf{Topology / Stressed Path} & \textbf{Mode} & $\mathbf{F_3}$ & \textbf{Step} & \multicolumn{2}{c}{\textbf{Max $\re p$ ($10^6\persec$)}} & \multicolumn{2}{c}{\textbf{Synthesized Shunt}} \\
    \cmidrule(lr){6-7}\cmidrule(lr){8-9}
    \textbf{ID} & & \textbf{(MHz)} & \textbf{(\%)} & \textbf{Ratio} & Before & After & $R_d$ ($\kohm$) & $C_d$ (pF) \\
    \midrule
    \texttt{cml-b}     & 28G CML TX supply rail          & 18507 & 99.9 & 0.999 & $+483.1$  & $-47.5$  & 0.58  & 0.15 \\
    \texttt{tia-b}     & Inverter TIA peaking path       & 5605  & 95.0 & 1.000 & $+2028.2$ & $-489.2$ & 2.76  & 0.10 \\
    \texttt{lna-b}     & 2.4G Cascode LNA coupling       & 2914  & 84.3 & 1.000 & $+337.9$  & $-10.2$  & 3.34  & 0.16 \\
    \texttt{fast}      & High-speed Miller op-amp        & 702.4 & 99.0 & 0.999 & $+397.8$  & $-65.5$  & 1.85  & 1.23 \\
    \texttt{fd-b}      & FD two-stage Miller OTA         & 207.8 & 96.4 & 1.000 & $+6.19$   & $-1.50$  & 75.3  & 0.10 \\
    \texttt{sampling}  & Switched-cap sampling OTA       & 140.3 & 96.8 & 1.000 & $+5.07$   & $-1.24$  & 800   & 0.014 \\
    \texttt{folded}    & Folded-cascode OTA              & 105.2 & 98.3 & 1.000 & $+41.4$   & $-8.82$  & 13.0  & 1.16 \\
    \texttt{precision} & Precision Miller op-amp         & 48.5  & 99.7 & 1.000 & $+12.9$   & $-3.00$  & 51.8  & 0.63 \\
    \texttt{driver}    & Low-power line driver           & 38.2  & 99.9 & 1.000 & $+15.3$   & $-0.022$ & 54.4  & 0.77 \\
    \texttt{biquad-c}  & FD OTA-C biquad filter          & 18.1  & 98.1 & 1.000 & $+2.00$   & $-0.50$  & 512   & 0.17 \\
    \texttt{nmos-b}    & Low-dropout NMOS regulator      & 14.1  & 99.9 & 1.000 & $+2.46$   & $-0.60$  & 587   & 0.19 \\
    \texttt{ab-c}      & Class-AB two-stage amplifier    & 4.45  & 99.4 & 1.000 & $+1.39$   & $-0.34$  & 90.3  & 3.96 \\
    \texttt{pmos}      & PMOS-pass LDO regulator         & 4.26  & 100.0 & 0.995 & $+1.43$  & $-0.25$  & 53.6  & 6.97 \\
    \texttt{nested-c}  & Three-stage nested-Miller OTA   & 3.16  & 100.0 & 1.000 & $+1.02$  & $-0.25$  & 119   & 4.24 \\
    \bottomrule
  \end{tabular}
\end{table}

\subsection{Hidden Instabilities in Public Analog Benchmark Circuits}
\label{sec:analog}
To see how closed-circuit loop analysis behaves on circuits designed independently of this work, we screened 21 Sky130A reference designs adapted from the public Analog Design Bench dataset~\cite{adb} using our bundled binned BSIM4v5 model library. (Because wide multi-finger devices were mapped to parallel binned instances under this library, these tests examine stability mechanisms of the adapted netlists rather than grading the original benchmark environment.) Out of the 21 circuits, 19 had all poles in the LHP, one bandgap circuit was flagged by the three-frequency check for non-affine modeling, and one circuit---a 45-MOSFET complementary folded-cascode class-AB op-amp connected as a unity-gain follower---turned out to have an unstable $13.8\text{ MHz}$ pole pair under its standard AC capacitive load ($C_L = 4\text{ pF}$).

\begin{figure}[tbp]
  \centering
  \resizebox{\linewidth}{!}{\input{figures/sch_class_ab.tex}}
  \caption{Schematic of the public 45-MOSFET Class-AB folded-cascode op-amp showing LoopSPICE's diagnosis of its $13.8\text{ MHz}$ oscillation. Crimson marks the active three-transistor loop driving the instability (\texttt{vout} $\to$ \texttt{vinn} $\to$ \texttt{XMN8} $\to$ \texttt{fp1/fp2} $\to$ \texttt{XMP16} $\to$ \texttt{gp} $\to$ \texttt{XMP19} $\to$ \texttt{vout}); teal marks opposing transistors that damp the mode (\texttt{XMN17}, \texttt{XBN2}); amber marks the cascode Miller branches; and solid blue marks the internal (\texttt{cmp\_n}) and external (\texttt{vinn}/\texttt{vout}) series $R$--$C$ dampers sized by Algorithm~\ref{alg:damp}.}
  \label{fig:ab_loop}
\end{figure}

\begin{figure}[tbp]
  \centering
  \includegraphics[width=\linewidth]{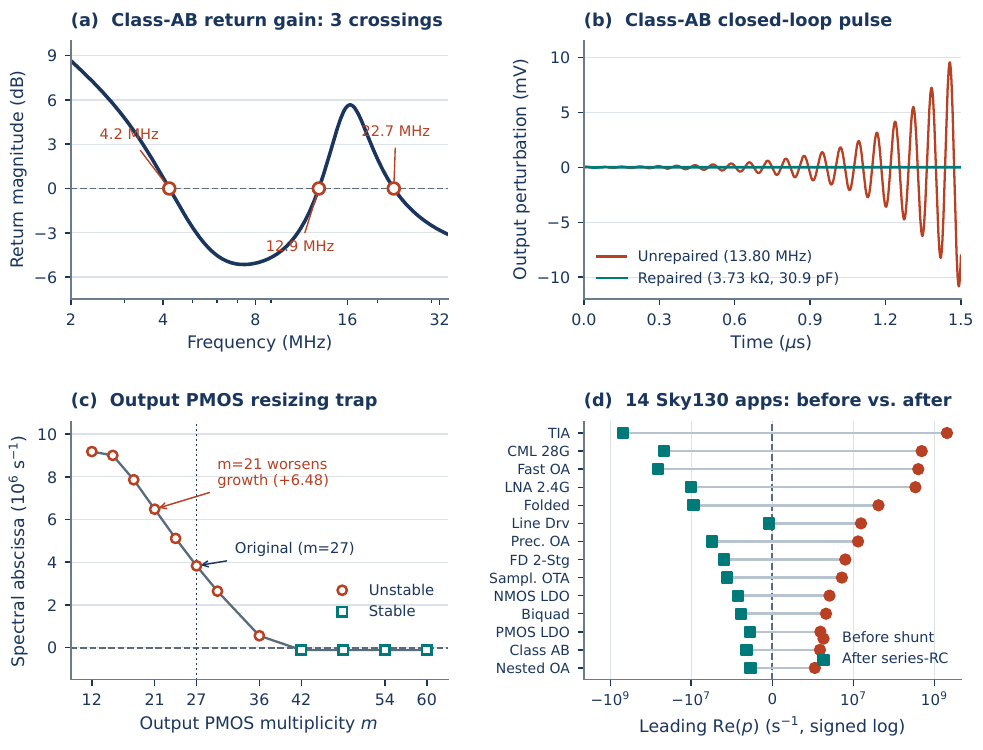}
  \caption{Diagnosis and repair of public analog benchmark circuits. (a)~Class-AB follower open-loop gain showing three unity crossings despite a $67.8^\circ$ first-crossing phase margin. (b)~Standalone \texttt{ngspice} closed-loop transient pulse before and after adding the $3.73\kohm, 30.9\text{ pF}$ series $R$--$C$ shunt. (c)~Output-PMOS multiplicity sweep: shrinking $m$ from 27 to 21 shifts the DC bias and worsens growth even though fixed-bias $\partial p/\partial \gm$ is positive. (d)~Leading pole real part before and after series $R$--$C$ damping across all 14 Sky130 application circuits.}
  \label{fig:analog_ab}
\end{figure}

\paragraph{Why standard testbenches missed the Class-AB oscillation.}
Figure~\ref{fig:ab_loop} shows the signal-path schematic of the op-amp. It uses complementary NMOS and PMOS input pairs (\texttt{XMN8}/\texttt{XMN9} and \texttt{XMP6}/\texttt{XMP7}), a folded-cascode summing stage (\texttt{XMP13}--\texttt{XMP16} and \texttt{XMN15}/\texttt{XMN16}/\texttt{XBN1}--\texttt{XBN2}), a Monticelli class-AB bias mesh connecting the output gates \texttt{gp} and \texttt{gn}, a rail-to-rail output stage (\texttt{XMP19}, \texttt{XMN17}), and two cascode Miller compensation branches ($C_{\rm MP}/R_{\rm CP}$ and $C_{\rm MN}/R_{\rm CN}$). Looking into the original testbenches showed why the problem went unnoticed:
\begin{enumerate}[leftmargin=1.5em,itemsep=2pt]
  \item The AC stability testbench measured phase margin at the \emph{first} unity-gain crossing of the opened loop and obtained $67.8^\circ$. Plotting the return ratio more finely (Fig.~\ref{fig:analog_ab}(a)) reveals three unity crossings near $4.3$, $11.8$, and $18.7\text{ MHz}$, where high-frequency phase lag through the cascode-Miller loop causes closed-loop instability.
  \item The transient step testbench included a $10\kohm$ load resistor that happened to damp the mode, whereas closing the follower with the AC bench's $4\text{ pF}$ capacitive load produced a growing $13.8\text{ MHz}$ oscillation (also confirmed with unsplit multi-finger \texttt{wnflag=1} devices). Sweeping $C_L$ further showed non-monotonic behavior: the follower oscillates for $C_L \le 15\text{ pF}$, becomes briefly stable near $20\text{ pF}$, and oscillates again for $C_L \ge 30\text{ pF}$.
\end{enumerate}

\paragraph{Loop attribution, series $R$--$C$ repair, and a resizing pitfall.}
Computing the channel-interaction matrix~\eqref{eq:channel_map} across all 45 MOSFETs immediately identifies the active loop driving the $13.8\text{ MHz}$ mode (crimson path in Fig.~\ref{fig:ab_loop}):
\begin{equation}
  \texttt{vout} \;\xrightarrow{\texttt{Vclosed}}\; \texttt{vinn}
  \;\xrightarrow{\texttt{XMN8}}\; \texttt{fp1/fp2}
  \;\xrightarrow{\texttt{XMP16}}\; \texttt{gp}
  \;\xrightarrow{\texttt{XMP19}}\; \texttt{vout},
  \label{eq:ab_loop}
\end{equation}
with output PMOS \texttt{XMP19} contributing the largest destabilizing sensitivity. At the same time, the complementary output NMOS \texttt{XMN17} and cascode \texttt{XBN2} act in the opposite direction and damp the mode (teal devices in Fig.~\ref{fig:ab_loop}), while large high-frequency currents circulate through both cascode Miller paths (amber).

Running Algorithm~\ref{alg:damp} yields two clean stabilization options (drawn in solid blue in Fig.~\ref{fig:ab_loop}). If internal nodes are available, the lower Miller node \texttt{cmp\_n} has the strongest residue sensitivity, where a $5.55\kohm, 20.8\text{ pF}$ series $R$--$C$ branch to ground stabilizes the amplifier without loading the output pin. If only external pins may be touched, the algorithm picks \texttt{vinn}/\texttt{vout}, where a $3.73\kohm, 30.9\text{ pF}$ series $R$--$C$ shunt stabilizes all five Sky130 corners and reduces step settling time from $2.18\us$ to $0.38\us$ (Fig.~\ref{fig:analog_ab}(b)).

It is instructive to compare this passive shunt against transistor resizing (Fig.~\ref{fig:analog_ab}(c)). Because \texttt{XMP19} ($m=27$) has a large positive small-signal sensitivity $\partial\re(p)/\partial\gm$, one might expect that making \texttt{XMP19} smaller will reduce loop gain and improve stability. Indeed, scaling down its linearized $\gm$ stamp while freezing the DC operating point removes the unstable pole. When we actually reduced its physical multiplicity from $m=27$ to $m=21$ and re-solved DC, however, the class-AB bias shifted and the growth rate nearly doubled; stability returned only when $m$ was increased to $42$. We observed a similar effect in the two-stage Miller OTA, where weakening every transistor along an unstable ring made the oscillation worse because a diode-connected load on that ring was providing damping. Because a DC-blocking series $R$--$C$ shunt leaves the DC operating point untouched, its small-signal prediction carries over directly to the nonlinear circuit.

To test common-mode loops as well, we added small capacitive loads ($3$--$10\text{ pF}$) to the CMFB sense nodes of four differential circuits from the benchmark: two switched-capacitor sampling OTAs ($\times 8$ and $\times 1$), a two-stage Miller OTA, and an OTA-C biquad. All three OTAs kept differential phase margins above $72^\circ$ when probed differentially, yet developed $4$--$43\text{ MHz}$ CMFB oscillations. As summarized in Table~\ref{tab:adb_repairs}, LoopSPICE's predicted frequencies and growth rates agree closely with standalone \texttt{ngspice} pulse fits, and the synthesized series $R$--$C$ dampers stabilize every design across all five process corners.

\begin{table}[tbp]
  \centering
  \caption{Public Analog Design Bench instabilities and 5-corner series $R$--$C$ repairs (at $4g_0$). Differential OTAs kept $>72^\circ$ differential phase margin while oscillating in CMFB. Standalone \texttt{ngspice} pulse fits confirm predicted frequencies and growth rates.}
  \label{tab:adb_repairs}
  \footnotesize
  \setlength{\tabcolsep}{4.2pt}
  \begin{tabular}{@{}lrrrrrrrrc@{}}
    \toprule
    & \textbf{Diff.\ PM} & \textbf{Mode} & \multicolumn{2}{c}{\textbf{Max $\re p$ ($10^6\persec$)}} & \multicolumn{2}{c}{\textbf{Pulse Fit Err.}} & \multicolumn{2}{c}{\textbf{Series Shunt}} & \textbf{PVT} \\
    \cmidrule(lr){4-5}\cmidrule(lr){6-7}\cmidrule(lr){8-9}
    \textbf{Design} & (deg) & (MHz) & Before & After & Freq. & Rate & $R_d$ ($\kohm$) & $C_d$ (pF) & \textbf{Pass} \\
    \midrule
    Class-AB follower         & 67.8$^\dagger$ & 13.8 & $+3.83$ & $-0.11$ & 0.04\% & 0.07\% & 3.73  & 30.9  & 5 / 5 \\
    Sampling OTA ($\times 8$) & 73.2           & 42.9 & $+6.48$ & $-19.0$ & 0.03\% & 0.12\% & 70.5  & 0.53  & 5 / 5 \\
    Sampling OTA ($\times 1$) & 77.0           & 13.0 & $+1.23$ & $-2.98$ & 0.04\% & 0.10\% & 191   & 0.64  & 5 / 5 \\
    Two-stage Miller OTA      & 72.3           & 27.9 & $+8.87$ & $-17.7$ & 0.01\% & 0.06\% & 25.1  & 2.28  & 5 / 5 \\
    OTA-C Biquad filter       & ---            & 3.98 & $+2.12$ & $-2.61$ & 0.08\% & 0.55\% & 524   & 0.76  & 5 / 5 \\
    \bottomrule
  \end{tabular}
  \vspace{2pt}
  {\footnotesize\raggedright $^\dagger$Phase margin at first unity crossing; finer sweep shows crossings at $4.3$, $11.8$, and $18.7\text{ MHz}$.\par}
\end{table}

\subsection{Even, Odd, and Multi-Way Modes in Multistage RF Amplifiers}
\label{sec:rf}
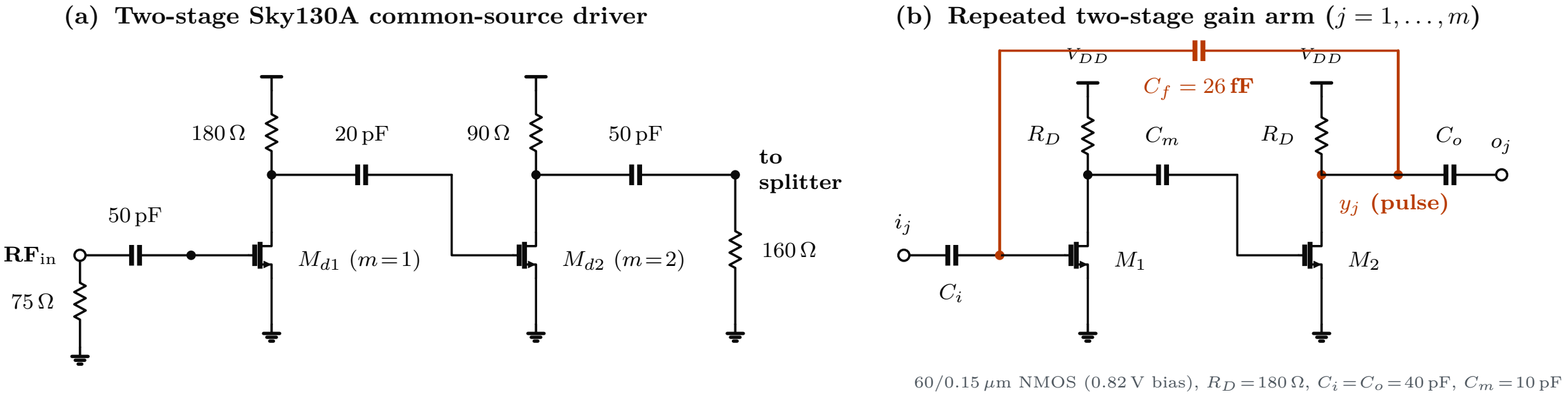
\begin{figure}[tbp]
  \centering
  \resizebox{\linewidth}{!}{\begin{tikzpicture}[font=\scriptsize]

\node[font=\footnotesize\bfseries, text=ink, anchor=west] at (-0.35, 4.45)
  {(a)\enspace Two-stage Sky130A common-source driver};

\labCH[ink]{0.0}{1.45}{1.35}
\node[above=5pt, font=\scriptsize] at (0.72, 1.42) {$50\,$pF};
\labRV[ink]{0.0}{0.15}{1.35}
\node[left=4pt, font=\scriptsize] at (-0.06, 0.75) {$75\,\Omega$};
\labGND[ink]{0.0}{0.15}
\labPort[ink]{0.0}{1.35}
\node[left=3pt, font=\scriptsize\bfseries] at (-0.05, 1.35) {RF$_{\rm in}$};

\labDot[ink]{1.45}{1.35}
\labNMOS[ink]{2.50}{1.35}{1}{md1}
\draw[labwire] (1.45, 1.35) -- (md1-G) (md1-S) -- (2.50, 0.45);
\labGND[ink]{2.50}{0.45}
\node[right=3pt, font=\scriptsize] at (2.60, 1.28) {$M_{d1}\ (m\!=\!1)$};
\draw[labwire] (md1-D) -- (2.50, 2.40);
\labDot[ink]{2.50}{2.40}
\labRV[ink]{2.50}{2.40}{3.50}
\node[left=4pt, font=\scriptsize] at (2.44, 2.95) {$180\,\Omega$};
\labVDD[ink]{2.50}{3.50}

\labCH[ink]{2.50}{4.85}{2.40}
\node[above=5pt, font=\scriptsize] at (3.68, 2.48) {$20\,$pF};
\labNMOS[ink]{5.95}{1.35}{1}{md2}
\draw[labwire] (4.85, 2.40) -- (4.85, 1.35) -- (md2-G) (md2-S) -- (5.95, 0.45);
\labGND[ink]{5.95}{0.45}
\node[right=3pt, font=\scriptsize] at (6.05, 1.28) {$M_{d2}\ (m\!=\!2)$};
\draw[labwire] (md2-D) -- (5.95, 2.40);
\labDot[ink]{5.95}{2.40}
\labRV[ink]{5.95}{2.40}{3.50}
\node[left=4pt, font=\scriptsize] at (5.89, 2.95) {$90\,\Omega$};
\labVDD[ink]{5.95}{3.50}

\labCH[ink]{5.95}{8.55}{2.40}
\node[above=5pt, font=\scriptsize] at (7.25, 2.48) {$50\,$pF};
\labDot[ink]{8.55}{2.40}
\labRV[ink]{8.55}{0.45}{2.40}
\node[right=4pt, font=\scriptsize] at (8.62, 1.42) {$160\,\Omega$};
\labGND[ink]{8.55}{0.45}
\node[right=3pt, font=\scriptsize\bfseries, align=left] at (8.62, 2.45) {to\\splitter};

\begin{scope}[xshift=10.75cm, yshift=0cm]
  \node[font=\footnotesize\bfseries, text=ink, anchor=west] at (-0.25, 4.45)
    {(b)\enspace Repeated two-stage gain arm ($j = 1,\dots,m$)};

  \labCH[ink]{0.0}{1.25}{1.35}
  \node[below=5pt, font=\scriptsize] at (0.62, 1.28) {$C_i$};
  \labPort[ink]{0.0}{1.35}
  \node[above=3pt, font=\scriptsize\bfseries] at (0.0, 1.38) {$i_j$};
  \labDot[crimson]{1.25}{1.35}

  \labNMOS[ink]{2.40}{1.35}{1}{m1}
  \draw[labwire] (1.25, 1.35) -- (m1-G) (m1-S) -- (2.40, 0.45);
  \labGND[ink]{2.40}{0.45}
  \node[right=3pt, font=\scriptsize] at (2.50, 1.28) {$M_1$};
  \draw[labwire] (m1-D) -- (2.40, 2.40);
  \labDot[ink]{2.40}{2.40}
  \labRV[ink]{2.40}{2.40}{3.42}
  \node[left=4pt, font=\scriptsize] at (2.34, 2.92) {$R_D$};
  \labVDD[ink]{2.40}{3.42}
  \node[above=5pt, font=\tiny] at (2.40, 3.55) {$V_{DD}$};

  \labCH[ink]{2.40}{4.35}{2.40}
  \node[above=5pt, font=\scriptsize] at (3.38, 2.48) {$C_m$};
  \labNMOS[ink]{5.45}{1.35}{1}{m2}
  \draw[labwire] (4.35, 2.40) -- (4.35, 1.35) -- (m2-G) (m2-S) -- (5.45, 0.45);
  \labGND[ink]{5.45}{0.45}
  \node[right=3pt, font=\scriptsize] at (5.55, 1.28) {$M_2$};
  \draw[labwire] (m2-D) -- (5.45, 2.40);
  \labDot[crimson]{5.45}{2.40}
  \labRV[ink]{5.45}{2.40}{3.42}
  \node[left=4pt, font=\scriptsize] at (5.39, 2.92) {$R_D$};
  \labVDD[ink]{5.45}{3.42}
  \node[above=5pt, font=\tiny] at (5.45, 3.55) {$V_{DD}$};

  \draw[labbold=crimson] (1.25, 1.35) -- (1.25, 4.02) (6.45, 4.02) -- (6.45, 2.40);
  \labCH[crimson]{1.25}{6.45}{4.02}
  \labDot[crimson]{6.45}{2.40}
  \node[below=5pt, text=crimson, font=\scriptsize\bfseries] at (3.85, 3.98) {$C_f = 26\,$fF};

  \draw[labwire] (5.45, 2.40) -- (6.45, 2.40);
  \labCH[ink]{6.45}{7.80}{2.40}
  \node[above=5pt, font=\scriptsize] at (7.12, 2.48) {$C_o$};
  \labPort[ink]{7.80}{2.40}
  \node[above=3pt, font=\scriptsize\bfseries] at (7.80, 2.43) {$o_j$};
  \node[below right=1pt, text=crimson, font=\scriptsize\bfseries] at (5.52, 2.32) {$y_j$ (pulse)};
  \node[font=\tiny, text=slate, anchor=west] at (0.0, -0.32)
    {$60/0.15\,\mu$m NMOS ($0.82\,$V bias), $R_D\!=\!180\,\Omega$, $C_i\!=\!C_o\!=\!40\,$pF, $C_m\!=\!10\,$pF};
\end{scope}
\end{tikzpicture}}
  \caption{Building blocks of the Sky130A multistage RF amplifier family. (a)~Two-stage common-source driver feeding the input splitter. (b)~Repeated two-stage common-source gain arm ($j = 1,\dots,m$) with feedback capacitor $C_f$ and single-drain transient probe $y_j$.}
  \label{fig:rf_arch}
\end{figure}

\begin{figure}[tbp]
  \centering
  \resizebox{\linewidth}{!}{\begin{tikzpicture}[font=\scriptsize]

\begin{scope}[xshift=0cm, yshift=4.60cm]
  \draw[draw=slate!40, rounded corners=4pt, line width=0.6pt] (-0.35, -0.50) rectangle (8.15, 3.60);
  \node[font=\footnotesize\bfseries, text=ink, anchor=west] at (-0.15, 3.28)
    {(a)\enspace 2-Way Parallel: odd mode ($2.64\,$GHz)};

  \node[draw=ink, fill=slate!5, rounded corners=2pt, minimum width=0.85cm, minimum height=1.55cm, line width=0.8pt, align=center] (sp1) at (0.45, 1.55) {Split\\$(+,+)$};
  \node[draw=ink, fill=slate!5, rounded corners=2pt, minimum width=0.85cm, minimum height=1.55cm, line width=0.8pt, align=center] (cb1) at (7.35, 1.55) {Comb.\\$(+,+)$};
  \node[draw=ink, fill=white, rounded corners=2pt, minimum width=1.65cm, minimum height=0.58cm, line width=0.8pt] (a1) at (4.20, 2.25) {Arm 1 ($C_f$)};
  \node[draw=ink, fill=white, rounded corners=2pt, minimum width=1.65cm, minimum height=0.58cm, line width=0.8pt] (a2) at (4.20, 0.85) {Arm 2 ($C_f$)};
  \draw[labwire] (sp1.east |- a1) -- node[above, font=\tiny, pos=0.25]{$i_1$} (a1.west);
  \draw[labwire] (sp1.east |- a2) -- node[below, font=\tiny, pos=0.25]{$i_2$} (a2.west);
  \draw[labwire] (a1.east) -- node[below, font=\tiny, pos=0.50]{$o_1$} (cb1.west |- a1);
  \draw[labwire] (a2.east) -- node[above, font=\tiny, pos=0.50]{$o_2$} (cb1.west |- a2);

  \draw[-{Latex[length=1.8mm]}, crimson, line width=1.15pt] (5.25, 2.52) -- (6.50, 2.52) node[above, midway, font=\tiny\bfseries]{$+1$};
  \draw[-{Latex[length=1.8mm]}, crimson, line width=1.15pt] (6.50, 0.58) -- (5.25, 0.58) node[below, midway, font=\tiny\bfseries]{$-1$ (odd)};

  \labDot[fixblue]{2.40}{2.25}
  \labDot[fixblue]{2.40}{0.85}
  \labRV[fixblue]{2.40}{0.85}{2.25}
  \node[left=4pt, text=fixblue, font=\tiny\bfseries, align=right] at (2.28, 1.55) {$200\,\Omega$\\bridge};
  \node[font=\tiny, text=slate, anchor=west] at (-0.15, -0.22)
    {+$6.25\,$nH series parasitic revives $8.19\,$GHz; parallel bridge cures};
\end{scope}

\begin{scope}[xshift=8.95cm, yshift=4.60cm]
  \draw[draw=slate!40, rounded corners=4pt, line width=0.6pt] (-0.35, -0.50) rectangle (8.15, 3.60);
  \node[font=\footnotesize\bfseries, text=ink, anchor=west] at (-0.15, 3.28)
    {(b)\enspace 2-Way Diff.: even mode ($2.64\,$GHz)};

  \node[draw=ink, fill=slate!5, rounded corners=2pt, minimum width=0.85cm, minimum height=1.55cm, line width=0.8pt, align=center] (sp2) at (0.45, 1.55) {Balun\\$(+,-)$};
  \node[draw=ink, fill=slate!5, rounded corners=2pt, minimum width=0.85cm, minimum height=1.55cm, line width=0.8pt, align=center] (cb2) at (7.35, 1.55) {Balun\\$(+,-)$};
  \node[draw=ink, fill=white, rounded corners=2pt, minimum width=1.65cm, minimum height=0.58cm, line width=0.8pt] (b1) at (4.25, 2.25) {Arm 1 ($C_f$)};
  \node[draw=ink, fill=white, rounded corners=2pt, minimum width=1.65cm, minimum height=0.58cm, line width=0.8pt] (b2) at (4.25, 0.85) {Arm 2 ($C_f$)};
  \draw[labwire] (sp2.east |- b1) -- (b1.west);
  \draw[labwire] (sp2.east |- b2) -- (b2.west);
  \draw[labwire] (b1.east) -- (cb2.west |- b1);
  \draw[labwire] (b2.east) -- (cb2.west |- b2);

  \draw[-{Latex[length=1.8mm]}, crimson, line width=1.15pt] (5.30, 2.52) -- (6.55, 2.52) node[above, midway, font=\tiny\bfseries]{$+1$};
  \draw[-{Latex[length=1.8mm]}, crimson, line width=1.15pt] (5.30, 0.58) -- (6.55, 0.58) node[below, midway, font=\tiny\bfseries]{$+1$ (even)};

  \node[draw=fixblue, fill=fixblue!6, text=fixblue, rounded corners=2pt, line width=0.85pt, font=\tiny\bfseries, align=center, inner sep=2pt]
    (sum) at (2.15, 1.55) {$\Sigma$-port\\$100\,\Omega$};
  \labDot[fixblue]{2.15}{2.25}
  \labDot[fixblue]{2.15}{0.85}
  \draw[labbold=fixblue] (2.15, 2.25) -- (sum.north) (2.15, 0.85) -- (sum.south);
  \node[font=\tiny, text=slate, anchor=west] at (-0.15, -0.22)
    {Bridge loads diff.\ signal; $\Sigma$-port damps only $(i_1+i_2)/\sqrt{2}$};
\end{scope}

\begin{scope}[xshift=0cm, yshift=0cm]
  \draw[draw=slate!40, rounded corners=4pt, line width=0.6pt] (-0.35, -0.55) rectangle (8.15, 3.65);
  \node[font=\footnotesize\bfseries, text=ink, anchor=west] at (-0.15, 3.33)
    {(c)\enspace Shared-Bias Diff.\ ($3.87\,$GHz, $K\!=\!2917$)};

  \node[draw=ink, fill=white, rounded corners=2pt, minimum width=1.65cm, minimum height=0.55cm, line width=0.8pt] (c1) at (6.55, 2.55) {Arm 1 ($10\,$fF)};
  \node[draw=ink, fill=white, rounded corners=2pt, minimum width=1.65cm, minimum height=0.55cm, line width=0.8pt] (c2) at (6.55, 0.75) {Arm 2 ($10\,$fF)};

  \labRH[fixblue]{0.15}{1.85}{1.65}
  \node[above=4pt, font=\tiny\bfseries, text=fixblue] at (1.00, 1.68) {$R_{\rm feed}$};
  \labPort[ink]{0.15}{1.65}
  \node[below=2pt, font=\tiny] at (0.15, 1.60) {$V_{\rm bias}$};
  \labLH[ink]{1.85}{3.65}{1.65}
  \node[above=4pt, font=\tiny] at (2.70, 1.70) {$L_{\rm feed}$};
  \labDot[ink]{3.65}{1.65}
  \node[above left=1pt, font=\tiny] at (3.62, 1.68) {\texttt{feed}};

  \draw[labwire] (3.65, 1.65) -- (3.65, 2.55) (3.65, 1.65) -- (3.65, 0.75);
  \labRH[ink]{3.65}{5.72}{2.55}
  \node[above=3pt, font=\tiny] at (4.68, 2.58) {$100\,\Omega$};
  \labRH[ink]{3.65}{5.72}{0.75}
  \node[below=3pt, font=\tiny] at (4.68, 0.72) {$100\,\Omega$};

  \draw[-{Latex[length=1.8mm]}, crimson, line width=1.1pt, dashed]
    (5.25, 2.15) -- (4.05, 2.15) -- (4.05, 1.18) -- (5.25, 1.18);
  \draw[-{Latex[length=1.8mm]}, crimson, line width=1.1pt, dashed]
    (3.45, 1.32) -- (2.10, 1.32);
  \node[text=crimson, font=\tiny\bfseries] at (2.75, 0.92) {$12\,$nH even loop};
  \node[draw=fixblue, fill=fixblue!6, text=fixblue, rounded corners=2pt, font=\tiny\bfseries, inner sep=2pt]
    at (1.50, 2.72) {$R_{\rm feed}\!: 2\,\Omega \to 500\,\Omega$};
  \node[font=\tiny, text=slate, anchor=west] at (-0.15, -0.25)
    {Shared $12\,$nH bias feed closes hidden even loop (invisible to diff.\ ports)};
\end{scope}

\begin{scope}[xshift=8.95cm, yshift=0cm]
  \draw[draw=slate!40, rounded corners=4pt, line width=0.6pt] (-0.35, -0.55) rectangle (8.15, 3.65);
  \node[font=\footnotesize\bfseries, text=ink, anchor=west] at (-0.15, 3.33)
    {(d)\enspace 4-Way Combiner: 6 RHP poles ($2.64\,$GHz)};

  \node[draw=ink, fill=slate!5, rounded corners=2pt, minimum width=0.78cm, minimum height=2.75cm, line width=0.8pt, align=center] (sp4) at (0.35, 1.60) {4-Way\\Split};
  \node[draw=ink, fill=slate!5, rounded corners=2pt, minimum width=0.78cm, minimum height=2.75cm, line width=0.8pt, align=center] (cb4) at (7.45, 1.60) {4-Way\\Comb.};

  \foreach \k/\y/\sgn in {1/2.82/{+}, 2/2.26/{-}, 3/0.94/{+}, 4/0.38/{-}}{
    \node[draw=ink, fill=white, rounded corners=1.5pt, minimum width=1.45cm, minimum height=0.38cm, line width=0.8pt, font=\tiny]
      (f\k) at (5.45, \y) {Arm \k};
    \draw[labwire] (sp4.east |- f\k) -- (f\k.west);
    \draw[labwire] (f\k.east) -- (cb4.west |- f\k);
    \node[font=\tiny\bfseries, text=crimson] at (6.65, \y+0.15) {$\sgn$};
  }

  \labDot[fixblue]{1.25}{2.82}
  \draw[labbold=fixblue] (1.25, 2.82) -- (1.25, 2.24);
  \labRV[fixblue]{1.25}{1.60}{2.24}

  \labDot[fixblue]{1.92}{2.26}
  \labRV[fixblue]{1.92}{1.60}{2.26}

  \labDot[fixblue]{1.92}{0.94}
  \labRV[fixblue]{1.92}{0.94}{1.60}

  \labDot[fixblue]{1.25}{0.38}
  \draw[labbold=fixblue] (1.25, 0.38) -- (1.25, 0.96);
  \labRV[fixblue]{1.25}{0.96}{1.60}

  \draw[labbold=fixblue] (1.25, 1.60) -- (2.32, 1.60);
  \labDot[fixblue]{1.92}{1.60}
  \labDot[fixblue]{2.32}{1.60}
  \node[fill=white, text=fixblue, font=\tiny\bfseries, inner sep=1.2pt, anchor=west] at (2.42, 1.60)
    {$v_\star\ (100\,\Omega/\text{leg})$};

  \node[font=\tiny, text=slate, anchor=west] at (-0.15, -0.25)
    {3-D zero-sum ($\sum x_k\!=\!0$); star damps all 6 poles ($\Delta S_{ij}\!<\!2\!\times\!10^{-10}$)};
\end{scope}
\end{tikzpicture}}
  \caption{Four multi-branch Sky130A RF topologies showing hidden loop modes found by LoopSPICE (crimson) and added signal-preserving stabilization elements (solid blue). (a)~2-way parallel pair: odd mode damped by a $200\ohm$ bridge. (b)~2-way differential pair: even mode damped by a $100\ohm$ sum-port termination. (c)~Shared-bias differential pair: $12\text{ nH}$ bias feed closes an even loop damped by raising $R_{\rm feed}$ to $500\ohm$. (d)~4-way combiner: 3-D zero-sum space (6 RHP poles) damped by a 4-leg $100\ohm$ floating resistive star.}
  \label{fig:rf_top}
\end{figure}
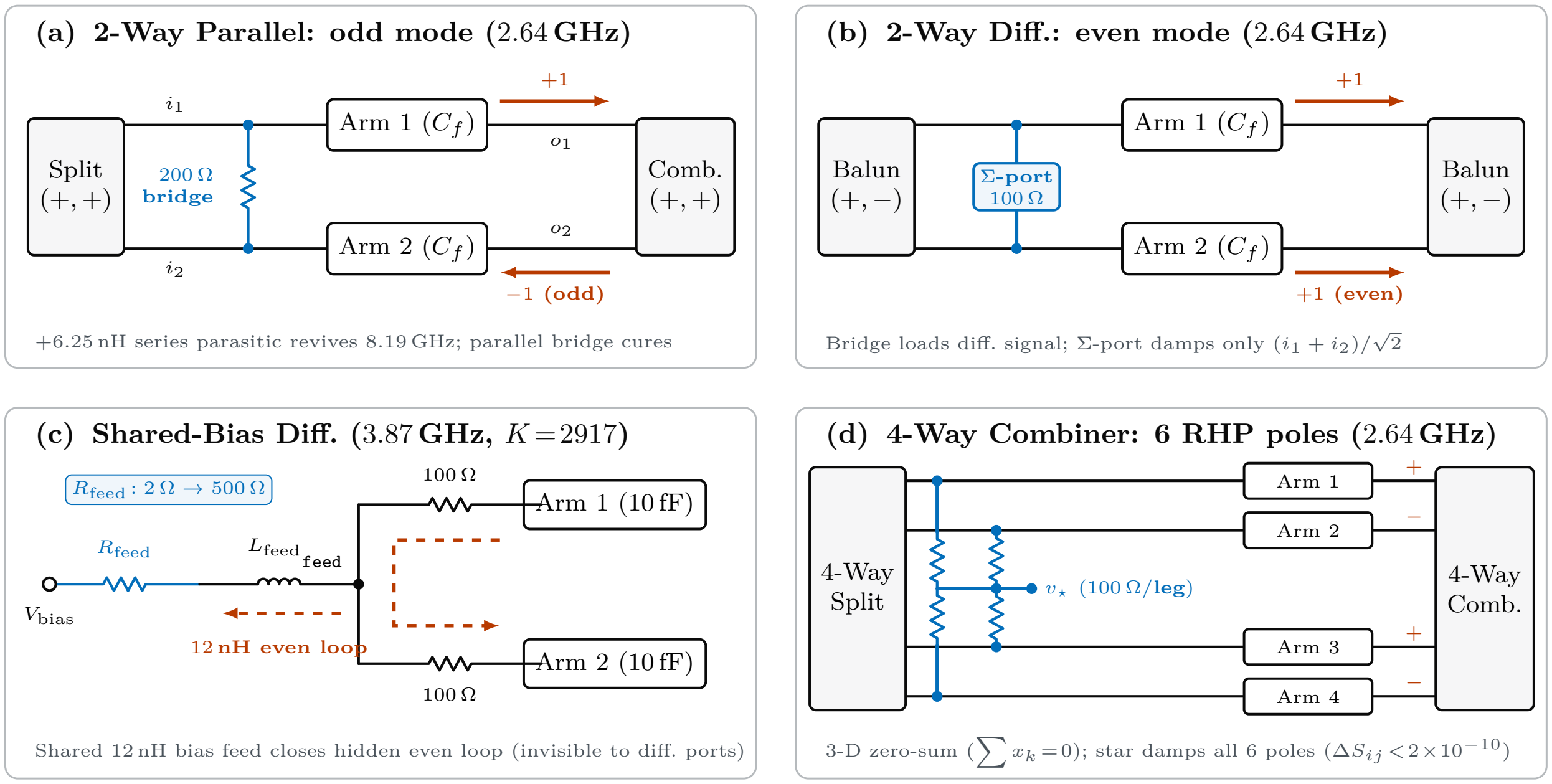

To test multi-branch RF stability analysis (Section~\ref{sec:rf_theory}), we built a set of multistage Sky130A RF amplifiers operating from a $1.8\text{ V}$ supply (Figs.~\ref{fig:rf_arch}--\ref{fig:rf_top}). A two-stage common-source NMOS driver ($60/0.15\,\mu\text{m}$ unit devices, $m=1$ driving $m=2$) feeds $m \in \{2, 4\}$ parallel two-stage gain arms through reciprocal splitters and combiners, with feedback capacitance $C_f$ across each arm. Four topologies were tested (Fig.~\ref{fig:rf_top}): a 2-way in-phase parallel amplifier, a 2-way differential amplifier, a differential amplifier whose arms share a $12\text{ nH}$ gate-bias feed inductor ($C_f=10\text{ fF}$), and a 4-way power combiner.

\begin{figure}[tbp]
  \centering
  \includegraphics[width=\linewidth]{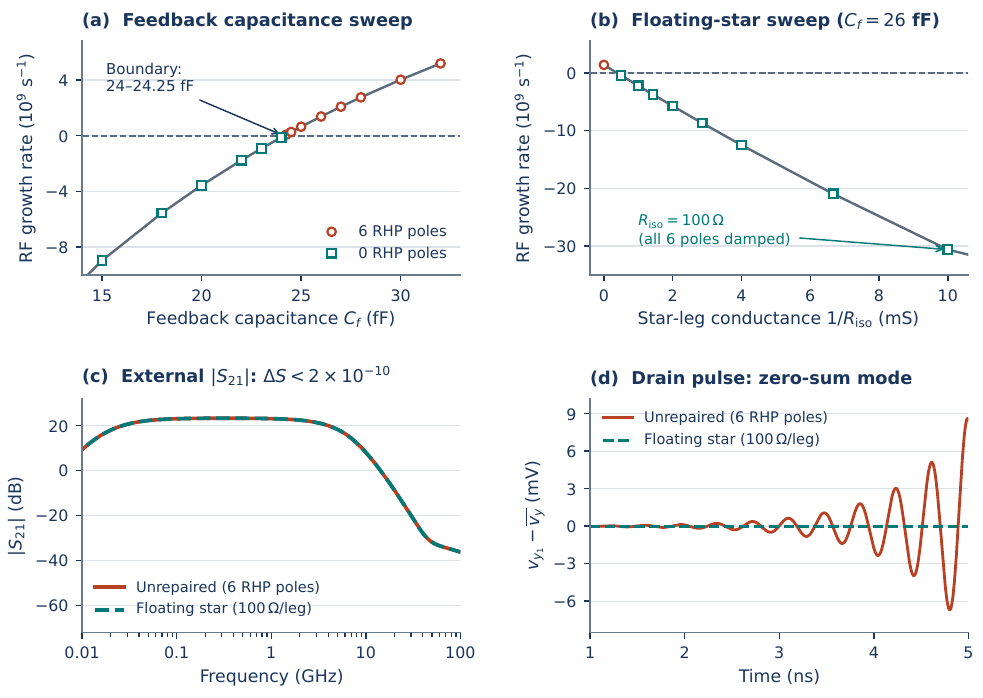}
  \caption{Four-way Sky130A RF combiner analysis and stabilization. (a)~Feedback sweep $C_f$ locating the 6-pole zero-sum stability boundary. (b)~Floating-star leg conductance sweep moving all six poles into the LHP. (c)~Forward gain $|S_{21}|$ before and after adding the star. (d)~Single-drain transient pulse projected onto $v_{y_1}-\overline{v_y}$ before and after adding the star.}
  \label{fig:rf_four}
\end{figure}

Table~\ref{tab:rf_all} (Part~A) and Fig.~\ref{fig:rf_four} summarize the nominal $50\ohm$ results:
\begin{itemize}[leftmargin=1.5em,itemsep=2pt]
  \item External two-port metrics give no indication of instability in any of the four amplifiers: across $1\text{ MHz}$ to $100\text{ GHz}$, every configuration reports $K > 260$ and $\mu > 1.2$, and varying external load resistances from $10\ohm$ to $500\ohm$ does not remove a single RHP pole. Without bisecting the schematic or specifying symmetry vectors, LoopSPICE directly finds the $2.64\text{ GHz}$ odd mode in the parallel pair, the $2.64\text{ GHz}$ even mode in the differential pair, the $3.87\text{ GHz}$ bias-feed even mode in the shared-inductor pair, and all six $2.64\text{ GHz}$ zero-sum RHP poles in the 4-way combiner, matching standalone \texttt{ngspice} drain-pulse transients.
  \item In agreement with Theorem~\ref{thm:rank} and~\eqref{eq:star}, adding the 4-leg $100\ohm$ floating star to the 4-way combiner (solid blue in Fig.~\ref{fig:rf_top}(d)) moves all six RHP poles into the LHP while leaving external two-port $S$-parameters unchanged to numerical precision under symmetry (Fig.~\ref{fig:rf_four}(b)--(d)). When we introduced a $+5\%$ mismatch in $C_f$ on one arm---where half-circuit even/odd bisection no longer applies---LoopSPICE analyzed the full circuit directly and confirmed stability across all 40 combinations of the four topologies, five Sky130 corners, and symmetric/mismatched cases.
\end{itemize}

\begin{table}[tbp]
  \centering
  \caption{Sky130A multistage RF amplifier results comparing external two-port stability factors against closed-circuit internal poles, selective damping networks, and passive-termination failure witnesses.}
  \label{tab:rf_all}
  \scriptsize
  \setlength{\tabcolsep}{3.6pt}
  \begin{tabular}{@{}lrrrrrrr@{}}
    \toprule
    \textbf{RF Configuration / Experiment} & \textbf{Gain} & $\mathbf{\min K}$ & $\mathbf{\min \mu}$ & \textbf{RHP} & \textbf{Pred.\ $f$} & \textbf{Pulse $f$} & \textbf{Selective Stabilization} \\
    & (dB) & (2-port) & (2-port) & \textbf{Poles} & (GHz) & (GHz) & (and $S_{ij}$ impact) \\
    \midrule
    \multicolumn{8}{@{}l}{\textit{Part A: Nominal $50\ohm$ matched amplifiers ($C_f=26\text{ fF}$; shared-bias feed $L_{\rm feed}=12\text{ nH}, C_f=10\text{ fF}$)}} \\
    2-way parallel (odd mode)      & 23.2 & 263  & 1.23 & 2 & 2.640 & 2.639 & $200\ohm$ bridge (invariant) \\
    2-way differential (even mode) & 23.2 & 263  & 1.23 & 2 & 2.640 & 2.640 & $100\ohm$ sum port (invariant) \\
    4-way combiner (3-D zero-sum)  & 23.2 & 263  & 1.23 & 6 & 2.640 & 2.640 & $4\times 100\ohm$ star (invariant) \\
    Shared bias feed (even mode)   & 13.0 & 2917 & 1.35 & 2 & 3.870 & 3.867 & $500\ohm$ bias $R$ (invariant) \\
    \midrule
    \multicolumn{8}{@{}l}{\textit{Part B: Multiport passive-termination witnesses on the stabilized 2-way parallel amplifier}} \\
    Bridge with $5.00\text{ nH}$ series $L$      & --- & --- & --- & 0 & ---    & (decays) & Below $5.50\text{ nH}$ threshold \\
    Bridge with $6.25\text{ nH}$ series $L$      & --- & --- & --- & 2 & 8.187 & 8.185 & Parasitic odd-mode revival \\
    $6.25\text{ nH}$ + on-chip $200\ohm$ bridge  & --- & --- & --- & 0 & ---    & (decays) & Restores broadband margin \\
    Output-to-input $\pi$-pad ($t=0.060$)        & --- & --- & --- & 0 & ---    & (decays) & Below $t_{\rm crit}=0.068$ \\
    Output-to-input $\pi$-pad ($t=0.075$)        & --- & --- & --- & 2 & 0.295 & 0.295 & Passive-leakage oscillation \\
    \bottomrule
  \end{tabular}
\end{table}

\subsection{Multiport Termination Bounds and Parasitic Failure Witnesses}
\label{sec:rf_bounds}
\begin{figure}[tbp]
  \centering
  \includegraphics[width=\linewidth]{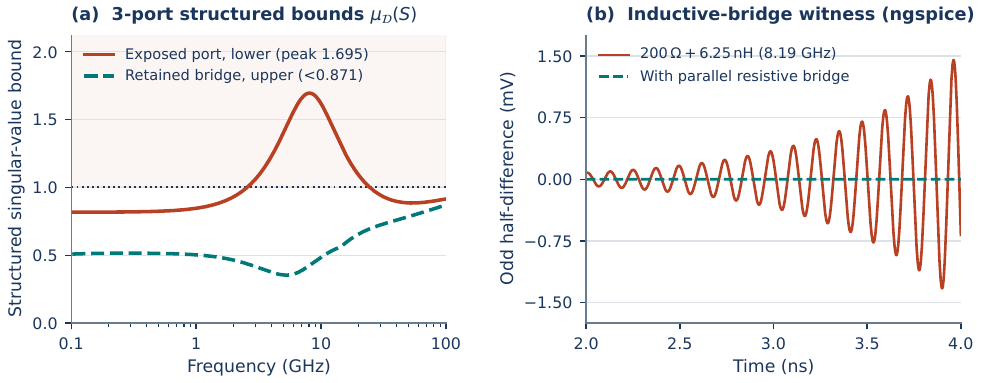}
  \caption{Multiport passive-termination bounds and inductive-bridge failure witness. (a)~Structured singular-value bounds on the 3-port parallel RF amplifier with and without an on-chip parallel resistive bridge. (b)~Standalone \texttt{ngspice} pulse transient showing an $8.19\text{ GHz}$ odd-mode revival when $6.25\text{ nH}$ series inductance is present on the $200\ohm$ bridge, suppressed by the parallel bridge.}
  \label{fig:terminations}
\end{figure}

Finally, we applied the multiport scattering formula~\eqref{eq:S_pencil} and Hamiltonian level-crossing pencil~\eqref{eq:level_pencil} to test how layout and board parasitics affect the stabilized 2-way parallel amplifier (Fig.~\ref{fig:terminations} and Table~\ref{tab:rf_all}, Part~B):
\begin{enumerate}[leftmargin=1.5em,itemsep=2pt]
  \item When the $200\ohm$ isolation resistor is exposed as a third port to check sensitivity to trace parasitics, the reflection lower bound reaches $\max_i |S_{ii}(\mathrm{j}\omega)| = 1.70 > 1$ (Fig.~\ref{fig:terminations}(a)). This warns that series inductance on the isolation connection can re-destabilize the odd mode. Indeed, adding series inductance crosses into the RHP above $5.50\text{ nH}$; at $6.25\text{ nH}$, a new $8.19\text{ GHz}$ odd-mode oscillation appears in both LoopSPICE and standalone \texttt{ngspice} transient simulation (Fig.~\ref{fig:terminations}(b)). Keeping a compact on-chip resistive bridge in parallel brings the scaled $\mu_{\mathcal{D}}$ upper bound below $0.87$ across the full band (verified free of narrow-band crossings via~\eqref{eq:level_pencil}) and eliminates the $8.19\text{ GHz}$ oscillation.
  \item Connecting output back to input through a passive resistive $\pi$-attenuator tests coupled passive leakage, governed by the unscaled norm $\sigma_{\max}(S) \approx 14.7$. This bound predicts oscillation whenever passive isolation is weaker than $t_{\rm crit} \approx 0.068$ ($23.3\text{ dB}$), matching standalone \texttt{ngspice} runs that decay at $t=0.060$ and oscillate at $295\text{ MHz}$ for $t=0.075$.
\end{enumerate}

\section{Conclusion}
\label{sec:conclusion}

In this paper, we have presented LoopSPICE, a transistor-level circuit simulator formulated in modified loop coordinates. By pairing independent fundamental loop currents with spanning-tree branch voltages and recording sparse device footprints at setup time, the simulator evaluates standard voltage-controlled compact models without branchwise inversion, matching nodal simulation in accuracy and transient speed while keeping KCL-consistent loop currents as explicit variables. Operating directly on the closed circuit, descriptor eigenanalysis avoids the pole-zero cancellations of single-node impedance probing and automatically combines arbitrary spanning-tree cycles into tree-invariant physical unstable modes. Multi-forest sparse cycle pursuit then expresses those modes as a few readable current loops on the schematic, and subspace rank rules together with adjoint residue sensitivities guide practical series $R$--$C$ and symmetry-selective stabilization across analog feedback circuits and multi-branch RF amplifiers.

While our current implementation focuses on small-signal stability around DC operating points with built-in C device models and lumped elements, the formulation extends naturally to broader analog and RF design flows. Incorporating periodic steady-state Floquet analysis and harmonic-balance sideband perturbations in modified loop coordinates will allow parametric and large-signal oscillations in driven RF circuits and oscillators to be localized to physical loops in the same way. Likewise, connecting setup-time footprint recording to compiled Verilog-A/OSDI models and stamping vector-fitted Touchstone (\texttt{.sNp}) macromodels into the modified-loop pencil provide direct next steps for layout- and package-aware stability verification.

\begin{small}

\end{small}

\end{document}